\documentclass[11pt,a4paper]{article}
\usepackage[utf8]{inputenc}
\usepackage{jheppub}
\usepackage{mathrsfs}
\usepackage{graphicx}
\usepackage{bm}
\usepackage{enumitem}
\usepackage{booktabs}
\usepackage{longtable}
\usepackage{comment}
\usepackage{tensor}
\usepackage{amssymb,amsfonts,amsmath,mathtools,hyperref,dsfont,amssymb}

\makeatletter
\def\namedlabel#1#2{\begingroup
    \normalfont #2\!%
    \def\@currentlabel{#2}%
    \phantomsection\label{#1}\endgroup
}
\makeatother

\allowdisplaybreaks

\def\Res_#1{\operatorname*{Res}_{#1}}

\def\tr{\operatorname*{tr}}
\def\nn{\nonumber}

\def\braket#1{\langle #1 \rangle}

\def\ie{i.e. }
\def\eg{e.g. }

\def\eqn#1{eq.~\eqref{#1}}
\def\eqns#1#2{eqs.~\eqref{#1} and~\eqref{#2}}

\def\Eqn#1{Eq.~\eqref{#1}}

\def\tab#1{table~{\ref{#1}}}
\def\tabs#1#2{tables~{\ref{#1}} and~{\ref{#2}}}

\def\sec#1{section~{\ref{#1}}}

\def\Sec#1{Section~{\ref{#1}}}
\def\Secs#1#2{Sections~{\ref{#1}} and~{\ref{#2}}}
\def\app#1{appendix~{\ref{#1}}}
\def\App#1{Appendix~{\ref{#1}}}

\newcommand{\fdv}[2]{\frac{\delta #1}{\delta #2}}

\newcommand{\dd}{\mathrm{d}^4x}

\newcommand{\al}{\alpha}

\newcommand{\Ga}{\Gamma}
\newcommand{\de}{\delta}

\newcommand{\ep}{\varepsilon}

\newcommand{\et}{\eta}

\newcommand{\ka}{\kappa}
\newcommand{\la}{\lambda}

\newcommand{\m}{\mu}
\newcommand{\nv}{\nu}
\newcommand{\rh}{\rho}
\newcommand{\si}{\sigma}

\newcommand{\LC}{\epsilon}

\title{Covariant and consistent anomalies from form-factor bootstrap}
\author[1]{Hiren Kakkad,}
\author[1]{R\'emy Larue}
\author[1]{and Alexander Ochirov}

\affiliation[1]{Center for Fundamental Physics, School of Physical Science and Technology, \\
ShanghaiTech University, 393 Middle Huaxia Road, Shanghai 201210, China}

\emailAdd{\{hkakkad,ryrlarue,ochirov\}@shanghaitech.edu.cn}

\abstract{\\
We derive the form of the Weyl, chiral, diffeomorphism and Lorentz anomalies from minimal on-shell symmetry and consistency considerations, instead of computing them via regularization- and model-dependent loop integration. Each (consistent) anomaly is defined as the variation of the one-loop effective action under a classical symmetry. We bootstrap its (covariant counterpart's) form factor in terms of four-dimensional momenta and polarization vectors at three points --- the lowest multiplicity at which it is visible on shell. The inputs are Lorentz invariance, Bose symmetry and the C, P and CPT properties of the anomaly. Covariance is imposed as gauge invariance of the external gauge-boson and graviton legs while the anomalous-current leg is off shell. The surviving structures involve linearized field strengths and curvatures, which uplift directly to covariant anomaly functionals, leaving a few real prefactors for an explicit loop computation. The chiral, diffeomorphism and Lorentz anomalies only arise from chiral fermions, and the gauge-anomaly cancellation conditions follow. The diffeomorphism and Lorentz anomalies survive only in the mixed sector of one abelian gauge boson and one graviton. The Weyl anomaly cannot contain the much-debated P-odd Pontryagin densities for any field content, chiral fermions included. Finally, we show how consistent anomalies may similarly be bootstrapped, recovering the relative 1/3 factor between the two sectors of the consistent axial anomaly.
}

\begin{document}
\maketitle
\addtocontents{toc}{\protect\setcounter{tocdepth}{2}}

\newpage
\section{Introduction}
\label{sec:intro}

Symmetries of a classical action are not always symmetries of the quantum theory.
When a continuous symmetry fails in this way one speaks of an anomaly.
However, in most cases\footnote{The Weyl anomaly is an exception to the one-loop exactness rule.} the failure is under complete control:
it is exact at one loop~\cite{Adler:1969er},
regularization-independent, once a regulator compatible with the remaining symmetries has been chosen, and fixed by the field content only.
These properties make anomalies the sharpest quantitative predictions that a quantum field theory offers.
The chiral anomaly~\cite{Adler:1969gk,Bell:1969ts} fixes the rate of $\pi^0\to\gamma\gamma$ decay in terms of the number of colors.
The cancellation of gauge and gravitational anomalies~\cite{Bouchiat:1972iq,Gross:1972pv,Alvarez-Gaume:1983ihn,Green:1984sg} is one of the few exact constraints on model building.
Anomaly matching~\cite{tHooft:1979rat} ties the massless spectrum of a strongly coupled theory to its ultraviolet fields.
The Weyl anomaly~\cite{Capper:1974ic,Duff:1993wm,Deser:1993yx} does not endanger consistency, but it fixes how a theory responds to a change of scale.
It controls Hawking radiation~\cite{Christensen:1977jc}, the Casimir effect~\cite{Setare:2000ba,Setare:2000py} and the central charges of conformal field theories with a gravitational dual~\cite{Henningson:1998gx}.

Such robust quantities usually admit a streamlined derivation.
Indeed, Fujikawa traced them to the Jacobian of the path-integral measure defined only by the field content~\cite{Fujikawa:1979ay,Fujikawa:2004cx}. Likewise, chiral anomalies can be understood via the topological index of the Dirac operator~\cite{Atiyah:1968mp,Nielsen:1976hs,Nielsen:1977aw,Nielsen:1977qm,Christensen:1978md,Fujikawa:1979ay,Alvarez-Gaume:1983ict}, and
Wess and Zumino showed that the anomaly structure is subject to consistency conditions~\cite{Wess:1971yu}, later understood as a cohomology problem~\cite{Becchi:1975nq,Zumino:1983rz}.
The consistent and the covariant forms of an anomaly, owing to the ambiguity in the definition of the currents, were shown to differ by a well-defined local polynomial~\cite{Bardeen:1984pm}.
These results share one feature:
they are statements about the effective action as a functional of off-shell fields.
The off-shell redundancy even carries on at the level of the anomalies, where, when all fields are dynamical, the anomalies that vanish on shell correspond to trivial cocycles in the BRST cohomology~\cite{Barnich:1994db,Barnich:1994mt,Barnich:2000zw} and are therefore unphysical.

From the point of view of scattering amplitudes, the natural question is whether one can do with less.
Amplitudes may be defined without a Lagrangian, and at three points are fixed by Lorentz invariance and little-group scaling up to a few constants~\cite{Benincasa:2007xk,McGady:2013sga}.
Our goal here is to establish whether anomalies are fixed in the same way.
In a previous work~\cite{Kakkad:2026ynv}, we used the spinor-helicity formalism~\cite{Berends:1981rb,DeCausmaecker:1981jtq,Gunion:1985vca,Kleiss:1985yh,Xu:1986xb,Gastmans:1990xh} to show that this is the case. The purpose of this paper is to apply a similar program in the variables that are ordinarily used on shell \emph{in field theory}.
The external data of a three-point form factor are three momenta $p_i^\mu$ and polarization vectors $\varepsilon_i^\mu$, or tensors $\varepsilon_i^{\mu\nu}$ for gravitons.
These can be used to write the most general ansatz for the anomaly form factor as a polynomial in these tensors. The redundancy of the polarizations $\varepsilon_i\to \varepsilon_i+\theta_i p_i$, inherited from the gauge symmetries, is eliminated from the ansatz first. Strong constraints are then obtained from the $\mathcal{C}$, $\mathcal{P}$, $\mathcal{T}$ properties and Bose symmetry of the external legs. Although these properties are enforced at the level of the on-shell form factor, the advantage of this formalism compared to the spinor-helicity one is that the field-theoretic meaning is transparent.
Indeed, the ansatz naturally organizes itself into products of linearized field strengths $f_i^{\mu\nu} \coloneqq -i\,(p_i^\mu\varepsilon_i^\nu - p_i^\nu\varepsilon_i^\mu)$ and their duals $\tilde f_i^{\mu\nu}$, and the uplift to the field-theory off-shell anomaly is immediate.

The bootstrap described so far targets covariant anomalies, because covariance is what provides the gauge constraints on the external legs.
The consistent form, which descends directly from the effective action, can be bootstrapped as well.
In \sec{sec:consistent_anomaly}, we drop the covariance assumption and impose the Wess-Zumino consistency conditions~\cite{Wess:1971yu} instead.
At three points, they express the fact that the functional derivatives of the effective action commute and relate form factors with different current legs.
For this reason, the ansatz has to be extended to off-shell non-current legs.
These conditions are weaker than the gauge constraints, because they are solved by every trivial anomaly, that is by the variation of any local counterterm.
Once this freedom is fixed by requiring that the other symmetries stay intact, the consistent bootstrap leads to the same on-shell structures as the covariant one at three points.
As an application, we recover the relative factor of $1/3$ between the two sectors of the consistent axial anomaly when the vector current is conserved~\cite{Bardeen:1984pm}.

As we will show, these purely on-shell considerations are sufficient to predict which type of particle and symmetries may produce an anomaly and what form it takes, despite never requiring any details about the underlying theory nor its regularization. This provides a new and very robust characterization of quantum anomalies in the language of on-shell scattering amplitudes, but with direct implications at the off-shell field-theory level. For example, the gauge anomaly cancellation conditions~\cite{Bouchiat:1972iq,Gross:1972pv,Green:1984sg} naturally arise from our bootstrap. Our procedure can also constrain global anomalies, such as the Weyl anomaly~\cite{Capper:1974ic}. In particular, we can successfully rule out the presence of a parity-violating term in the off-shell Weyl anomaly for any matter content, which has been the subject of debate over the past decade~\cite{Bonora:2014qla,Bonora:2015nqa,Bastianelli:2016nuf,Bonora:2017gzz,Bonora:2018obr,Bastianelli:2019zrq,Frob:2019dgf,Abdallah:2021eii,Bonora:2022izj,Abdallah:2023cdw,Larue:2023qxw,Larue:2023tmu,Alvarez:2025mql,Anero:2026pub}. This result has direct implications for baryogenesis mechanisms and the matter-antimatter asymmetry of the universe (see \eg~\cite{Alexander:2009tp}).
Another amplitudes-oriented application arises in the study of the self-dual sector of Yang–Mills theory, in which nonvanishing amplitudes arise from an anomaly \cite{Bardeen:1995gk,Chalmers:1996rq,Cangemi:1996rx,Gorsky:2005sf,Mansfield:2005yd,Kotko:2017nkx,Kakkad:2020oim}.
Beyond its intrinsic mathematical interest, it plays a central role in the integrable and twistor formulations of gauge theory and underlies important structures in scattering amplitudes \cite{Kakkad:2022ryl,Kakkad:2026evf}.

In \sec{sec:variation}, we define the anomaly from the effective action, state our assumptions and introduce the form factors at three points.
\Sec{sec:chiral} is devoted to the chiral anomaly.
It contains the anomaly of Adler, Bell and Jackiw, the anomaly of an axial current in a gravitational background and the chiral gauge anomaly for Weyl fermions.
Their uplift to off-shell functionals is also given.
The Weyl anomaly is treated in \sec{sec:var_weyl}, where we also show that the Pontryagin densities are absent.
\Secs{sec:var_diff}{sec:var_lor} deal with the diffeomorphism and Lorentz anomalies. In \sec{sec:consistent_anomaly}, we extend our bootstrap to consistent anomalies and apply it to the chiral anomaly.
We summarize and discuss our results in \sec{sec:Outro}.
Some technical details are relegated to the appendices.

\paragraph{Conventions.}
Minkowski metric: $\et_{\m\nv}=\mathrm{diag}(+,-,-,-)$.
Levi-Civita tensor: $\LC_{0123}=+1$.
Antisymmetrization has unit weight: $a^{[\m}b^{\nv]}=(a^\m b^\nv-a^\nv b^\m)/2$.
All external momenta are incoming: $p_1+p_2+p_3=0$.
We write $g_{\m\nv}=\et_{\m\nv}+\ka h_{\m\nv}$ with $[h_{\m\nv}]=1$
and $[\ka]=-1$.
The dual of an antisymmetric tensor is
$\widetilde{F}^{\m\nv}=\LC^{\m\nv\rh\si}F_{\rh\si}/2$,
so $F_{\m\nv}\widetilde{F}^{\m\nv}=\LC^{\m\nv\rh\si}F_{\m\nv}F_{\rh\si}/2$.

\section{Consistent and covariant anomalies}
\label{sec:variation}

\subsection{Bootstrap and assumptions}

The starting point of the entire bootstrap is the quantum effective action $\Gamma$. It is the generating functional of one-particle-irreducible vertex functions, and it is obtained from the generating functional of connected Green's functions by a functional Legendre transform. It is a functional of fields, which we collectively denote by $\phi_I(x)$ (both matter and gauge bosons). In practice, we will be interested in vertex functions with massless bosonic fields on the external legs: spin-1 gauge fields $X^a_\mu$, either abelian or nonabelian, and the graviton field $h_{\mu\nu}$, or the vierbein $\tensor{e}{^{\hat\imath}_\mu}$ when fermions couple to gravity.\footnote{Although we do not show it in this paper, once the analytic structure of the anomaly amplitude is known, one can infer that only massless external legs can contribute~\cite{Coleman:1982yg}.} Importantly, we will never require the explicit form of the effective action.

Let us consider a theory that is classically invariant under a group $G$, with an infinitesimal transformation $\delta^G_\xi$ parametrized by a local parameter $\xi(x)$.\footnote{Note that $G$ may be a gauged or a global symmetry. Even if it is a global symmetry, the transformation parameter is taken to be local in intermediate steps, as is usually done when deriving Noether currents.} In general, $\xi(x)$ may carry free indices: it is a Lie-algebra-valued scalar $\xi^a$ for ${\rm SU}(N)$ gauge transformations, a vector $\xi^\mu$ for diffeomorphisms, an antisymmetric frame tensor  $\xi^{\hat\imath\hat\jmath}$ for local Lorentz transformations and a scalar $\xi$ for Weyl rescalings. Throughout the paper we rely on the following assumptions, which we state in the language of the effective action.
\begin{description}
\item[\namedlabel{ClassicalSymmetry}{(SYM)\;\!}] The classical action $S[\phi]$ is invariant under $\delta^G_\xi$. We only bootstrap anomalies of transformations which are symmetries at the classical level. As a consequence, the anomaly receives no tree-level contribution and is entirely generated by loop corrections to $\Gamma$.
\item[\namedlabel{EffectiveAction}{(EA)\;\!}]\:\!\!The effective action $\Gamma$ encodes the full quantum dynamics. All quantum corrections to the Ward identities are captured by the functional derivatives $\delta^n\Gamma/\delta\phi^n$, which are the vertex functions that we bootstrap. In particular, the anomaly is defined from $\Gamma$ and from nothing else.
\item[\namedlabel{CPT}{(CPT)\;\!}] $\Gamma$ is invariant under global Lorentz transformations and under $\mathcal{CPT}$. It will fix the phases of the constants that the kinematic bootstrap leaves undetermined.
\item[\namedlabel{CParity}{(CP)\;\!}] $\Gamma$ is invariant under $\mathcal{C}$ and $\mathcal{P}$ separately, unless they are classically violated by the matter content or its couplings. For instance, a Dirac fermion coupled vectorially is classically $\mathcal{C}$- and $\mathcal{P}$-invariant, we thus assume that $\Gamma$ is also invariant. On the other hand, a single Weyl fermion breaks $\mathcal{C}$ and $\mathcal{P}$ classically, therefore, $\Gamma$ is not assumed to be $\mathcal{C}$- or $\mathcal{P}$-invariant.
\item[\namedlabel{OneLoop}{(1L)\;\!}] We work at one loop. The one-loop effective action is a sum over the species running in the loop,
\begin{equation}
\Gamma^{(1)} = \sum_{\text{species}}\Gamma^{(1)}_{\text{species}}\,,
\end{equation}
and so is the anomaly. This additivity lets us consider one species at a time and relate different matter contributions to each other, for example a vector-like Dirac fermion to the sum of its two Weyl components.
\end{description}

For the covariant form of the anomaly that we bootstrap in sections~\ref{sec:chiral}-\ref{sec:var_lor}, the following assumption will be paramount:
\begin{description}
\item[\namedlabel{Covariant}{(COV)\;\!}] The anomaly admits a covariant form. That is, there exists a local polynomial in the background fields, the Bardeen-Zumino (BZ) polynomial~\cite{Bardeen:1984pm}, whose addition to the current arising from $\Gamma$ turns the anomaly into a covariant local functional of the background fields. The construction of the BZ polynomial follows from the descent equations and applies generically to all perturbative gauge anomalies~\cite{Zumino:1983rz,Stora:1983ct,Zumino:1983ew,Dubois-Violette:1985bnc,Brandt:1989gy,Barnich:2000zw}.\footnote{Nonperturbative anomalies, such as the Witten ${\rm SU}(2)$ anomaly, evade this rule.} Global (\ie ungauged in our context) anomalies are automatically gauge-invariant. Note that we never require the explicit form of the BZ polynomial.
\end{description}
In the spinor-helicity bootstrap of~\cite{Kakkad:2026ynv}, (COV) had a direct on-shell corollary: the covariant anomaly at three points must be a polynomial in helicity spinors. In the present bootstrap, the same input takes the form of gauge constraints on the form factor, which we will derive as a corollary of (COV) in \app{sec:gauge-constraints}. We label it
\begin{description}
\item[\namedlabel{GaugeConstraints}{(GC)\;\!}] The three-point anomaly form factor is invariant under the linearized gauge transformations of the two external background legs. That is to say, it is invariant under a shift of the polarizations by their momenta: $\forall\theta_i,\,\varepsilon_i\to\varepsilon_i+\theta_i p_i$.
\end{description}

From the effective action, let us extract the  Ward identity of the symmetry which may exhibit an anomaly
\begin{equation}
\label{eq:WI}
\delta^G_\xi\Gamma[\phi]
= \int\!\dd\;\frac{\delta\Gamma}{\delta\phi_I(x)}\,\delta^G_\xi\phi_I(x)
= \int\!\dd\,\xi^I(x)\,\mathcal{A}_I(x)\,.
\end{equation}
Recall that $I,J,K,\dots$ enumerate all fields.
The first equality is the chain rule, while the second one defines the anomaly functional
\begin{equation}
\label{eq:anomaly-def}
\mathcal{A}_I(x)\coloneqq\frac{\delta}{\delta\xi^I(x)}\,\delta^G_\xi\Gamma\,.
\end{equation}
By (SYM), the left-hand side vanishes when $\Gamma$ is replaced by the classical action $S$, so that the anomaly is purely generated by quantum corrections. Note also that $\mathcal{A}$ is not a scalar in general as it inherits the free indices of the transformation parameter $\xi$.

It is instructive to spell out \eqn{eq:anomaly-def} for a gauge symmetry. With $\delta^g_\xi X^a_\mu \coloneqq -D^{\mathrm{adj}}_\mu\xi^a$ on the gauge field and $\delta^g_\xi\varphi =-i g \xi^a t^a_r\varphi$ on the charged matter field $\varphi$, we find
\begin{equation}
\label{eq:gauge-anomaly-cons}
\mathcal{A}^a(x) = D^{\mathrm{adj}}_\mu j_X^{a\mu}(x) - i g\,\frac{\delta\Gamma}{\delta\varphi(x)}\,t^a_r\varphi(x)\,,
\qquad
j_X^{a\mu}(x)\coloneqq\frac{\delta\Gamma}{\delta X^a_\mu(x)}\,.
\end{equation}
The anomaly is thus the covariant divergence of the current $j_X^{a\mu}$ generated by $\Gamma$, up to matter terms which vanish at $\varphi=0$. These are the sign conventions of \sec{sec:chiral}. The same structure appears for the other symmetries we will consider. For diffeomorphisms the role of $j_X^{a\mu}$ is played by the energy-momentum tensor $\sqrt{|g|}T_{\mu\nu} \coloneq 2\delta\Gamma/\delta g^{\mu\nu}$ and the anomaly is its covariant divergence. For local Lorentz transformations, it is the antisymmetric part of the energy-momentum tensor defined through the vierbein. For Weyl transformations it is the trace of the energy-momentum tensor. In all cases, the anomaly is a linear differential operator acting on the one-point function of a current. We will refer to the leg of this current, which carries the momentum $p_3$ of the parameter $\xi$, as the \emph{current leg}.

\subsection{Consistent versus covariant anomalies}
\label{sec:cons_vs_cov}

The anomaly functional~\eqref{eq:anomaly-def} is defined as the variation of a functional. It is called the \emph{consistent anomaly}, and we denote it by $\mathcal{A}_{\mathrm{cons}}$ whenever the distinction matters --- specifically for \sec{sec:consistent_anomaly}, where we explicitly bootstrap these. Since it is the variation of a functional, it can be shown that it obeys the so-called Wess-Zumino consistency conditions (WZcc)~\cite{Wess:1971yu}, which reflect that the anomaly thus defined is integrable
\begin{equation}
\label{eq:WZ}
\delta^G_{\xi_1}\int\!\dd\,\xi_2(x)\,\mathcal{A}_{\mathrm{cons}}(x)
-\delta^G_{\xi_2}\int\!\dd\,\xi_1(x)\,\mathcal{A}_{\mathrm{cons}}(x)
=\int\!\dd\,[\xi_1,\xi_2](x)\,\mathcal{A}_{\mathrm{cons}}(x)\,.
\end{equation}
These conditions are the traditional way in which symmetry constrains anomalies off shell. The price to pay is that the consistent anomaly is in general \emph{not covariant} under $G$. For a nonabelian gauge symmetry, $\mathcal{A}^a_{\mathrm{cons}}$ does not transform in the adjoint representation, and the current $j_X^{a\mu}$ in \eqn{eq:gauge-anomaly-cons} is not a covariant current. The same happens for the gravitational anomalies, where the energy-momentum tensor obtained from $\Gamma$ is not covariant under diffeomorphisms or local Lorentz transformations.

Alternatively, currents can be defined as composite operators of the fields. These are subject to a freedom to add local polynomial contact terms, which allows one to define \emph{covariant currents}. They can be obtained from the consistent ones by the addition of the so-called Bardeen-Zumino polynomial~\cite{Bardeen:1984pm} $P^{a\mu}[\phi]$ such that
\begin{equation}
\tilde{j}_X^{a\mu}\coloneqq j_X^{a\mu}+P^{a\mu}
\end{equation}
transforms covariantly. The corresponding \emph{covariant anomaly}
\begin{equation}
\label{eq:cov-anomaly}
\mathcal{A}^a_{\mathrm{cov}}(x) \coloneqq \mathcal{A}^a_{\mathrm{cons}}(x) + D^{\mathrm{adj}}_\mu P^{a\mu}(x)\,,
\end{equation}
is a covariant local functional of the background fields. It is entirely expressed in terms of covariant tensors such as $F_{\mu\nu}$, $R_{\lambda\mu\nu\rho}$, their duals and their covariant derivatives. The analogous statements hold for the diffeomorphism and Lorentz anomalies, where the Bardeen-Zumino polynomial supplements the energy-momentum tensor~\cite{Bertlmann:1996xk}. 

Two remarks are in order. First, the covariant anomaly is \emph{not} the variation of any functional, so it does not satisfy the Wess-Zumino conditions~\eqref{eq:WZ}. This is the trade-off: consistency and covariance cannot be had at once in the nonabelian case. Second, we will never need the explicit form of the Bardeen-Zumino polynomial~$P$ --- only that it exists and is a local polynomial in the background fields, as per our assumption (COV). Importantly, since $P$ is added to the current to define a new quantum operator, it must have the same quantum numbers. Therefore, $P$ does not affect the $\mathcal{C}$, $\mathcal{P}$ and $\mathcal{T}$ properties of the anomaly.

In order to probe the anomaly amplitude, let us differentiate the anomaly functional with respect to the background fields. Acting on \eqn{eq:anomaly-def} with one functional derivative and then setting all fields to zero yields
\begin{equation}
\frac{\delta\mathcal{A}_K(x_3)}{\delta\phi_I(x_1)}\bigg|_{\phi=0}\!
=\frac{\delta}{\delta\xi^K(x_3)}\int\!\dd\bigg[\frac{\delta^2\Gamma}{\delta \phi_I(x_1)\,\delta \phi_L(x)}\,\delta^G_\xi\phi_L(x)
+\frac{\delta\Gamma}{\delta\phi_L(x)}\,\frac{\delta\,\delta^G_\xi\phi_L(x)}{\delta\phi_I(x_1)}\bigg]_{\phi=0} \,.
\end{equation}
The one-point function $\delta\Gamma/\delta\phi$ and the two-point function $\delta^2\Gamma/\delta\phi^2$ correspond respectively to tadpoles and bubbles, which both vanish on shell, as verified in \app{app:1pt2pt=0}.

The first nontrivial contribution arises after taking two field variations of the anomaly functional
\begin{equation}
\label{eq:delta2Ward}
\frac{\delta^2\mathcal{A}_K(x_3)}{\delta\phi_I(x_1)\,\delta\phi_J(x_2)}\bigg|_{\phi=0}\!
=\frac{\delta}{\delta\xi^K(x_3)}\int\!\dd\bigg[\frac{\delta^3\Gamma}{\delta\phi_I(x_1)\,\delta\phi_J(x_2)\,\delta\phi_L(x)}\,\delta^G_\xi\phi_L(x)+\dots\bigg]_{\phi=0}\,.
\end{equation}
where the ellipses denote terms that involve the bubble $\delta^2\Gamma/\delta\phi^2$ and the tadpole $\delta\Gamma/\delta\phi$ (see \eqn{eqapp:order2}), which vanish on shell, or terms that simply vanish at $\phi=0$. After applying the $\xi$-derivative, we are thus left with a three-point function with a linear differential operator acting on the current leg at $x_3$ introduced above. For a gauge anomaly, for instance, this operator is $\partial_\mu$ contracted with the vector index of the current leg. Finally, the covariant anomaly three-point function in position space is obtained by the addition of the Bardeen-Zumino polynomial
\begin{align}
\mathcal{A}^{IJK}(x_1,x_2,x_3) &\coloneqq\frac{\delta}{\delta\xi^K(x_3)}\int\!\dd\frac{\delta^2}{\delta\phi_I(x_1)\,\delta\phi_J(x_2)}\bigg(\frac{\delta\Gamma}{\,\delta\phi_L(x)}+P^L(x)\bigg)\,\delta^G_\xi\phi_L(x)\bigg|_{\phi=0} \nn \\
&\eqqcolon \frac{\delta}{\delta\xi^K(x_3)}\int\!\dd\bigg[\frac{\delta^3\Gamma}{\delta\phi_I(x_1)\,\delta\phi_J(x_2)\,\delta\phi_L(x)}\bigg]^{\rm cov}\,\delta^G_\xi\phi_L(x)\bigg|_{\phi=0}\,,
\label{eq:AIJK}
\end{align}
which defines the superscript ``cov''.

\subsection{On-shell setup}
\label{sec:setup}
The on-shell anomaly form factor $\mathcal{A}$ is then obtained from \eqn{eq:AIJK} in momentum space by
\begin{itemize}
  \item[(i)] stripping the overall momentum-conserving delta function
    $(2\pi)^4\delta^4(p_1+p_2+p_3)$,
  \item[(ii)] contracting legs~1 and~2 with their physical on-shell
    polarization tensors $\varepsilon_1$ and $\varepsilon_2$ (with $\varepsilon^{\mu\nu}_i=\varepsilon^\mu_i\varepsilon^\nu_i$ for graviton legs),
  \item[(iii)] imposing \emph{partial} on-shell kinematics in a first step:
    $p_1+p_2+p_3=0$, $p_i^2=0$ and 
    $\varepsilon_i\cdot p_i=0$ for $i=1,2$, while the current leg is kept off shell $p_3^2 = 2p_1\cdot p_2\neq 0$ at first. Note that this does not affect the vanishing of the tadpoles and bubbles (see \app{app:1pt2pt=0}). To obtain the final result, we impose $p_3^2=0$. All throughout we work with complexified kinematics.
\end{itemize}
The form factor $\mathcal{A}$ carries the indices of $\xi$ on the current leg and the internal indices of all three legs. Its mass dimension follows from that of the anomaly functional. The fields  $\phi_I\in\{X_\mu,h_{\mu\nu}\}$ have dimension~1 in position space, so that $[\delta/\delta\phi(x)]=3$, while $[\mathcal{A}(x)]=4-[\xi]$. Transforming the three legs to momentum space and stripping the delta function then gives
\begin{equation}
\label{eq:dimension}
[\mathcal{A}] = 2-[\xi]\,,
\end{equation}
where each graviton leg is a derivative with respect to $h_{\mu\nu}$, that is $\kappa\,\delta/\delta g_{\mu\nu}$. The gauge, Lorentz and Weyl form factors thus have dimension~2, while the diffeomorphism form factor has dimension~3 since the diffeomorphism parameter has mass dimension~$-1$. This straightforward dimension counting is detailed in \app{sec:dimcount} for completeness.

Let us comment on step~(iii).
In the previous paper~\cite{Kakkad:2026ynv}, we carried out a similar bootstrap of the anomaly form factors in momentum space in terms of helicity spinors, with all three legs on shell. In this paper, the building blocks are instead the external momenta and polarizations. This makes the bootstrap less economical, but it allows us to relax the on-shell condition on the current leg in step~(iii). The reason is that on the strict three-point on-shell kinematics the linearized gauge transformation $\varepsilon_i\to\varepsilon_i+\theta_i p_i$ is much less constraining, since most terms are immediately invariant. Keeping $p_3^2\neq0$ removes this degeneracy and lets us impose (GC) as a set of nontrivial constraints on the coefficients of the ansatz that can rule out anomalous sectors. In fact, the gauge constraints obtained in this way correspond exactly to the requirement of~\cite{Kakkad:2026ynv} that the covariant anomaly form factor be a polynomial in helicity spinors. The two formulations of (COV) are therefore equivalent on shell.

Finally, this bootstrap is blind to contributions that vanish on shell at three points.
For dynamical fields, such contributions are, however, unphysical.
Indeed, if the Jacobian of a transformation $J[\xi]=e^{i\int\xi\cdot{\cal A}}$ is such that the anomaly ${\cal A}$ vanishes on shell, then the anomaly can be absorbed by a redefinition of the path-integral variables (with a unit Jacobian) --- this is the $S$-matrix equivalence.
It is therefore trivial in the local BRST cohomology~\cite{Barnich:1994db,Barnich:1994mt,Barnich:2000zw}, in which an anomaly is trivial if and only if, on shell and up to total derivatives, it is the gauge variation of a local functional:
\begin{equation}
    \xi\cdot\mathcal{A}_\text{trivial} \underset{\text{EoM}}{=} \delta_\xi(\text{local}) + \partial\cdot(\xi\,K)\,.
\end{equation}
These can be removed by finite counterterms without spoiling the Slavnov–Taylor identities~\cite{Piguet:1995er}. Up to anomalies whose lowest-order contribution involves more than two fields, which are beyond the scope of this paper, the physical content of the anomaly is its on-shell nonvanishing part, and this is what we bootstrap. For the Weyl anomaly, the same conclusion holds when the metric is a dynamical field, as in our bootstrap, since terms proportional to the Einstein equations can then be removed by field redefinitions. If, however, the metric is treated as a background field, on-shell vanishing terms can be physical. In particular, the coefficients $a$ of the Euler density and $c$ of the Weyl tensor squared are then separately meaningful, whereas our bootstrap only determines $a+c$. The same caveat applies to global symmetries coupled to background gauge fields.

\section{Chiral anomaly}
\label{sec:chiral}
The chiral anomaly arises as a failure of the theory to maintain vector and axial symmetries at the quantum level.
The gauge transformation of the gauge fields is $\de^g_\xi X^a_\m = -D_\m^{ab}\xi^b$,
where $D_\m^{ab}=\partial_\m\de^{ab}+gf^{acb}X^c_\m$.
After integration by parts (with $\xi(|x|\to\infty)=0$), we obtain
\begin{equation}
\label{eq:nab_var}
\de^g_\xi\Ga[X_\mu,h_{\mu\nu},\varphi] = \int\!\dd\bigg(\xi^a(x)\,D_\m^{ab}\fdv{\Ga}{X^b_\m(x)}+\frac{\de\Ga}{\de\varphi}\de^g_\xi\varphi\bigg)\,,
\end{equation}
where $\varphi$ denotes other field content. The anomaly functional is defined as
\begin{equation}
\mathcal{A}^a(x) \coloneqq \frac{\delta\,\delta^g_\xi\Gamma}{\delta\xi^a(x)} = \langle (D j_X)^a(x) \rangle=\partial_\mu\fdv{\Ga}{X^a_\m(x)}+gf^{abc}X^b_{\mu}\fdv{\Ga}{X^c_\mu} + \dots \,.
\label{eq:ChiralAnFunctional}
\end{equation}
Upon taking two additional functional derivatives with respect to $X$ or $h$, then setting them to zero and contracting with the polarizations, only the first term of \eqn{eq:ChiralAnFunctional} will survive (see \app{app:1pt2pt=0}) and yield the three sectors 
\begin{subequations}
\label{eq:Achiral}
\begin{align}\!\!\!
\mathcal{A}^{abc}_{XXX}(1^{h_1}\!,2^{h_2}\!,3)\,\hat\delta({\textstyle\sum_i}p_i)&\coloneqq -i\varepsilon^{h_1}_{1,\mu}\ep^{h_2}_{2,\nu}p_{3,\lambda} \frac{\de^3\Ga}{\de X^a_\mu(p_1)\de X^b_\nu(p_2)\de X^c_\la(p_3)}\bigg|^{\text{cov}}_{X=\varphi=0,\,g=\eta}\!,
\label{eq:AchiralXXX}\\\!\!
\mathcal{A}^{ab}_{XgX}(1^{h_1}\!,2^{h_2}\!,3)\,\hat\delta({\textstyle\sum_i}p_i)&\coloneqq -i\kappa\varepsilon^{h_1}_{1,\mu}\ep^{h_2}_{2,\rho\sigma}p_{3,\lambda} \frac{\de^3\Ga}{\de X^a_\mu(p_1)\de g_{\rho\si}(p_2)\de X^b_\la(p_3)}\bigg|^{\text{cov}}_{X=\varphi=0,\,g=\eta}\!,
\label{eq:AchiralXhX}\\\!
\mathcal{A}^{a}_{ggX}(1^{h_1}\!,2^{h_2}\!,3)\,\hat\delta({\textstyle\sum_i}p_i)&\coloneqq -i\kappa^2\varepsilon^{h_1}_{1,\mu\nu}\ep^{h_2}_{2,\rho\sigma}p_{3,\lambda} \frac{\de^3\Ga}{\de g_{\mu\nu}(p_1)\de g_{\rho\si}(p_2)\de X^a_\la(p_3)}\bigg|^{\text{cov}}_{X=\varphi=0,g=\eta}\!.\!
\label{eq:AchiralhhX}
\end{align}
\end{subequations}
Here and below, we denote $\hat\delta({\textstyle\sum_i}p_i):=(2\pi)^4\delta^4(p_1+p_2+p_3)$.
For the moment, we only impose that the legs 1 and 2 are on-shell, \ie $p_1^2=p_2^2=0$ but $p_3^2=2p_1\cdot p_2\neq0$. One power of $\kappa$ is introduced for each graviton leg to account for the gravitational coupling. We have
\begin{equation}
[X_\m] = 1\,,\qquad [g_{\mu\nu}]=0\,,\qquad 
[\ka] = -1\,,
\end{equation}
with $g=\eta+\kappa\, h$,
such that the mass dimension of the chiral-anomaly form factors in each sector is the same
\begin{equation}
[\mathcal{A}_{XXX}]=[\mathcal{A}_{XgX}]=[\mathcal{A}_{ggX}]=2\,.
\end{equation}
Using this and the fact that the polarizations are transverse, $p_1\cdot\varepsilon_1=p_2\cdot\varepsilon_2=0$, we can easily provide a basis of independent building blocks for each sector. Likewise, taking the matter fields in a generic representation $r$, the basis of independent color factors involves the fully symmetric $d_r^{abc}=\tr\,t_r^a\{t_r^b,t_r^c\}$ and the fully antisymmetric $f^{abc}=-i\tr\,t_r^a[t_r^b,t_r^c]/C_r$ for three color indices; $\tr t_r^a t_r^b=C_r \delta^{ab}$ for two color indices; and $\tr t_r^a$ for one color index, which vanishes if the gauge group is nonabelian. See \app{app:color} for our conventions on the color generators. 
In the form factors, we write $r_X$ for the representation of the matter fields that couple to $X$. Without loss of generality, we may thus write
\begin{subequations}\label{eq:AchiralAnsatz}
\begin{align}
\mathcal{A}^{abc}_{XXX} = & \big(a\,d_{r_X}^{abc}+a'f^{abc}\big)\big\{a_1(\varepsilon_1\cdot p_2)(\varepsilon_2\cdot p_1)+a_2(p_1\cdot p_2)(\varepsilon_1\cdot\varepsilon_2)+a_3\,\LC(\varepsilon_1,\varepsilon_2,p_1,p_2)\nn\\* & \qquad \qquad \qquad \quad
+\Lambda^2 a_4\, (\varepsilon_1\cdot\varepsilon_2)\big\}\,,\label{eq:AchiralAnsatzXXX}\\
\kappa^{-1}\mathcal{A}^{ab}_{XgX} = & C_{r_X}\delta^{ab}\big\{b_1(\varepsilon_1\cdot p_2)(\varepsilon_2\cdot p_1)^2+b_2(p_1\cdot p_2)(\varepsilon_1\cdot \varepsilon_2)(p_1\cdot\varepsilon_2)\nn\\*& \qquad\quad
+b_3\,\LC(\varepsilon_1,\varepsilon_2,p_1,p_2)(p_1\cdot\varepsilon_2)
+\Lambda^2b_4\,(\varepsilon_1\cdot \varepsilon_2)(p_1\cdot \varepsilon_2)\big\}\,,\label{eq:AchiralAnsatzXgX}\\
\kappa^{-2}\mathcal{A}^a_{ggX} = & \tr(t_{r_X}^a)\big\{c_1(\varepsilon_1\cdot p_2)^2(\varepsilon_2\cdot p_1)^2+c_2(p_1\cdot p_2)(\varepsilon_1\cdot\varepsilon_2)(\varepsilon_1\cdot p_2)(\varepsilon_2\cdot p_1)\nn \\* &
+c_3(p_1\cdot p_2)^2(\varepsilon_1\cdot\varepsilon_2)^2+c_4 \,\LC(\varepsilon_1,\varepsilon_2,p_1,p_2)(\varepsilon_1\cdot p_2)(\varepsilon_2\cdot p_1)\nn\\* &
+c_5\,\LC(\varepsilon_1,\varepsilon_2,p_1,p_2)(p_1\cdot p_2)(\varepsilon_1\cdot\varepsilon_2)+ \Lambda^4 c_6\,(\varepsilon_1\cdot \varepsilon_2)^2+\Lambda^2 c_7\,(p_1\cdot p_2)(\varepsilon_1\cdot \varepsilon_2)^2\nn\\* &
+\Lambda^2 c_8 (p_1\cdot \varepsilon_2)(p_2\cdot \varepsilon_1)(\varepsilon_1\cdot \varepsilon_2)+\Lambda^2 c_9\,\LC(\varepsilon_1,\varepsilon_2,p_1,p_2)(\varepsilon_1\cdot \varepsilon_2)\big\}\,,\label{eq:AchiralAnsatzggX}
\end{align}
\end{subequations}
where $\LC$ is the fully antisymmetric Levi-Civita tensor and $\LC(a,b,c,d)\coloneqq\LC_{\mu\nu\rho\sigma}a^\mu b^\nu c^\rho d^\sigma$. Note that the $c_4$ and $c_5$ terms in \eqn{eq:AchiralAnsatzggX} are independent, and any other $\mathcal{P}$-odd term is related to them by the Schouten identity. For the more complicated cases that we will encounter later on, obtaining a basis of $\mathcal{P}$-odd form factors may be difficult. We showcase our systematic procedure in \app{app:Schouten}. We also have introduced an arbitrary dimensionful scale $\Lambda$ to keep the coefficients dimensionless.
Additionally, since $p_1\cdot p_2\neq0$ at this stage, in principle, each term of the bootstrap should be multiplied by a tower of higher-order terms of the form
\begin{equation}
1+\sum_{n>0} \alpha_n\frac{(p_1\cdot p_2)^n}{\Lambda^{2n}}\,,\label{eq:NonMinCoup}
\end{equation}
where $\alpha_n$ are dimensionless. However, in the end we will take $p_3^2=2\, p_1\cdot p_2=0$. The fully on-shell three-point bootstrap is thus oblivious to these higher-order corrections, and we omit them here and in the rest of the paper.
Including a factor of the form~\eqref{eq:NonMinCoup} (with different coefficients) in each term of ~\eqref{eq:AchiralAnsatz} accounts for all possible higher-order form factors. Indeed, the only invariants that contain momenta and survive at $p_3^2\neq0$ are $\varepsilon_1\cdot p_2$, $\varepsilon_2\cdot p_1$, $\varepsilon_1\cdot \varepsilon_2$, $p_1\cdot p_2$ and $\LC(\varepsilon_1,\varepsilon_2,p_1,p_2)$, but the number of polarizations limits how many of them can appear. The ansatz~\eqref{eq:AchiralAnsatz} already saturates this limit. Every structure of higher dimension therefore contains at least one factor of $p_1\cdot p_2$. This remains true for the Weyl and diffeomorphism anomalies. The only exception occurs for the Lorentz anomaly, where two more momenta can sit on the free indices, and we treat it explicitly in \sec{sec:var_lor}.

The ansatzes~\eqref{eq:AchiralAnsatz} do not necessarily correspond to gauge/diffeomorphism-invariant operators. Owing to our assumption~\ref{Covariant}, the form factors must be invariant under the shift $\varepsilon_i\to \varepsilon_i+\theta_ip_i$, $\forall \theta_i$. These are the gauge constraints (GC), which we derive in \app{sec:gauge-constraints}. For example, the gauge variation of $\mathcal{A}_{XXX}$ is
\begin{align}
\delta_{\theta}\mathcal{A}^{abc}_{XXX}=\big(a\,d_{r_X}^{abc}+a' f^{abc}\big)\big[&(a_1+a_2)(p_1\cdot p_2)\big(\theta_1 (\varepsilon_2\cdot p_1)+\theta_2(\varepsilon_1\cdot p_2)\big)+a_3\times 0\nn\\
&+\Lambda^2 a_4\,(\theta_1 (p_1\cdot \varepsilon_2)+\theta_2 (p_2\cdot\varepsilon_1))+\mathcal{O}(\theta_{1,2}^2)\big]\,,
\end{align}
which yields the constraints $a_1+a_2=0$ and $a_4=0$. Likewise, for $\mathcal{A}_{ggX}$ we straightforwardly find that gauge-invariance requires $c_2+2\,c_1=0$, $c_3=c_1$, $c_4+c_5=0$ and $c_6=c_7=c_8=c_9=0$. Importantly, for the cross-sector $\mathcal{A}_{XgX}$ we find that the only possible solution for a gauge-invariant amplitude is the trivial solution $b_1=b_2=b_3=b_4=0$. Note that these constraints yield a gauge/diffeomorphism-invariant amplitude at all orders in $\theta_{1,2}$. Keeping $p_3^2=2 p_1\cdot p_2\neq0$ is essential here, since on the strict three-point kinematics the terms associated with the $b_1$ and $b_3$ structures are gauge-invariant, since their variation is proportional to $p_1\cdot p_2$.

With these conditions, we may now put the third leg on shell, \ie $p_3^2=0$, which gives
\begin{subequations}\label{eq:BootstrapGaugeinv}
\begin{align}
\mathcal{A}^{abc}_{XXX}&=\big(a\,d_{r_X}^{abc}+a' f^{abc}\big)\big[a_1(\varepsilon_1\cdot p_2)(\varepsilon_2\cdot p_1)+a_3\,\LC(\varepsilon_1,\varepsilon_2,p_1,p_2)\big]\,,\label{eq:AchiralXXXBS1}\\
\mathcal{A}^{ab}_{XgX}&=0\,,\label{eq:AchiralXgXBS1}\\
\mathcal{A}^a_{ggX}&=\kappa^2\tr(t_{r_X}^a)\big[c_1(\varepsilon_1\cdot p_2)^2(\varepsilon_2\cdot p_1)^2 +c_4\,\LC(\varepsilon_1,\varepsilon_2,p_1,p_2)(\varepsilon_1\cdot p_2)(\varepsilon_2\cdot p_1)\big]\label{eq:AchiralhhXBS1}\,.
\end{align}
\end{subequations}
Importantly, all the structures with dimensionful coefficients vanish on shell with the gauge-invariance constraint. For the form factors with a coefficient $\Lambda^k$, $k>0$, it is straightforward to check that this property holds in all sectors of all anomalies (see also \app{app:1pt2pt=0}). We therefore devise an additional bootstrap rule that will greatly simplify the procedure, although we emphasize that it is not an assumption and can be checked explicitly as we did above:
\begin{description}
\item[\namedlabel{LowerDim}{(LDO)\;\!}] The lower-dimensional operators, whose coefficients have strictly positive mass dimension $\Lambda^{k>0}$ after extracting the $\kappa$ dependence, do not contribute to the on-shell three-point covariant-anomaly bootstrap.\footnote{Note that one cannot have $\Lambda=\kappa^{-1}$ since the powers in $\kappa$ are not free. Indeed, they are tied to the number of graviton legs since $\Gamma$ is a function of $\kappa\, h$: $\Gamma[g]=\Gamma[\kappa h]$.}
\end{description}

The next step is to use the invariance of the three-point functions~\eqref{eq:Achiral} under the commutation of the bosonic field variation:
\begin{subequations}
\begin{align}
\mathcal{A}^{abc}_{XXX}(1^{h_1}\!,2^{h_2}\!,3)&=\mathcal{A}^{bac}_{XXX}(2^{h_2}\!,1^{h_1}\!,3)\,,\\
\mathcal{A}^{a}_{ggX}(1^{h_1}\!,2^{h_2}\!,3)&=\mathcal{A}^{a}_{ggX}(2^{h_2}\!,1^{h_1}\!,3)\,.
\end{align}   
\end{subequations}
$\mathcal{A}_{ggX}$ is symmetric under this exchange such that this Bose symmetry is respected. However for $\mathcal{A}_{XXX}$ the momentum part is symmetric under $1\leftrightarrow2$ but not the color factor since  $f^{bac}=-f^{abc}$. 
Bose symmetry therefore implies $a'=0$ such that the anomaly is proportional to $d_{r_X}^{abc}$:
\begin{equation}
\mathcal{A}^{abc}_{XXX}=d_{r_X}^{abc}\big[\tilde{a}_1(\varepsilon_1\cdot p_2)(\varepsilon_2\cdot p_1)+\tilde{a}_3\,\LC(\varepsilon_1,\varepsilon_2,p_1,p_2)\big]\label{eq:AchiralXXXBS3}\,.
\end{equation}
The color structure already carries a first piece of information about which type of particle can contribute, since $d^{abc}_r$ vanishes identically for any representation that is real or pseudoreal. Indeed, in such a representation the generators can be chosen to satisfy $(t^a_r)^{\top}=-S\,t^a_r\,S^{-1}$ for some fixed matrix $S$, and then
\begin{equation}
d_r^{abc}=\tr\!\big(t^a_r\{t^b_r,t^c_r\}\big)
=\tr\!\big(t^a_r\{t^b_r,t^c_r\}\big)^{\top}
=-\tr\!\big(\{t^c_r,t^b_r\}\,t^a_r\big)=-d_r^{abc}\,.
\label{eq:dsymm}
\end{equation}
This is, for example, the case of the adjoint representation. Therefore, gauge bosons and ghosts do not contribute to \eqn{eq:AchiralXXXBS3}, and the form factor is entirely due to matter fields in a complex representation of the gauge group.

\begin{table}[t]
\centering
\begin{tabular}{c||c|c|c|c|c|c}
             &  $V^\mu_{i\bar\jmath}$ &  $A^\mu_{i\bar\jmath}$ &  $L^\mu_{i\bar\jmath}$ &  $R^\mu_{i\bar\jmath}$ & $\partial_\mu$ & $\gamma_5$ \\ \hline \hline
$\mathcal{C}$   & $-V^\mu_{j\bar\imath}$ & $+A^\mu_{j\bar\imath}$ & $-\frac{g_\text{R}}{g_\text{L}} R^\mu_{j\bar\imath}$ & $-\frac{g_\text{L}}{g_\text{R}} L^\mu_{j\bar\imath}$ & $+\partial_\mu$ & $-\gamma_5^\top\phantom{\big|}\!$ \\
$\mathcal{P}$   & $+V_{\mu i\bar\jmath}$ & $-A_{\mu i\bar\jmath}$ & $+\frac{g_\text{R}}{g_\text{L}} R_{\mu i\bar\jmath}$ & $+\frac{g_\text{L}}{g_\text{R}} L_{\mu i\bar\jmath}$ & $+\partial^\mu$ & $-\gamma_5$ \\
${\cal T}$   & $+V_{\mu i\bar\jmath}$ & $+A_{\mu i\bar\jmath}$ & $+L_{\mu i\bar\jmath}$ & $+R_{\mu i\bar\jmath}$ & $-\partial^\mu$ & $+\gamma_5$ \\
${\cal CPT}$ & $-V^\mu_{j\bar\imath}$ & $-A^\mu_{j\bar\imath}$ & $-L^\mu_{j\bar\imath}$ & $-R^\mu_{j\bar\imath}$ & $-\partial_\mu$ & $+\gamma_5^\top$ \\
\end{tabular}
\caption{Action of $\mathcal{C}$, $\mathcal{P}$, ${\cal T}$ and ${\cal CPT}$ on the gauge fields, the derivative and $\gamma_5$, as relevant for the matter kinetic terms.
}
\label{tab:CPT1}
\end{table}

Which matter fields these can be is decided by the discrete symmetries. The transformation rules that we need are collected in \tabs{tab:CPT1}{tab:CPT2}. Let us consider the properties of the so far generic gauge field $X$ under the discrete symmetries $\mathcal{C}$, $\mathcal{P}$ and $\mathcal{T}$. If it is a vector gauge field $X=V$, then under charge conjugation $\mathcal{C} V_\mu=-V^\top_\mu$ where $\top$ indicates the transposition, or equivalently $\mathcal{C} V^a_\mu=-V^a_\mu$ and on the generators $\mathcal{C} t_r^a=(t_r^a)^\top$.  According to \eqn{eq:AchiralXXXBS3}, $\mathcal{A}^{abc}_{VVV}$ thus is invariant under $\mathcal{C}$. If the theory is classically $\mathcal{C}$-invariant, then as per our assumption \ref{CParity} we also have $\mathcal{C}\Gamma=\Gamma$, and therefore \eqn{eq:AchiralXXX} implies that $\mathcal{A}_{VVV}$ must flip sign under $\mathcal{C}$. These conditions can only be satisfied if the amplitude is vanishing when only vector fields are involved, and the theory is classically $\mathcal{C}$-invariant:
\begin{equation}
    \mathcal{A}^{abc}_{VVV}(1^{h_1}\!,2^{h_2}\!,3)=0.
\end{equation}
This can be regarded as a generalization of the Furry theorem for nonabelian gauge fields.

\begin{table}[t]
\centering
\begin{tabular}{c||c|c|c|c}
    &~$\mathcal{C}$ {\scriptsize (unitary)}~&~$\mathcal{P}$ {\scriptsize (unitary)}~&~${\cal T}$ {\scriptsize (antiunitary)}~&~${\cal CPT}$ \\ \hline \hline
$t^a_{i\bar\jmath}$ & $t^a_{j\bar\imath}$~~& $t^a_{i\bar\jmath}$ {\scriptsize (inv.)} & $t^a_{i\bar\jmath}$ {\scriptsize (inv.)} & $t^a_{j\bar\imath}$ \\
$p^\mu$ & $p^\mu$~{\scriptsize (inv.)} & $p_\mu$ & $p_\mu$ & $~p^\mu$~{\scriptsize (inv.)}\!\\
$\varepsilon_{p,\pm}^\mu$ & $\varepsilon_{p,\pm}^\mu$~{\scriptsize (inv.)} & $\varepsilon^\mp_{p\mu}$ & $\varepsilon^\pm_{p\mu}$ & $\varepsilon_{p,\mp}^\mu$ \\
$\LC_{\mu\nu\rho\sigma}$ & $\LC_{\mu\nu\rho\sigma}$ {\scriptsize (inv.)} & $-\LC^{\mu\nu\rho\sigma}$ & $-\LC^{\mu\nu\rho\sigma}$ & $\LC_{\mu\nu\rho\sigma}$ {\scriptsize (inv.)} \\
$i$ &~$i$~~~\;{\scriptsize (inv.)} &~$i$~~{\scriptsize (inv.)} & $-i$ & $-i$ \\
\end{tabular}
\caption{Action of $\mathcal{C}$, $\mathcal{P}$,  ${\cal T}$ and ${\cal CPT}$ on the bootstrap building blocks.
}
\label{tab:CPT2}
\end{table}

We are thus naturally led to consider chiral matter coupling to an axial-vector field $A^a_\mu t^a_{r_A}$, since under charge conjugation $\mathcal{C}A^a_\mu=A^a_\mu$, and the theory is in general not classically $\mathcal{C}$-invariant. 
We first consider matter fields of spin 0 and of spin 1. Let $\varphi$ be such a field in the representation $r$. Regardless of the nonminimal couplings, gauge invariance requires the minimal coupling terms to complement the kinetic term of~$\varphi$ via the covariant derivative defined as
\begin{equation}
D_\mu \varphi \coloneqq \partial_\mu \varphi - ig X^a_\mu t_r^a \varphi\,, \qquad
D_\mu \widetilde\varphi \coloneqq \partial_\mu \widetilde\varphi + ig \widetilde\varphi\,t_r^a X^a_\mu\,.
\label{eq:CovariantDerivative}
\end{equation}
Here $\widetilde\varphi$ is the dual field with the opposite charge.
$\mathcal{C}$ invariance makes these derivatives transform into each other in the same way as the corresponding fields, so $X^\mu$ must be a vector (and not an axial vector).
This implies that for spin-0 and spin-1 the only arising possible anomaly is $\mathcal{A}_{VVV}$, which we showed above to vanish.\footnote{Note that if a spin-0 or spin-1 field couples to an axial vector via a nonminimal coupling, it will not appear in the on-shell bootstrap, since any contribution suppressed by a scale vanishes at three points (see discussion around \eqn{eq:NonMinCoup}).}

A spin-$1/2$ field is different, because it has two independent chiral components, and the two bilinears $\bar\Psi\gamma^\mu\Psi$ and $\bar\Psi\gamma^\mu\gamma_5\Psi$ have opposite charge-conjugation parity. A Dirac fermion in the representation $r$ can be coupled to a vector and an axial field at the same time:
\begin{equation}
D_\mu\Psi=\big[\partial_\mu-ig_VV^a_\mu t^a_r-ig_AA^a_\mu t^a_r\gamma_5\big]\Psi\,,
\label{eq:DiracCov}
\end{equation}
and this coupling is invariant under $\mathcal{C}$ according to the rules of \tab{tab:CPT1}. In terms of the chiral components $\Psi=(\psi_L,\psi_R)$, the two chiralities see different gauge-field combinations:
\begin{equation}
g_LL^a_\mu:=g_VV^a_\mu-g_AA^a_\mu\,,\qquad g_RR^a_\mu:=g_VV^a_\mu+g_AA^a_\mu\,,
\label{eq:LRfromVA}
\end{equation}
which are the left and right fields of \tab{tab:CPT1}. The presence of an axial field is therefore equivalent to gauging the two chiralities independently, as written in \eqn{eq:LRminimal} below. A Dirac mass term $m\bar\Psi\Psi=m(\bar\psi_L\psi_R+\bar\psi_R\psi_L)$ is, however, invariant only under the common vector transformation. In a massive theory, the axial transformation is not a classical symmetry, so by assumption~\ref{ClassicalSymmetry} it is out of the scope of this paper, and the only available form factor is the vanishing $\mathcal{A}_{VVV}$. We conclude that the chiral gauge anomaly requires massless fermions whose left- and right-handed components are gauged independently, and that these are the only fields that contribute to it. By one-loop additivity~\ref{OneLoop}, the contributions of different fermions simply add up, so it is enough to bootstrap one Weyl fermion at a time and to sum over the field content at the end.

Additionally, note that a vectorially gauged Dirac fermion can exhibit a global axial anomaly, as we will see below. In that case, the relevant three-point function is $\mathcal{A}_{VVA}$. It is obtained by coupling the Dirac fermion to an axial field that is \emph{not physical} and is set to zero after the functional variation, so that it only serves as an external source. In this case, we are free to set $g_A=1$. Making a global symmetry temporarily local is customary when deriving Noether currents.

\subsection{Adler--Bell--Jackiw anomaly}
\label{sec:ABJ}
Let us consider the anomaly in a global abelian axial current in the presence of vector gauge fields:
\begin{equation}
\mathcal{A}^{ab}_{VVA}\,\hat\delta({\textstyle\sum_i}p_i) \coloneqq -i\varepsilon^{h_1}_{1,\mu}\ep^{h_2}_{2,\nu}p_{3,\lambda}\frac{\de^3\Ga}{\de V^a_\mu(p_1)\de V^b_\nu(p_2)\de A_\la(p_3)}\bigg|^{\text{cov}}_{X=0,\,g=\eta}\,.\label{eq:Avva}\;
\end{equation}
Since the legs 1 and 2 are identical, Bose symmetry $1\leftrightarrow2$ holds and the bootstrap is similar to \eqn{eq:AchiralXXXBS3}:
\begin{equation}
\mathcal{A}^{ab}_{VVA}=C_{r_V} \delta^{ab}\big[d_1(\varepsilon_1\cdot p_2)(\varepsilon_2\cdot p_1)+d_2\,\LC(\varepsilon_1,\varepsilon_2,p_1,p_2)\big]\,.
\label{eq:ABJBS}
\end{equation}
Here the two-index color factor is written as the full trace $\tr(t^a_{r_V}t^b_{r_V})=C_{r_V}\delta^{ab}$. At one loop, the color dependence of every diagram is a trace over the loop representation multiplied by a kinematic integral that is the same as for a unit-charge fermion. Extracting the full trace and the couplings therefore leaves behind numbers $d_{1,2}$ that do not depend on the representation $r$. The same convention is used for $d^{abc}_r$ and $\tr t^a_r$ throughout.

If the theory is classically $\mathcal{C}$-invariant, then so is the effective action as per our assumption~\ref{CParity}, and the amplitude~\eqref{eq:Avva} is now $\mathcal{C}$-invariant. On the other hand, the amplitude bootstrap~\eqref{eq:ABJBS} is $\mathcal{C}$-invariant as well. This amplitude is therefore not ruled out by~\ref{CParity}.

Let us now make use of the parity behavior of the fields $\mathcal{P}V_\mu=V^\mu$ and $\mathcal{P}A_\mu=-A^\mu$. Again, assuming a classically $\mathcal{P}$-invariant theory and using~\ref{CParity}, the amplitude defined by \eqn{eq:Avva} flips helicities and overall sign under $\mathcal{P}$. On the other hand, $\mathcal{P}$ acts on \eqn{eq:ABJBS} according to \tab{tab:CPT2}: the helicities are flipped and the term involving the Levi-Civita tensor also flips sign. This implies that only the structure involving the Levi-Civita tensor is allowed, \ie $d_1=0$. 
We are thus left with the Adler--Bell--Jackiw anomaly~\cite{Adler:1969gk,Bell:1969ts}, the violation of an abelian axial symmetry in the presence of vector fields, which we have bootstrapped to
\begin{equation}
\mathcal{A}^{ab}_{VVA}(1^{h_1}\!,2^{h_2}\!,3)=C_1\,g_V^2\,C_{r_V}\delta^{ab}\,\LC(\varepsilon_1,\varepsilon_2,p_1,p_2)\,,
\label{eq:ABJresult}
\end{equation}
where $C_1$ is a dimensionless coefficient, and we set $g_A=1$. At this stage, we are free to restore the gauge coupling $g_V$ since it is a dimensionless constant. It remains to show that $C_1$ is real. This is where the antiunitary transformations enter. The theory is invariant under $\mathcal{CPT}$ by assumption~\ref{CPT}. Reading the transformation of the definition~\eqref{eq:Avva} from \tab{tab:CPT1}, each of the three gauge fields contributes a sign, the explicit factor of~$i$ contributes a fourth one, the momenta are unchanged and the helicities are flipped. Hence
\begin{equation}
\mathcal{CPT}\,\mathcal{A}^{ab}_{VVA}(1^{h_1}\!,2^{h_2}\!,3)=\mathcal{A}^{ab}_{VVA}(1^{-h_1}\!,2^{-h_2}\!,3)
=C_1\,g_V^2\,C_{r_V}\delta^{ab}\,\LC(\varepsilon^{-h_1}_1\!,\varepsilon^{-h_2}_2\!,p_1,p_2)\,,
\label{eq:CPTABJdef}
\end{equation}
where we have used that $\delta^{ab}$ is insensitive to the transposition of the generators. Acting with $\mathcal{CPT}$ on the right-hand side of \eqn{eq:ABJresult} instead conjugates the constant, flips the helicities of the polarizations and leaves the Levi-Civita contraction otherwise invariant, since all four vectors keep their index position,
\begin{equation}
\mathcal{CPT}\,\mathcal{A}^{ab}_{VVA}(1^{h_1}\!,2^{h_2}\!,3)=C_1^{*}\,g_V^2\,C_{r_V}\delta^{ab}\,\LC(\varepsilon^{-h_1}_1\!,\varepsilon^{-h_2}_2\!,p_1,p_2)\,.
\label{eq:CPTABJansatz}
\end{equation}
The two results agree only if $C_1\in\mathbb{R}$. In the present $\mathcal{C}$- and $\mathcal{P}$-invariant setting, time reversal alone gives the same conclusion: under $\mathcal{T}$ the definition picks up a sign from the explicit $i$ only, while the ansatz picks up a sign from the Levi-Civita contraction and has its constant conjugated.\footnote{Note that no explicit factor of~$i$ multiplies the Levi-Civita structure in \eqn{eq:ABJresult}. In the spinor-helicity formulation of \cite{Kakkad:2026ynv} the same anomaly reads $iC\langle12\rangle^2$ and $-iC[12]^2$ with a real $C$. The factor of~$i$ there belongs to the kinematics and not to the constant, as we show in \eqn{eq:duality} below.}

\subsection{Axial-gravitational anomaly}
\label{sec:axialgrav}
The pure-gravity sector~\eqref{eq:AchiralhhXBS1} is treated in the same way. The gauge field on leg~3 must be abelian, since $\tr t^a_r$ vanishes for a nonabelian group, and we again consider a classically $\mathcal{C}$- and $\mathcal{P}$-invariant theory, \ie a Dirac fermion gauged vectorially as in \eqn{eq:DiracCov}, whereas the axial field is again not gauged and serves as a source for the global axial current. Charge conjugation leaves the metric perturbation invariant. For a vector field on leg~3, the amplitude three-point function~\eqref{eq:AchiralhhX} flips sign under $\mathcal{C}$, but not the ansatz~\eqref{eq:AchiralhhXBS1}, which implies $\mathcal{A}_{ggV}=0$. However, $\mathcal{A}_{ggA}\neq0$ since the three-point function and the ansatz are both $\mathcal{C}$-invariant. Moreover, parity flips the sign of \eqn{eq:AchiralhhX} for $X=A$, while when acting on the ansatz it flips the helicities and only the sign of the Levi-Civita term. As for the ABJ anomaly above, this sets $c_1=0$. We are left with the mixed axial-gravitational anomaly~\cite{Delbourgo:1972xb,Eguchi:1976db,Alvarez-Gaume:1983ihn} for a global abelian axial current:
\begin{equation}
\mathcal{A}^{a=1}_{ggA}(1^{h_1}\!,2^{h_2}\!,3)=C'\kappa^2\LC(\varepsilon_1,\varepsilon_2,p_1,p_2)\,(\varepsilon_1\cdot p_2)(\varepsilon_2\cdot p_1)\,,
\label{eq:AhhAresult}
\end{equation}
Under $\mathcal{CPT}$, the two metric legs are invariant, the axial field and the explicit $i$ each flip sign, and the helicities are flipped. The three-point function~\eqref{eq:AchiralhhX} transforms into itself with opposite helicities. On the other hand, the ansatz~\eqref{eq:AhhAresult} transforms into itself with opposite helicities, plus $C'$ is complex-conjugated. Consistency thus requires that $C'\in\mathbb{R}$.

\subsection{Chiral gauge anomaly}
\label{sec:ChiralGauge}
In the examples above, we assumed that the theory was classically $\mathcal{C}$- and $\mathcal{P}$- invariant. In the following, we relax this assumption. For simplicity, let us consider the combination of gauge fields such that the left- and right-handed spinors decouple at leading order. That is to say, their minimal couplings to the gauge fields are independent from each other
\begin{equation}
\bar\psi_L \bar\sigma^\mu D_\mu \psi_L = \bar\psi_L\bar\sigma^\mu[\partial_\mu\!- ig_\text{L} L^{a}_\mu t_{r_L}^a] \psi_L ,\qquad
\bar\psi_R\sigma^\mu D_\mu \psi_R=
\bar\psi_R\sigma^\mu [\partial_\mu\!- ig_\text{R} R^a_\mu t_{r_R}^a] \psi_R\,,\label{eq:LRminimal}
\end{equation}
where the $\mathcal{C}$ and $\mathcal{P}$ properties of $R$ and $L$ are given in \tab{tab:CPT1}.
Of course, the left- and right-handed fermions may still couple to each other via higher-order operators suppressed by an intrinsic scale. However, as argued earlier the fully on-shell final result with $p_3^2=0$ is oblivious to these higher-order corrections at three points.  Therefore, only the leading-order minimal coupling~\eqref{eq:LRminimal} contributes, and left-right mixing amplitudes, such as $\mathcal{A}_{LLR}$ or $\mathcal{A}_{RRL}$, vanish.

Since legs 1 and 2 are identical in both $\mathcal{A}_{LLL}$ and $\mathcal{A}_{RRR}$, Bose symmetry $1\leftrightarrow2$ still holds and the bootstrap~\eqref{eq:AchiralXXXBS3} applies. For a single left-handed and a single right-handed fermion, we thus have
\begin{subequations}\label{eq:AchiralLR}
\begin{align}
\mathcal{A}^{abc}_{LLL}(1^{h_1}\!,2^{h_2}\!,3) & = g_L^3d_{r_L}^{abc}\big[a_1(\varepsilon_1\cdot p_2)(\varepsilon_2\cdot p_1)+a_2\,\LC(\varepsilon_1,\varepsilon_2,p_1,p_2)\big]\,,\label{eq:AchiralLLL}\\
\mathcal{A}^{abc}_{RRR}(1^{h_1}\!,2^{h_2}\!,3) & = g_R^3d_{r_R}^{abc}\big[a'_1(\varepsilon_1\cdot p_2)(\varepsilon_2\cdot p_1)+a'_2\,\LC(\varepsilon_1,\varepsilon_2,p_1,p_2)\big]\label{eq:AchiralRRR}\,.
\end{align}
\end{subequations}
The coefficients are named anew and should not be confused with those of \eqn{eq:AchiralAnsatz}. The numbers $a_{1,2}$ and $a'_{1,2}$ are universal. As explained below \eqn{eq:ABJBS}, the color dependence of a one-loop diagram is a trace over the loop representation times a kinematic integral identical to the one of a unit-charge fermion. Bose symmetry has fixed this trace to be $d^{abc}_{r}$, which we have factored out together with the coupling. What remains cannot depend on $r_L$, $r_R$, $g_L$ or $g_R$. This allows us to determine the four universal numbers in a special configuration and then to use the result for arbitrary chiral field content.

For generic representations, the theory is neither $\mathcal{C}$- nor $\mathcal{P}$-invariant classically. By assumption~\ref{CParity}, we then have no information on how $\Gamma$ transforms, and the definition~\eqref{eq:AchiralXXX} with $X=L$ or $X=R$ yields no constraint. Since the unknown coefficients are universal, as argued above, we are free to restrict the bootstrap~\eqref{eq:AchiralLR} to the specific configuration where $r_L=r_R=r$ to fix them. The classical action is then invariant under $\mathcal{C}$ and $\mathcal{P}$  since the gauge fields transform according to \tab{tab:CPT1}, and the \ref{CParity} assumption implies that $\Gamma[L,R]$ is $\mathcal{C}$- and $\mathcal{P}$-invariant. In this configuration, we may also switch off the axial combination of the gauge fields, $g_L L^a_\mu=g_R R^a_\mu=g_V V^a_\mu$, which turns the fermion into a vectorially gauged Dirac fermion. By one-loop additivity~\ref{OneLoop}, the effective action is the sum of a left-handed and right-handed contribution, $\Gamma[L,R]=\Gamma_L[L]+\Gamma_R[R]$, since the two chiralities do not mix at this order. The chain rule then relates the three-point function of the vector field to those of the chiral fields:
\begin{equation}
\frac{g^3}{g_L^3}\mathcal{A}^{abc}_{LLL}+\frac{g^3}{g_R^3}\mathcal{A}^{abc}_{RRR}\bigg|_{r_L=r_R}\!=\mathcal{A}^{abc}_{VVV}=0
\qquad\Rightarrow\qquad a'_1=-a_1\,,\qquad a'_2=-a_2\,,
\label{eq:projection}
\end{equation}
where the right-hand side vanishes by the charge-conjugation argument given above. Note that this step requires $r_L=r_R$ but not $g_L=g_R$, as the couplings were factored out of the ansatz.

Likewise, in this set-up we may use $\mathcal{P}\Gamma=\Gamma$. Acting on \eqn{eq:AchiralXXX} with $X=L$ gives
\begin{align}
    \mathcal{P}\mathcal{A}^{abc}_{LLL}(1^{h_1}\!,2^{h_2}\!,3)&=\frac{g_L^3}{g_R^3}\mathcal{A}^{abc}_{RRR}(1^{-h_1}\!,2^{-h_2}\!,3)\label{eq:ALLLP1}\\*
    &=g_L^3 d^{abc}_r\big[{-}a_1(\varepsilon^{-h_1}_1\!\cdot p_2)(\varepsilon_2^{-h_2}\!\cdot p_1)-a_2\,\LC(\varepsilon^{-h_1}_1\!,\varepsilon_2^{-h_2},p_1,p_2)\big]\,.\nn
\end{align}
On the other hand, when acting on the bootstrapped amplitude we find
\begin{align}
\label{eq:ALLLP2}
\mathcal{P}\mathcal{A}^{abc}_{LLL}(1^{h_1}\!,2^{h_2}\!,3)&=\mathcal{P}g_L^3d_{r_L}^{abc}\big[a_1(\varepsilon^{h_1}_1\cdot p_2)(\varepsilon_2^{h_2}\cdot p_1)+a_2\,\LC(\varepsilon^{h_1}_1,\varepsilon_2^{h_2},p_1,p_2)\big]\\*
&=g_L^3 d^{abc}_{r}\big[a_1(\varepsilon^{-h_1}_1\cdot p_2)(\varepsilon_2^{-h_2}\cdot p_1)-a_2\,\LC(\varepsilon^{-h_1}_1\!,\varepsilon_2^{-h_2},p_1,p_2)\big]\,,\nn
\end{align}
where the flip of sign in the second term occurs due to the Levi-Civita tensor.
Comparing \eqns{eq:ALLLP1}{eq:ALLLP2}, we find that $a_1$ must vanish. Due to the universality of the coefficients, these results also hold for $r_L\neq r_R$ and $g_L L^a_\mu\neq g_R R^a_\mu$.

Finally, we use the \ref{CPT} assumption to fix the reality of the remaining coefficient. \Eqn{eq:AchiralXXX} with $X=L$ (or $X=R$) is invariant under ${\cal CPT}$ up to flipping helicities according to \tab{tab:CPT1}
\begin{equation}
\mathcal{CPT}\,\mathcal{A}^{abc}_{LLL}(1^{h_1}\!,2^{h_2}\!,3)=\mathcal{A}^{abc}_{LLL}(1^{-h_1}\!,2^{-h_2}\!,3)
=g_L^3d^{abc}_{r_L}\,a_2\,\LC(\varepsilon^{-h_1}_1\!,\varepsilon^{-h_2}_2\!,p_1,p_2)\,.
\label{eq:CPTLLLdef}
\end{equation}
On the other hand, \eqn{eq:AchiralLR}, with the constraints $a_1=a_1'=0$ and $a_2'=-a_2$ determined above transforms as
\begin{equation}
\mathcal{CPT}\,\mathcal{A}^{abc}_{LLL}(1^{h_1}\!,2^{h_2}\!,3)=g_L^3d^{abc}_{r_L}\,a_2^{*}\,\LC(\varepsilon^{-h_1}_1\!,\varepsilon^{-h_2}_2\!,p_1,p_2)\,,
\label{eq:CPTLLLansatz}
\end{equation}
according to \tab{tab:CPT2}. Comparing these two equations, we find that $a_2\coloneqq C$ is real. Summing over the massless Weyl fermions of the theory by one-loop additivity~\ref{OneLoop}, each with its own coupling and representation, the chiral gauge anomaly form factors in their most general form are
\begin{subequations} \begin{align}
\mathcal{A}^{abc}_{LLL}(1^{h_1}\!,2^{h_2}\!,3) & = C\sum_{\substack{\text{\scriptsize left Weyl}\\\text{\scriptsize fermions }\chi}}g_{\chi}^3d_{r_\chi}^{abc}\LC(\varepsilon^{h_1}_1\!, \varepsilon^{h_2}_2\!,p_1,p_2)\,,\\
\mathcal{A}^{abc}_{RRR}(1^{h_1}\!,2^{h_2}\!,3) & = -C\sum_{\substack{\text{\scriptsize right Weyl}\\\text{\scriptsize fermions }\eta}}g_{\eta}^3d_{r_\eta}^{abc}\LC(\varepsilon^{h_1}_1\!, \varepsilon^{h_2}_2\!,p_1,p_2)\,.
\end{align} \label{eq:chiralresult}%
\end{subequations}
Both expressions vanish for mixed helicities, $h_1=-h_2$, since the Levi-Civita contraction of a self-dual with an anti-self-dual linearized field strength is zero (see \eqn{eq:duality} below). For a single set of gauge fields coupling to both chiralities, $L^a_\mu=R^a_\mu$, the two contributions combine into one form factor, and the requirement that it vanishes is the gauge-anomaly cancellation condition~\cite{Bouchiat:1972iq,Gross:1972pv,Green:1984sg}
\begin{equation}
\sum_{\text{left }\chi}g_\chi^3\,d^{abc}_{r_\chi}-\sum_{\text{right }\eta}g_\eta^3\,d^{abc}_{r_\eta}=0\,.
\label{eq:cancellation}
\end{equation}
Finally, using the conventions $g_L L=g_V V-g_A A$ and $g_R R=g_V V+g_A A$, and for a single Weyl fermion species of each chirality, we straightforwardly deduce the covariant-anomaly form factor for a Dirac fermion in the representation $r$ of the $V$ and $A$ fields
\begin{equation}
\label{eq:AchiralVAbasis}
    \mathcal{A}_{VVV}=\mathcal{A}_{AAV}=0\,, \qquad
    \frac{\mathcal{A}_{VAV}}{g_V^2 g_A}=\frac{\mathcal{A}_{AAA}}{g_A^3}=\frac{\mathcal{A}_{VVA}}{g_V^2 g_A}=-2C d^{abc}_r\LC(\varepsilon_1,\varepsilon_2,p_1,p_2)\,,
\end{equation}
where we used that the Weyl fermions do not mix at one loop $\mathcal{A}_{LLR}=\mathcal{A}_{RRL}=\mathcal{A}_{LRL}=\mathcal{A}_{LRR}=0$. We remind the reader that the third leg is always the current leg in our notation, and $\mathcal{A}_{XYZ}=\mathcal{A}_{YXZ}$ due to the commutation of bosonic field derivatives.

\subsection{Off-shell form of the anomaly}
The three-point form factors can be uplifted to the covariant-anomaly functional. The form factor~\eqref{eq:AchiralXXX} is the second variation of $\mathcal{A}^a(x)$ with respect to the gauge fields, transformed to momentum space and contracted with the polarizations. For a local functional, this is computed by inserting plane waves, $X^b_\mu(x)\to\varepsilon_{1,\mu}e^{-ip_1\cdot x}$, with the same sign convention as the factor $-ip_{3,\lambda}$ in \eqn{eq:Achiral}. The linearized field strength of leg~1 then becomes
\begin{equation}
F^b_{\mu\nu}\to f_{1,\mu\nu}:=-i(p_{1,\mu}\varepsilon_{1,\nu}-p_{1,\nu}\varepsilon_{1,\mu})\,,
\label{eq:linF}
\end{equation}
and similarly for leg~2. The gauge-invariant structures found above are precisely the two contractions of two such field strengths,
\begin{subequations}
\label{eq:dictionary}
\begin{align}
f_{1,\mu\nu}f_2^{\mu\nu}&=2\big[(\varepsilon_1\cdot p_2)(\varepsilon_2\cdot p_1)-(p_1\cdot p_2)(\varepsilon_1\cdot\varepsilon_2)\big]\,,\label{eq:f1f2}\\
\tfrac12\LC_{\mu\nu\rho\sigma}f_1^{\mu\nu}f_2^{\rho\sigma}&=2\LC(\varepsilon_1,\varepsilon_2,p_1,p_2)\,,\label{eq:LCf1f2}
\end{align}
\end{subequations}
and these identities hold for $p_3^2\neq0$. The constraint $a_1+a_2=0$ imposed by gauge invariance is therefore the statement that the form factor descends from the two operators $F_{\mu\nu}F^{\mu\nu}$ and $F_{\mu\nu} \widetilde F^{\mu\nu}$, with $\widetilde F^{\mu\nu}:=\LC^{\mu\nu\rho\sigma}F_{\rho\sigma}/2$. In the same way, the linearized Riemann tensor of the perturbation $h_{\mu\nu}\to\varepsilon_{1,\mu}\varepsilon_{1,\nu}e^{-ip_1\cdot x}$ is $R_{\mu\nu\rho\sigma}\to-\kappa f_{1,\mu\nu}f_{1,\rho\sigma}/2$. The two gauge-invariant combinations of the pure-gravity ansatz~\eqref{eq:AchiralAnsatz} are
\begin{subequations}
\label{eq:dictionarygrav}
\begin{align}
R_{\mu\nu\rho\sigma}R^{\mu\nu\rho\sigma}&\to2\kappa^2\big[(\varepsilon_1\cdot p_2)(\varepsilon_2\cdot p_1)-(p_1\cdot p_2)(\varepsilon_1\cdot\varepsilon_2)\big]^2\,,\\
R_{\mu\nu\rho\sigma}\widetilde R^{\mu\nu\rho\sigma}&\to2\kappa^2\LC(\varepsilon_1,\varepsilon_2,p_1,p_2)\big[(\varepsilon_1\cdot p_2)(\varepsilon_2\cdot p_1)-(p_1\cdot p_2)(\varepsilon_1\cdot\varepsilon_2)\big]\,,
\end{align}
\end{subequations}
with $\widetilde R^{\mu\nu\rho\sigma}:=\LC^{\mu\nu\alpha\beta}R_{\alpha\beta}{}^{\rho\sigma}/2$. These are the combinations $c_2=-2c_1$, $c_3=c_1$ and $c_5=-c_4$ found above, which provides a check of the gauge-invariance analysis.

Given the above discussion, in principle, one could have carried out the covariant bootstrap directly in terms of the linearized field strengths. This is also valid for all the sectors in the different anomalies discussed below. We decided to instead run the bootstrap entirely in terms of momenta and polarizations, so that we can apply it to consistent anomalies that we will discuss in \sec{sec:consistent_anomaly}. Moreover, this enables us to compare and contrast the two bootstraps and highlight that the covariant form of the anomaly is much easier to bootstrap.

With this dictionary, the off-shell uplift is immediate. The covariant anomaly is a local polynomial of mass dimension 4 in the field strengths. Its quadratic part is fixed by the three-point form factor, and covariance fixes the nonabelian completion. From \eqn{eq:chiralresult}, and with the sign convention $\delta^g_\xi\Gamma=\int\!\dd\,\xi^a\mathcal{A}^a$ of \eqn{eq:anomaly-def}, the gauge variation of the effective action reads
\begin{equation}
\delta^g_\xi\Gamma\Big|_{\rm cov}=\frac{C}{2}\int\!\dd\sqrt{|g|}\Big[\sum_{\text{left }\chi}g_\chi^3\tr_{r_\chi}\!\big(\xi_LF^L_{\mu\nu}\widetilde F_L^{\mu\nu}\big)-\sum_{\text{right }\eta}g_\eta^3\tr_{r_\eta}\!\big(\xi_RF^R_{\mu\nu}\widetilde F_R^{\mu\nu}\big)\Big]\,,
\label{eq:uplift}
\end{equation}
where $\xi_{L,R}=\xi^a_{L,R}t^a_r$ and $F^{L,R}_{\mu\nu}$ are the field strengths of $L$ and $R$. Indeed, the second variation of $\tr(\xi F\widetilde F)$ produces both orderings of the generators, $\tr(t_r^at_r^bt_r^c)+\tr(t_r^at_r^ct_r^b)~\!\!\eqqcolon~\!\!d^{abc}_r$, multiplied by $\LC_{\mu\nu\rho\sigma}f_1^{\mu\nu}f_2^{\rho\sigma}/2=2\LC(\varepsilon_1,\varepsilon_2,p_1,p_2)$, which reproduces \eqn{eq:chiralresult}.

The Adler--Bell--Jackiw form factor~\eqref{eq:ABJresult} is a special case. For a Dirac fermion, the chain rule applied to \eqn{eq:LRfromVA} gives
\begin{equation}
\mathcal{A}^{ab}_{VVA}=-\frac{g_A g_V^2}{g_L^3}\,\mathcal{A}^{ab1}_{LLL}+\frac{g_A g_V^2}{g_R^3}\,\mathcal{A}^{ab1}_{RRR}\,,
\label{eq:chainABJ}
\end{equation}
where the index $1$ denotes the abelian axial generator $t^1=1$, for which $d^{ab1}_r=2\tr(t^a_rt^b_r)=2C_r\delta^{ab}$. This fixes $C_1=-4C$ and uplifts \eqn{eq:ABJresult} to the global axial-current anomaly
\begin{equation}
\mathcal{A}_A(x)\big|_{\rm cov}=\langle\partial_\mu j^\mu_A\rangle_{\rm cov}=-C g_V^2\tr_r\!\big(F^V_{\mu\nu}\widetilde F_V^{\mu\nu}\big)\,,
\label{eq:upliftABJ}
\end{equation}
where the coupling of the auxiliary axial gauge field was removed, $g_A=1$. This result may also be obtained from \eqn{eq:uplift} by setting $\xi_L=-\xi_A/g_L$, $\xi_R=\xi_A/g_R$ and $A=0$. For a single Dirac fermion of unit charge, the standard one-loop result $\partial_\mu j^\mu_5=g_V^2 F_{\mu\nu}\widetilde F^{\mu\nu}/(8\pi^2)$~\cite{Adler:1969gk,Bell:1969ts} corresponds to $C=-1/(8\pi^2)$ in our conventions ($\gamma_5 \coloneqq i\gamma^0\gamma^1\gamma^2\gamma^3$). This numerical value is the only input that the bootstrap does not provide. Similarly, \eqn{eq:AhhAresult} uplifts to
\begin{equation}
\delta^g_\xi\Gamma\Big|_{\rm cov}\supset\frac{C'}{2}\,\int\!\dd\sqrt{|g|}\,\xi_A\,R_{\mu\nu\rho\sigma}\widetilde R^{\mu\nu\rho\sigma}\,,
\label{eq:upliftgrav}
\end{equation}
where we used that the on-shell limit $p_1\cdot p_2\to0$ of \eqn{eq:dictionarygrav} reproduces the structure of \eqn{eq:AhhAresult}. For independently gauged chiralities, the same steps as in the pure-gauge sector give one term per Weyl fermion, with opposite signs for the two chiralities:
\begin{equation}
\delta^g_\xi\Gamma\Big|_{\rm cov}\supset-\frac{C'}{4}\int\!\dd\sqrt{|g|}\Big[\sum_{\text{left }\chi}g_\chi\tr_{r_\chi}\xi_L -\sum_{\text{right }\eta}g_\eta\tr_{r_\eta}\xi_R\Big] R_{\mu\nu\rho\sigma}\widetilde R^{\mu\nu\rho\sigma}\,,
\label{eq:upliftgaugegrav}
\end{equation}
which may be reduced to \eqn{eq:upliftgrav} for $\xi_L=-\xi_A/g_L$ and $\xi_R=\xi_A/g_R$.
In the abelian case, we then have the nontrivial cancellation condition $\sum_{\text{left }\chi}g_\chi-\sum_{\text{right }\eta}g_\eta=0$.

Finally, the dictionary~\eqref{eq:dictionary} explains the relation to the spinor-helicity bootstrap of \cite{Kakkad:2026ynv}. For a leg of definite helicity the linearized field strength is self-dual or anti-self-dual: $\LC^{\mu\nu\rho\sigma} f^\pm_{\rho\sigma}/2=\pm i f_\pm^{\mu\nu}$. Hence, whenever leg~1 is on shell,
\begin{subequations}
\label{eq:duality}
\begin{equation}
\LC(\varepsilon^{\pm}_1,\varepsilon_2,p_1,p_2)=\pm\,i\big[(\varepsilon^\pm_1\!\cdot p_2)(\varepsilon_2\cdot p_1)-(p_1\cdot p_2)(\varepsilon^\pm_1\!\cdot\varepsilon_2)\big]\,,
\label{eq:duality1}
\end{equation}
for any $\varepsilon_2$ and $p_{1,2}$ on shell, and $\varepsilon_1$ corresponds to a (anti)-self-dual field strength.
This relates the two Bose-symmetric structures surviving the gauge constraints in our covariant ansatz.
The first structure is parity-even and the other is parity-odd, and they correspond directly to the two contractions~\eqref{eq:dictionary}.
\Eqn{eq:duality} is also Bose-symmetric such that for $\varepsilon_2$ corresponding to a (anti)-self-dual field strength one has
\begin{equation}
\LC(\varepsilon_1,\varepsilon_2^{\pm},p_1,p_2)=\pm\,i\big[(\varepsilon_1\!\cdot p_2)(\varepsilon^{\pm}_2\cdot p_1)-(p_1\cdot p_2)(\varepsilon_1\!\cdot\varepsilon_2^{\pm})\big]\,.
\label{eq:duality2}
\end{equation}
\end{subequations}
For $h_1=h_2=\pm$, the relations~\eqref{eq:duality} imply that the two terms~\eqref{eq:f1f2} and \eqref{eq:LCf1f2} are equal to each other up to a $\pm i$ factor. On the other hand, for $h_1=-h_2$ \eqns{eq:duality1}{eq:duality2} contradict each other lest \eqns{eq:f1f2}{eq:LCf1f2} both vanish.
Indeed, in the helicity-spinor conventions of \cite{Kakkad:2026ynv}, the values for different helicities and any value of $p_1\cdot p_2$ are:
\begin{equation}
\begin{array}{l|c|c|c}
\text{helicities }(h_1,h_2) & (-,-) & (+,+) & (\pm,\mp)\\[3pt] \hline
\rule{0pt}{15pt}(\varepsilon^{h_1}_1\cdot p_2)(\varepsilon^{h_2}_2\cdot p_1)-(p_1\cdot p_2)(\varepsilon^{h_1}_1\cdot\varepsilon^{h_2}_2) & -\tfrac12\braket{12}^2 & -\tfrac12\,[12]^2 & 0\\[5pt]
\LC(\varepsilon^{h_1}_1,\varepsilon^{h_2}_2,p_1,p_2) & +\tfrac{i}{2}\braket{12}^2 & -\tfrac{i}{2}\,[12]^2 & 0
\end{array}
\label{eq:helicityvalues}
\end{equation}
The values above explain the interesting features of the spinor bootstrap of~\cite{Kakkad:2026ynv}.
First, each helicity configuration has a unique structure: $\braket{12}^2$ for two negative helicities, $[12]^2$ for two positive helicities and zero for opposite helicities --- whereas the covariant ansatz has two structures, because it does not fix the helicities. Second, once the helicities are fixed, the two covariant structures can only be told apart by the relative sign between the two configurations. 
In spinor variables, this relative sign is what distinguishes $F_{\mu\nu}\widetilde F^{\mu\nu}$ from $F_{\mu\nu}F^{\mu\nu}$. Finally, since the anomaly~\eqref{eq:chiralresult} only contains the odd structure, we find
\begin{subequations}
\label{eq:chiralspinor}
\begin{align}
\mathcal{A}^{abc}_{LLL}(1^-\!,2^-\!,3)&=+\frac{i}{2}\,C\sum_{\text{left }\chi}g_\chi^3\,d^{abc}_{r_\chi}\,\braket{12}^2\,,\\
\mathcal{A}^{abc}_{LLL}(1^+\!,2^+\!,3)&=-\frac{i}{2}\,C\sum_{\text{left }\chi}g_\chi^3\,d^{abc}_{r_\chi}\,[12]^2\,,
\end{align}
\end{subequations}
in agreement with~\cite{Kakkad:2026ynv}, and similarly for $\mathcal{A}^{abc}_{RRR}$.
In other words, the $i$ prefactor in these spinorial results comes directly from the duality relations~\eqref{eq:duality}.

\section{Weyl anomaly}
\label{sec:var_weyl}
In this section, we apply our method to bootstrap the Weyl anomaly. The Weyl symmetry is the generalization of the scale symmetry to curved spacetimes. Contrary to the scale symmetry, it leaves the coordinates intact but instead directly acts on the metric as $\de^W_\xi g_{\m\nv}(x)=2\xi(x)g_{\m\nv}(x)$, the spin-1 gauge fields are invariant $\delta^W_\xi X^a_\mu=0$, and the other fields transform according to their scaling dimension $\delta^W_\xi\varphi=-\Delta_\varphi\,\xi\,\varphi$~\cite{Bertlmann:1996xk}. Although the Weyl symmetry is a global symmetry, we take the parameter $\xi(x)$ to be local as is usual for deriving Noether currents. We consider a classically Weyl invariant theory, such that its energy-momentum tensor is classically traceless. This, for example, excludes massive fields. The transformation of the effective action reads\footnote{Note that we could, in principle, consider that $\Gamma$ is a function of vierbein fields. The net difference is that the energy-momentum tensor is not symmetric. This has no effect on its trace and therefore on the Weyl anomaly. The case of the vierbein fields will be relevant for the Lorentz anomaly of \sec{sec:var_lor}.}
\begin{equation}
\label{eq:weyl_var}
\de^W_\xi\Ga[X^a_\mu,g_{\mu\nu},\varphi] = \int\!\dd \bigg(2\xi(x)\,g_{\m\nv}(x)\,\fdv{\Ga}{g_{\m\nv}(x)}+\frac{\de\Ga}{\de\varphi}\de^W_\xi\varphi\bigg)\,,
\end{equation}
and the anomaly functional is
\begin{equation}
\mathcal{A}(x)\coloneqq\frac{\delta\,\delta^W_\xi\Gamma}{\delta\xi(x)} =2g_{\mu\nu}\fdv{\Ga}{g_{\mu\nu}(x)} + \dots =-\sqrt{|g|}\langle\tensor{T}{^\mu_\mu}(x)\rangle + \dots \,.
\end{equation}
Here the ellipses stand for the matter contributions that drop out of the relevant three-point anomaly amplitudes
\begin{subequations}
\begin{align}
\mathcal{A}^{ab}_{XX}(1^{h_1}\!,2^{h_2}\!,3)\,\hat\delta({\textstyle\sum_i}p_i)&\coloneqq \varepsilon^{h_1}_{1,\mu}\ep^{h_2}_{2,\nu} g_{\al\beta}\frac{\de^3\Ga}{\de X^a_\mu(p_1)\de X^b_\nu(p_2)\de g_{\al\beta}(p_3)}\bigg|^{\text{cov}}_{X=\varphi=0,\,g=\eta}\,,\label{eq:AWeylAmpXXh}\\
\mathcal{A}^{a}_{Xg}(1^{h_1}\!,2^{h_2}\!,3)\,\hat\delta({\textstyle\sum_i}p_i)&\coloneqq \kappa\varepsilon^{h_1}_{1,\mu}\ep^{h_2}_{2,\rho\sigma} g_{\al\beta}\frac{\de^3\Ga}{\de X^a_\mu(p_1)\de g_{\rho\sigma}(p_2)\de g_{\al\beta}(p_3)}\bigg|^{\text{cov}}_{X=\varphi=0,\,g=\eta}\,,\\
\mathcal{A}_{gg}(1^{h_1}\!,2^{h_2}\!,3)\,\hat\delta({\textstyle\sum_i}p_i)&\coloneqq \kappa^2\varepsilon^{h_1}_{1,\mu\nu}\ep^{h_2}_{2,\rho\sigma} g_{\al\beta}\frac{\de^3\Ga}{\de g_{\mu\nu}(p_1)\de g_{\rho\sigma}(p_2)\de g_{\al\beta}(p_3)}\bigg|^{\text{cov}}_{X=\varphi=0,\,g=\eta}\label{eq:AWeylAmphhh}\,.
\end{align} \label{eq:AWeylAmplitudes}%
\end{subequations}
The three form factors are Lorentz scalars with the same mass dimension as the chiral anomaly in each respective sector. Compared to \eqn{eq:Achiral}, the divergence $-ip_{3,\lambda}$ on the anomaly leg is replaced by  the trace with $g_{\alpha\beta}$. The kinematic building blocks are the same as for the chiral anomaly, and the bootstrap is subject to the same constraint of invariance under the shifts $\varepsilon_i\to\varepsilon_i+\theta_ip_i$. The kinematic bootstrap of the Weyl anomaly is therefore exactly the same as that of the chiral anomaly \eqn{eq:BootstrapGaugeinv}, whereas the color prefactors differ. Setting $p_3^2=0$, we thus obtain
\begin{subequations}
\begin{align}
\mathcal{A}^{ab}_{XX}&=C_{r_X}\delta^{ab}\big[e_1(\varepsilon_1\cdot p_2)(\varepsilon_2\cdot p_1)+e_2\,\LC(\varepsilon_1,\varepsilon_2,p_1,p_2)\big]\,,\label{eq:AWeylXXhBS1}\\
\mathcal{A}^{a}_{Xg}&=0\,,\\
\kappa^{-2}\mathcal{A}_{gg}&=f_1(\varepsilon_1\cdot p_2)^2(\varepsilon_2\cdot p_1)^2 +f_2\,\LC(\varepsilon_1,\varepsilon_2,p_1,p_2)(\varepsilon_1\cdot p_2)(\varepsilon_2\cdot p_1)\label{eq:AWeylhhhBS1}\,.
\end{align} \label{eq:AWeylBS1}%
\end{subequations}
Bose symmetry implies no additional constraints on this bootstrap. The constants $e_{1,2}$ and $f_{1,2}$ are universal numbers for a given species in the loop, with the full color trace and the couplings factored out, as explained below \eqn{eq:ABJBS}. They depend on the spin of the particle in the loop and on nothing else.

As we will show below, the field content that contributes to the Weyl anomaly is not constrained as for the chiral anomaly. Firstly, the color prefactor $\tr\,t_r^a t_r^b= C_r\delta^{ab}$ is nonvanishing for every nontrivial representation, contrary to $d_r^{abc}$. Let us then investigate the parity and charge conjugation constraints.

We first consider a classically $\mathcal{C}$- and $\mathcal{P}$-invariant theory. This covers massless scalars, vectorially gauged Dirac fermions, and the gauge bosons themselves, with a vector field $X=V$ on the external legs. By assumption~\ref{CParity}, $\Gamma$ is then invariant under $\mathcal{C}$ and $\mathcal{P}$. According to \tab{tab:CPT1}, \eqns{eq:AWeylAmpXXh}{eq:AWeylAmphhh} are both invariant under $\mathcal{C}$. On the other hand, \eqns{eq:AWeylXXhBS1}{eq:AWeylhhhBS1} are both $\mathcal{C}$-invariant since $\tr\,t^a_r t^b_r$ is invariant under transposition of the generators. No consistency constraint follows from $\mathcal{C}$ considerations. Let us now consider $\mathcal{P}$. According to the definitions \eqns{eq:AWeylAmpXXh}{eq:AWeylAmphhh}, the three-point functions only flip helicity
\begin{equation}
\mathcal{P}\mathcal{A}^{ab}_{VV}(1^{h_1}\!,2^{h_2}\!,3)=\mathcal{A}^{ab}_{VV}(1^{-h_1}\!,2^{-h_2}\!,3)\,,\qquad
\mathcal{P}\mathcal{A}_{gg}(1^{h_1}\!,2^{h_2}\!,3)=\mathcal{A}_{gg}(1^{-h_1}\!,2^{-h_2}\!,3)\,.
\label{eq:WeylPdef}
\end{equation}
When acting on the ansatz~\eqref{eq:AWeylBS1}, $\mathcal{P}$ flips the helicities and the sign of the Levi-Civita terms. Comparing with \eqn{eq:WeylPdef} thus sets $e_2=f_2=0$ for every species of this kind: the parity-odd structures are absent.

We then consider left- and right-handed Weyl fermions coupling to $L_\mu^a t^a_{r_L}$ and $R_\mu^a t^a_{r_R}$ respectively, such that they are independent at leading order, whereas higher-order contributions are invisible in the three-point on-shell bootstrap as discussed in \sec{sec:ChiralGauge}. We therefore have $\mathcal{A}_{LR}=\mathcal{A}_{RL}=0$, and 
\begin{subequations}
\begin{align}
\mathcal{A}^{ab}_{LL}(1^{h_1}\!,2^{h_2}\!,3)&=g_L^2 C_{r_L}\delta^{ab}\big[g_1(\varepsilon_1\cdot p_2)(\varepsilon_2\cdot p_1)+g_2\,\LC(\varepsilon_1,\varepsilon_2,p_1,p_2)\big]\,,\label{eq:AWeylLLh}\\
\mathcal{A}^{ab}_{RR}(1^{h_1}\!,2^{h_2}\!,3)&=g_R^2 C_{r_R}\delta^{ab}\big[g'_1(\varepsilon_1\cdot p_2)(\varepsilon_2\cdot p_1)+g'_2\,\LC(\varepsilon_1,\varepsilon_2,p_1,p_2)\big]\label{eq:AWeylRRh}\,.
\end{align} \label{eq:AWeylBSLR}%
\end{subequations}
As in the chiral case, the numbers $g_{1,2}$ and $g'_{1,2}$ are universal, so they may be determined in any convenient configuration.
We proceed as for the chiral gauge anomaly: since the bootstrap holds for any $r_{L,R}$, in particular it holds for $r_L=r_R=r$. In that case, classical $\mathcal{C}$ and  $\mathcal{P}$ are restored and~\ref{CParity} implies that $\mathcal{C}\Gamma=\Gamma$ and $\mathcal{P}\Gamma=\Gamma$. According to \eqn{eq:AWeylAmplitudes} and \tab{tab:CPT1}, we have
\begin{equation}
\mathcal{C}\mathcal{A}^{ab}_{LL}(1^{h_1}\!,2^{h_2}\!,3)\Big|_{r_R=r_L=r}=\frac{g_L^2}{g_R^2}\mathcal{A}^{ab}_{RR}(1^{h_1}\!,2^{h_2}\!,3)\Big|_{r_R=r_L=r}\,.
\end{equation}
Using \tab{tab:CPT2} and \eqn{eq:AWeylBSLR}, this implies $g_1'=g_1$ and $g_2'=g_2$. 
Likewise, using \tab{tab:CPT1} one finds the action of $\mathcal{P}$ to be
\begin{equation}
\mathcal{P}\mathcal{A}^{ab}_{LL}(1^{h_1}\!,2^{h_2}\!,3)\Big|_{r_L=r_R=r}=\frac{g_L^2}{g_R^2}\,\mathcal{A}^{ab}_{RR}(1^{-h_1}\!,2^{-h_2}\!,3)\Big|_{r_L=r_R=r}\,.
\label{eq:WeylPLR}
\end{equation}
Since the Levi-Civita contraction changes sign under $\mathcal{P}$ on the ansatz~\eqref{eq:AWeylBSLR}, and since $g'_2=g_2$, this implies $g_2=g'_2=0$. The pure-gravity sector with Weyl fermions in the loop is bootstrapped by \eqn{eq:AWeylhhhBS1} (with different coefficients). We may as well go to the specific configuration $r_L=r_R=r$ where the theory is classically $\mathcal{P}$- and $\mathcal{C}$-invariant. This is then the same scenario as above, and according to \eqn{eq:WeylPdef}, the $\mathcal{P}$-odd structure must vanish. Therefore, even when Weyl fermions are considered, the Weyl anomaly in the gauge and gravity sectors is $\mathcal{P}$-even. 

To summarize, the Weyl anomaly three-point amplitudes are
\begin{subequations}
\begin{align}
\mathcal{A}^{ab}_{VV}(1^{h_1}\!,2^{h_2}\!,3)&=C g_V^2 C_{r_V}\delta^{ab}(\varepsilon_1\cdot p_2)(\varepsilon_2\cdot p_1)\,,\\
\mathcal{A}^{ab}_{LL}(1^{h_1}\!,2^{h_2}\!,3)&=C'C_{r_L} g_L^2\delta^{ab}(\varepsilon_1\cdot p_2)(\varepsilon_2\cdot p_1)\,,\\
\mathcal{A}^{ab}_{RR}(1^{h_1}\!,2^{h_2}\!,3)&=C' C_{r_R} g_R^2\delta^{ab}(\varepsilon_1\cdot p_2)(\varepsilon_2\cdot p_1)\,,\\
\mathcal{A}_{gg}(1^{h_1}\!,2^{h_2}\!,3)&=C''\kappa^2(\varepsilon_1\cdot p_2)^2(\varepsilon_2\cdot p_1)^2\,,
\end{align}
\end{subequations}
for matter fields that couple to only vector gauge fields, Weyl fermions coupling to separate gauge sectors, and any matter field coupling to gravity respectively, all of which must be classically Weyl invariant.
Summing over the (classically Weyl invariant) particle content, the Weyl anomaly form factors are
\begin{subequations}
\label{eq:Weylresult}
\begin{align}
\mathcal{A}^{ab}_{VV}(1^{h_1}\!,2^{h_2}\!,3)&=\sum_{\varphi}K_\varphi\,g_\varphi^2\tr(t^a_{r_\varphi}t^b_{r_\varphi})\,(\varepsilon_1\cdot p_2)(\varepsilon_2\cdot p_1)\,,\\
\mathcal{A}^{ab}_{LL}(1^{h_1}\!,2^{h_2}\!,3)&=K_{\text{Weyl}}\sum_{\text{left }\chi}g_\chi^2\tr(t^a_{r_\chi}t^b_{r_\chi})\,(\varepsilon_1\cdot p_2)(\varepsilon_2\cdot p_1)\,,\\
\mathcal{A}^{ab}_{RR}(1^{h_1}\!,2^{h_2}\!,3)&=K_{\text{Weyl}}\sum_{\text{right }\eta}g_\eta^2\tr(t^a_{r_\eta}t^b_{r_\eta})\,(\varepsilon_1\cdot p_2)(\varepsilon_2\cdot p_1)\,,\\
\mathcal{A}_{gg}(1^{h_1}\!,2^{h_2}\!,3)&=\kappa^2\sum_{\phi}K'_\phi\,(\varepsilon_1\cdot p_2)^2(\varepsilon_2\cdot p_1)^2\,,
\end{align}
\end{subequations} 
where $\varphi$ runs over the fields that are not Weyl fermions, gauge bosons and ghosts included, $\phi$ runs over all species, right $\eta$ and left $\chi$ run over right- and left-handed Weyl fermions respectively. The numbers $K_\phi$ and $K'_\phi$ depend on the spin of the species only. All Weyl fermions share the same $K_{\text{Weyl}}$, left and right alike, by the charge-conjugation relation $g_1=g'_1$ and universality. Note that fields which are not classically Weyl invariant, such as massive fields, also have an anomalous violation of Weyl symmetry on top of the explicit violation. Although we do not consider them here owing to assumption~\ref{ClassicalSymmetry}, their anomalous part can be separated from the explicit breaking part as was shown in dimensional regularization in \cite{Larue:2023qxw}.

It remains to show that these numbers are real, which follows from assumption~\ref{CPT}. Under $\mathcal{CPT}$, \eqn{eq:AWeylAmplitudes} only flips helicities according to \tab{tab:CPT1}. The ansatzes transform into themselves with opposite helicities and complex-conjugated constants, since the scalar products are invariant. Therefore, consistency requires that all $K_\varphi$, $K'_{\phi}$ and $K_{\text{Weyl}}$ are real. This is consistent with the case of the chiral anomaly: there the explicit $i$ from the divergence of the current was matched by the parity-odd structure to yield a $\cal CPT$-invariant amplitude with real prefactors. Here there is no explicit factor $i$, and the kinematic structure is $\mathcal{P}$-even, yielding a $\cal CPT$-invariant amplitude.

\subsection{Off-shell form and absence of Pontryagin densities}
The uplift proceeds as for the chiral anomaly, through the dictionary~\eqref{eq:dictionary} and~\eqref{eq:dictionarygrav}. The surviving structures are the on-shell limits of $f_{1,\mu\nu}f_2^{\mu\nu}$ and of its gravitational counterpart, so the covariant anomaly functional is built from $F_{\mu\nu}F^{\mu\nu}$ and $R_{\mu\nu\rho\sigma}R^{\mu\nu\rho\sigma}$ only. The second variation of $\tr_r(F_{\mu\nu}F^{\mu\nu})$ produces $2\tr(t^a_rt^b_r)f_{1,\mu\nu}f_2^{\mu\nu}\to4C_r\delta^{ab}(\varepsilon_1\cdot p_2)(\varepsilon_2\cdot p_1)$ on shell, and that of $R_{\mu\nu\rho\sigma}R^{\mu\nu\rho\sigma}$ produces $2\kappa^2(\varepsilon_1\cdot p_2)^2(\varepsilon_2\cdot p_1)^2$. With $\mathcal{A}(x)=2 g_{\mu\nu}\,\delta\Gamma/\delta g_{\mu\nu}$, the form factors~\eqref{eq:AWeylAmplitudes} are one half of the second variations of $\mathcal{A}(x)$, and we obtain
\begin{equation}
\begin{aligned}
\delta^W_\xi\Gamma\Big|_{\rm cov}=\int\!\dd\sqrt{|g|}\;\xi\,\bigg[&\frac{K_{\text{Weyl}}}{2}\Big(\sum_{\text{left }\chi}g_\chi^2\tr_{r_\chi}\!\big(F^L_{\mu\nu}F_L^{\mu\nu}\big)+\sum_{\text{right }\eta}g_\eta^2\tr_{r_\eta}\!\big(F^R_{\mu\nu}F_R^{\mu\nu}\big)\Big)\\
&+\sum_{\varphi}\frac{K_\varphi}{2}\,g_\varphi^2\tr_{r_\varphi}\!\big(F_{\mu\nu}F^{\mu\nu}\big)+\sum_{\phi}K'_\phi\,(R_{\mu\nu\rho\sigma}R^{\mu\nu\rho\sigma}+\dots)\bigg]\,,
\end{aligned}
\label{eq:Weyluplift}
\end{equation}
where the ellipsis denotes the terms that vanish on-shell and therefore cannot be determined by the on-shell bootstrap at three points, namely $R^2$, $R_{\mu\nu}R^{\mu\nu}$ and $\Box R$.
In particular, the Euler density cannot be told apart from the square of the Weyl tensor at this order, and we only bootstrap the sum of their coefficients.
As discussed in \sec{sec:variation}, these on-shell vanishing terms are unphysical when gravity is dynamical, which is the case in our on-shell bootstrap.
However, they become physical when gravity is treated as a nondynamical background.
In that case, these terms could be fixed by a higher-point bootstrap, which is out of the scope of this paper.

The absence of the Levi-Civita structures from \eqn{eq:Weylresult} has a direct meaning in these variables. By the dictionary, they are the linearized $F_{\mu\nu}\widetilde F^{\mu\nu}$ and $R_{\mu\nu\rho\sigma}\widetilde R^{\mu\nu\rho\sigma}$. The bootstrap therefore excludes the Pontryagin densities from the Weyl anomaly~\eqref{eq:Weyluplift}. Whether such parity-odd terms, with real or imaginary coefficients, appear in the trace anomaly of chiral fermions has been debated at length~\cite{Bonora:2014qla,Bonora:2015nqa,Bastianelli:2016nuf,Bonora:2017gzz,Bonora:2018obr,Bastianelli:2019zrq,Frob:2019dgf,Abdallah:2021eii,Bonora:2022izj,Abdallah:2023cdw,Larue:2023qxw,Larue:2023tmu,Alvarez:2025mql,Anero:2026pub}. The present argument rules out such contributions under minimal assumptions, and independently of any model or regularization. This includes Weyl fermions, which were at the heart of the debate.
Any regularization consistent with our assumptions must therefore produce a Weyl anomaly free of Pontryagin densities, and a computation that finds one has to violate one of our assumptions. In particular, it is assumption~\ref{CParity} which is crucial here. In the spinor bootstrap of \cite{Kakkad:2026ynv}, the same conclusion appeared as the equality of the coefficients of the two helicity configurations $(+,+)$ and $(-,-)$. By \eqn{eq:duality}, this equality states that the structure with the tensor $\LC$ is absent, which is what we find here directly.

\section{Diffeomorphism anomaly}
\label{sec:var_diff}
In this section and the following, we address gauge symmetries of gravity.
Diffeomorphism invariance is a gauge symmetry of gravity under which the metric and spin-1 gauge fields transform as $\de^d_\xi g_{\m\nv}=D_\m\xi_\nv +D_\nv \xi_\m$ and $\de^d_\xi X^a_\m=\xi^\nv  F^a_{\nv \m}+D^{ab}_\m(\xi^\nv  X^b_\nv )$, with $F^a_{\mu\nu}[X]$ the gauge curvature. Note that $D$ is the general covariant derivative and acts on both the color indices and the coordinate indices. The second term of $\de^d_\xi X^a_\m$ is thus a gauge transformation with parameter $-\xi^\nv X^a_\nv$. Diffeomorphism invariance is a classical symmetry of every field, massive or not, so assumption~\ref{ClassicalSymmetry} puts no restriction on the loop content at this stage.  The effective action variation reads
\begin{equation}\label{eq:deltadiffGamma}
\delta^d_\xi\Gamma[X^a_\mu,h_{\mu\nu},\varphi]=\int\!\dd\,\bigg\{\xi_\nu\bigg[\sqrt{|g|}D_\mu\langle T^{\mu\nu}\rangle-X^{a,\nu} \mathcal{A}^a_{\mathrm{chiral}}+F_X^{a,\nu}\,_{\mu}\frac{\delta\Gamma}{\delta X^a_\mu}\bigg]+\frac{\delta\Gamma}{\delta\varphi}\delta^d_\xi\varphi\bigg\}\,,
\end{equation}
where $\mathcal{A}_{\mathrm{chiral}}$ is the chiral gauge anomaly~\eqref{eq:ChiralAnFunctional} that appears due to the second term of $\delta^d_\xi X^a_\mu$. Since it is already dealt with, we exclude it (see \app{app:1pt2pt=0}) along with the matter contributions, and thus consider the following anomaly-functional contributions:\footnote{We also consider that the energy-momentum tensor is symmetric, \ie that the theory can be expressed in terms of the metric. Any contribution from the antisymmetric part will be dealt with in the next section concerning the Lorentz anomaly.}
\begin{equation}
\mathcal{A}^\nu(x) \coloneqq \frac{\delta\,\delta^d_\xi\Gamma}{\delta \xi_\nu(x)}
= -2D_\mu\fdv{\Ga}{g_{\mu\nu}(x)}+F_X^{a,\nu}\,_{\mu}\frac{\delta\Gamma}{\delta X^a_\mu(x)} + \dots\,.\label{eq:DiffeoAnFunctional}
\end{equation}
The Christoffel connection from the first term of \eqn{eq:DiffeoAnFunctional} and the second term proportional to $F$ contribute as contact terms to the three-point function, and neither will contribute to the on-shell amplitude (see \app{app:1pt2pt=0}). In the end, the on-shell form factors that contribute to \eqn{eq:DiffeoAnFunctional} at leading order are
\begin{subequations}\label{eq:Adiffeo}
\begin{align}\!
\mathcal{A}^{ab,\al}_{XX}(1^{h_1}\!,2^{h_2}\!,3)\,\hat\delta({\textstyle\sum_i}p_i)&\coloneqq  2i\varepsilon^{h_1}_{1,\mu}\ep^{h_2}_{2,\nu}p_{3,\beta}\frac{\de^3\Ga}{\de X^a_\mu(p_1)\de X^b_\nu(p_2)\de g_{\al\beta}(p_3)}\bigg|^{\text{cov}}_{X=\varphi=0,\,g=\eta} ,\label{eq:AdiffeoXX}\\
\mathcal{A}^{a,\al}_{Xg}(1^{h_1}\!,2^{h_2}\!,3)\,\hat\delta({\textstyle\sum_i}p_i)&\coloneqq 2i\kappa\varepsilon^{h_1}_{1,\mu}\ep^{h_2}_{2,\rho\sigma}p_{3,\beta}\frac{\de^3\Ga}{\de X^a_\mu(p_1)\de g_{\rho\sigma}(p_2)\de g_{\al\beta}(p_3)}\bigg|^{\text{cov}}_{X=\varphi=0,\,g=\eta} ,\label{eq:AdiffeoXh}\\
\mathcal{A}^\al_{gg}(1^{h_1}\!,2^{h_2}\!,3)\,\hat\delta({\textstyle\sum_i}p_i)&\coloneqq 2i\kappa^2\varepsilon^{h_1}_{1,\mu\nu}\ep^{h_2}_{2,\rho\sigma}p_{3,\beta}\frac{\de^3\Ga}{\de g_{\mu\nu}(p_1)\de g_{\rho\sigma}(p_2)\de g_{\al\beta}(p_3)}\bigg|^{\text{cov}}_{X=\varphi=0,\,g=\eta} .\label{eq:Adiffeohh}
\end{align}    
\end{subequations}
Due to $\xi$ being dimensionful ($[\xi]=-1$), the diffeomorphism anomaly form factors have mass dimension 3 instead of 2 previously.

The current leg differs from the previous cases. The parameter $\xi_\mu(p_3)$ is a vector and the form factors carry a free index. According to \eqn{eq:deltadiffGamma}, and excluding the chiral anomaly part, it is $\xi_\mu\mathcal{A}^\mu$ that measures the failure of the gravitational Ward identity. This matters since, on shell, the diffeomorphism parameter is subject to a constraint. The on-shell graviton is transverse and traceless, $\partial^\mu h_{\mu\nu}=0$ and $\tensor{h}{^\mu_\mu}=0$, and these two conditions must hold before and after the transformation $\kappa h'_{\mu\nu}=\kappa h_{\mu\nu}+\partial_\mu\xi_\nu+\partial_\nu\xi_\mu$. Tracelessness implies $\partial\cdot\xi=0$, whereas transversality implies $\partial_\nu(\partial\cdot\xi)+\partial^2\xi_\nu=0$ and therefore $\partial^2\xi_\nu=0$. In momentum space, with $p_3$ associated to the current leg and $p_3^2=0$, this reads
\begin{equation}
p_3\cdot\xi(p_3)=0\,,
\label{eq:residual}
\end{equation}
which is the momentum-space constraint of the residual coordinate transformations that preserve the
on-shellness of linearized gravity. Restricting the anomaly leg to these transformations is the counterpart of putting the current leg on shell in the previous sections.

\paragraph{$\mathcal{A}_{XX}$ sector.}
Being of mass dimension 3, the bootstrap can be expressed in terms of these independent kinematics operators
\begin{align}
\mathcal{A}^\mu_{XX}(1^{h_1}\!,2^{h_2}\!,3)=C_{r_X} & \delta^{ab}\Big[a_1(p_1^\mu+p_2^\mu)(p_1\cdot\varepsilon_2)(p_2\cdot\varepsilon_1) +a_2(p_1^\mu+p_2^\mu)(p_1\cdot p_2)(\varepsilon_1\cdot\varepsilon_2)\nn\\
&+a_3(p_1\cdot p_2)\big\{\varepsilon_1^\mu(p_1\cdot\varepsilon_2)+\varepsilon_2^\mu(p_2\cdot\varepsilon_1)\big\}+a_4 (p_1^\mu+p_2^\mu)\LC(p_1,p_2,\varepsilon_1,\varepsilon_2)\nn\\
&+a_5(p_1\cdot p_2)\LC^{\mu}(p_1-p_2,\varepsilon_1,\varepsilon_2)\Big]\,,
\end{align}
where we have already enforced Bose symmetry between legs 1 and 2, and $\LC^\mu(a,b,c)\coloneqq \LC^{\mu\nu\rho\sigma}a_\nu b_\rho c_\sigma$. As previously, the color factors are extracted such that the coefficients are independent from the choice of representation. The Schouten identity was used to reduce the number of independent $\mathcal{P}$-odd terms to a minimum.
Note that finding the $\mathcal{P}$-odd structures which are independent from each other with respect to the Schouten identity is no trivial task when the number of operators proliferates. In \app{app:Schouten}, we explain our systematic procedure to obtain a minimal set of operators. On the other hand, in the spinor-helicity formalism bootstrap~\cite{Kakkad:2026ynv}, this difficulty did not occur since the $\mathcal{P}$-odd structures simply manifest themselves by a relative sign between different helicity configurations.

We then enforce the gauge invariance of the result under $\varepsilon_i\to\varepsilon_i+\theta_i p_i$ for all $\theta_i$. One may readily verify that it yields $a_1+a_2=0$, $a_3=a_5=0$. The remaining anomaly is thus proportional to $(p_1+p_2)^\mu=-p_3^\mu$ such that
\begin{equation}
\mathcal{A}^\mu_{XX} = -p_3^\mu C_{r_X}\delta^{ab}\Big\{a_1\Big[(p_1\cdot\varepsilon_2)(p_2\cdot\varepsilon_1) - \,(p_1\cdot p_2)(\varepsilon_1\cdot\varepsilon_2)\Big]+a_4\LC(p_1,p_2,\varepsilon_1,\varepsilon_2)\Big\} \,,
\end{equation}
and therefore the transversality condition~\eqref{eq:residual} implies
\begin{equation}
\xi_\mu(p_3) \mathcal{A}^\mu_{XX}=0\,.
\end{equation}

\paragraph{$\mathcal{A}_{gg}$ sector.}
Using Bose symmetry $1\leftrightarrow2$, a basis of kinematic invariants is
\begin{align}
&\kappa^{-2}\mathcal{A}_{gg}^\mu(1^{h_1}\!,2^{h_2}\!,3)\\
&=(p_1+p_2)^\mu \big[c_1(p_1\!\cdot\varepsilon_2)^2(p_2\!\cdot\varepsilon_1)^2+c_2(p_1\!\cdot p_2) (p_1\!\cdot\varepsilon_2)(p_2\!\cdot\varepsilon_1)(\varepsilon_1\!\cdot\varepsilon_2)+c_3(p_1\!\cdot p_2)^2(\varepsilon_1\!\cdot\varepsilon_2)^2\big]\nn\\
&+(p_1\!\cdot p_2)\big[c_4(p_1\!\cdot\varepsilon_2)(p_2\!\cdot\varepsilon_1)+c_5(p_1\!\cdot p_2)(\varepsilon_1\!\cdot\varepsilon_2)\big]\big[(p_1\!\cdot\varepsilon_2)\varepsilon_1^\mu + (p_2\!\cdot\varepsilon_1)\varepsilon_2^\mu\big]\nn\\
&+\LC(p_1,p_2,\varepsilon_1,\varepsilon_2)(p_1+p_2)^\mu\big[c_1'(p_1\!\cdot\varepsilon_2)(p_2\!\cdot\varepsilon_1)+c_2'(p_1\!\cdot p_2)(\varepsilon_1\!\cdot\varepsilon_2)\big]\nn\\
&+\big[c_3'(p_1\!\cdot\varepsilon_2)(p_2\!\cdot\varepsilon_1)+c_4'(p_1\!\cdot p_2)(\varepsilon_1\!\cdot\varepsilon_2)\big]\big[\LC^\mu(p_1,p_2,\varepsilon_1)(p_1\!\cdot\varepsilon_2)-\LC^\mu(p_1,p_2,\varepsilon_2)(p_2\!\cdot\varepsilon_1)\big]\nn\,,
\end{align}
where we used the Schouten identity to reduce the $\mathcal{P}$-odd terms.
It is invariant under the gauge-variation $\varepsilon_i\to\varepsilon_i+\theta_i p_i$ if and only if
\begin{alignat}{2}
&c_2=-2\,c_1\,,&&\qquad c_3=c_1\,,\qquad c_4=c_5=0\,, \nn \\*
&c_2'=-c_1'\,,&&\qquad c_3'=c_4'=0\,.
\end{alignat}
Once again, we find the anomaly to be proportional to $p_3^\mu$ such that
\begin{equation}
\xi_\mu(p_3)\mathcal{A}^\mu_{gg}=0\,.
\end{equation}

\paragraph{$\mathcal{A}_{Xg}$ sector.}
Since legs 1 and 2 are of different nature, this amplitude is not subject to Bose symmetry, and the most generic expression is
\begin{align}
&\kappa^{-1}\mathcal{A}^{a,\mu}_{Xg}(1^{h_1}\!,2^{h_2}\!,3)\\
&=\tr (t^a_{r_X})\Big\{b_1\,p_1^\mu(p_1\cdot\varepsilon_2)^2(p_2\cdot\varepsilon_1)+b_2\,p_1^\mu(p_1\cdot p_2)(p_1\cdot\varepsilon_2)(\varepsilon_1\cdot\varepsilon_2)+b_3\,\varepsilon_1^\mu(p_1\cdot p_2)(p_1\cdot\varepsilon_2)^2\nn\\
&+b_4\,p_2^\mu(p_1\cdot p_2)(p_1\cdot\varepsilon_2)(\varepsilon_1\cdot\varepsilon_2)+b_5\,p_2^\mu(p_1\cdot\varepsilon_2)^2(p_2\cdot\varepsilon_1)+b_6\,\varepsilon_2^\mu(p_1\cdot p_2)(p_1\cdot\varepsilon_2)(p_2\cdot\varepsilon_1)\nn\\
&+b_7\,\varepsilon_2^\mu(p_1\cdot p_2)^2(\varepsilon_1\cdot\varepsilon_2)+\LC(p_1,p_2,\varepsilon_1,\varepsilon_2)\big[b_1'\,p_1^\mu(p_1\cdot\varepsilon_2)
+b_2'\,\varepsilon_2^\mu(p_1\cdot p_2)\big]\nn\\
&+b_3'(p_1\cdot\varepsilon_2)^2\LC^\mu(p_1,p_2,\varepsilon_1)+\LC^\mu(p_1,p_2,\varepsilon_2)\big[b_4'\,(p_1\cdot\varepsilon_2)(p_2\cdot\varepsilon_1)+b_5'\,(p_1\cdot p_2)(\varepsilon_1\cdot\varepsilon_2)\big]
\Big\}\nn\,.
\end{align}
where again the Schouten identity was used for reduction to a basis. 
The amplitude is gauge-invariant if and only if
\begin{alignat}{2}
&b_1=b_2=b_3=0&\,,&\qquad b_5=b_7=-b_6=-b_4\,,\nn\\*
&b_1'=b_2'=b_3'=0&\,,&\qquad  b_4'=-b_5'\,.
\end{alignat}
After taking $p_3^2=0$, we thus find the (nontransverse) on-shell anomaly amplitude 
\begin{equation}
\label{eq:AdiffeoXhBS}
\mathcal{A}^{a,\mu}_{Xg}(1^{h_1}\!,2^{h_2}\!,3)=\kappa\tr(t_{r_X}^a) \big[C_1\,p_2^\mu(p_1\cdot\varepsilon_2)^2(p_2\cdot\varepsilon_1)
+C_2\,(p_1\cdot\varepsilon_2)(p_2\cdot\varepsilon_1)\LC^\mu(p_1,p_2,\varepsilon_2)\big]\,.
\end{equation}
The bootstrapped amplitude~\eqref{eq:AdiffeoXhBS} is $\mathcal{C}$-even according to 
\tab{tab:CPT2}. On the other hand, from definition~\eqref{eq:AdiffeoXh} and \tab{tab:CPT1}, the amplitude is only $\mathcal{C}$-even if $X$ is an axial-vector field assuming a classically $\mathcal{C}$-invariant theory and using~\ref{CParity}. A similar analysis considering $\mathcal{P}$ behavior rules out the first term of \eqn{eq:AdiffeoXhBS}, leaving us with
\begin{subequations}
\begin{align}
\mathcal{A}^{a,\mu}_{Vg}(1^{h_1}\!,2^{h_2}\!,3)&=0\,,\\
\mathcal{A}^{a,\mu}_{Ag}(1^{h_1}\!,2^{h_2}\!,3)&=\kappa \,g_A\tr(t^a_{r_A}) \, C_{\rm d}\,(p_1\cdot\varepsilon_2)(p_2\cdot\varepsilon_1)\LC^\mu(p_1,p_2,\varepsilon_2)\,,
\end{align}    
\end{subequations}
with of course $\tr(t^a_r)=0$ for a nonabelian group. We restored the gauge coupling and renamed $C_2$ as $C_{\rm d}$. Finally, $\cal CPT$ considerations imply that $C_{\rm d}$ must be real.

One can consider the case of a theory that classically violates $\mathcal{C}$ and $\mathcal{P}$ and apply the same procedure as in \sec{sec:ChiralGauge} to obtain the $\mathcal{P}$-odd kinematic structure of the anomaly. For the case of left- and right-handed Weyl fermions coupling respectively to $L^a_\mu$ and $R^a_\mu$, we obtain
\begin{subequations}
\begin{align}
\mathcal{A}^{a,\mu}_{Lg}(1^{h_1}\!,2^{h_2}\!,3)&=\kappa\,g_L\tr(t^a_{r_L}) C_{\rm d}'\,(p_1\cdot\varepsilon_2)(p_2\cdot\varepsilon_1)\LC^\mu(p_1,p_2,\varepsilon_2)\,,\\
\mathcal{A}^{a,\mu}_{Rg}(1^{h_1}\!,2^{h_2}\!,3)&={-}\kappa\,g_R\tr(t^a_{r_R}) C_{\rm d}'\,(p_1\cdot\varepsilon_2)(p_2\cdot\varepsilon_1)\LC^\mu(p_1,p_2,\varepsilon_2)\,.
\end{align}
\end{subequations}
The chain rule following from \eqn{eq:LRfromVA} relates the two constants as $C_{\rm d}=-2\,C_{\rm d}'$. For a single gauge field coupling to both chiralities, and using one-loop additivity~\ref{OneLoop}, one finds the anomaly cancellation condition
\begin{equation}
\sum_{\text{left }\chi}g_\chi-\sum_{\text{right }\eta}g_\eta=0\,,
\label{eq:diffeocancel}
\end{equation}
which is the same as that of the axial-gravitational anomaly in \sec{sec:axialgrav}.

Again, we use $R^{\lambda\mu\nu\rho}\to-\frac{\kappa}{2}f_2^{\lambda\mu}f_2^{\nu\rho}$ on the graviton leg, $\widetilde F_{\nu\rho}\to\frac12\LC_{\nu\rho\alpha\beta}f_1^{\alpha\beta}$ on the gauge leg and $D_\lambda\xi_\mu\to -ip_{3,\lambda}\xi_\mu$ on the current leg. A Schouten identity then gives
\begin{equation}
(D_\lambda\xi_\mu)\,R^{\lambda\mu\nu\rho}\widetilde F_{\nu\rho}\;\to\;\kappa\big[(p_1\cdot\varepsilon_2)(p_2\cdot\varepsilon_1)-(p_1\cdot p_2)(\varepsilon_1\cdot\varepsilon_2)\big]\,\xi_\mu\LC^\mu(p_1,p_2,\varepsilon_2)\,,
\label{eq:dictionarydiffeo}
\end{equation}
valid for $p_3^2\neq0$, which is the unique parity-odd gauge-invariant structure of the ansatz. The contraction $\xi_\mu\mathcal{A}^\mu$ therefore uplifts to
\begin{equation}
\delta^d_\xi\Gamma\Big|_{\rm cov}=C_{\rm d}'\int\!\dd\sqrt{|g|}\;(D_\lambda\xi_\mu)\,R^{\lambda\mu\nu\rho}\left[\sum_{\text{left }\chi}g_\chi\tr\widetilde F^{L}_{\nu\rho}-\sum_{\text{right }\eta}g_\eta\tr\widetilde F^{R}_{\nu\rho}\right]\,.
\label{eq:diffeouplift}
\end{equation}
For a Dirac fermion coupled to an axial field as in \eqn{eq:DiracCov}, the same steps give
\begin{equation}
\delta^d_\xi\Gamma\Big|_{\rm cov}=C_{\rm d}\,g_A\tr(t^a_{r_A})\int\!\dd\sqrt{|g|}\;(D_\lambda\xi_\mu)\,R^{\lambda\mu\nu\rho}\,\widetilde F^{A,a}_{\nu\rho}\,.
\label{eq:diffeoupliftA}
\end{equation}
The two forms agree since $C_{\rm d}=-2\,C_{\rm d}'$.

\section{Lorentz anomaly}
\label{sec:var_lor}

Some theories cannot be described solely in terms of the metric field in order to be coupled to gravity. This is the case, for example, for spinors for which a tangent frame must be introduced via the vierbein fields $\tensor{e}{^{\hat\imath}_\mu}$ such that $g_{\mu\nu}=\eta_{\hat\imath\hat\jmath}\tensor{e}{^{\hat\imath}_\mu}\tensor{e}{^{\hat\jmath}_\nu}$ (and the spin-connection $\omega_{\mu,\hat\imath\hat\jmath}[e]$).
This introduces a redundancy in the description, since a local Lorentz transformation of the vierbein, $\delta^L_\xi \tensor{e}{^{\hat\imath}_\mu}=-\xi^{\hat\imath}{}_{\hat\jmath}\,e^{\hat\jmath}{}_\mu$ with $\xi_{\hat\imath\hat\jmath}=-\xi_{\hat\jmath\hat\imath}$, leaves the metric invariant. Its Noether current is the antisymmetric part of the energy-momentum tensor, which vanishes classically, and its failure to vanish at the quantum level is the Lorentz anomaly.

Under this infinitesimal transformation, the effective-action variation reads 
\begin{equation}
\delta^L_\xi\Ga[X_\mu,\tensor{e}{^{\hat\imath}_\mu},\varphi]=\int\dd\bigg({-}\sqrt{|g|}\xi_{\hat\imath\hat\jmath}\langle T^{\hat\imath\hat\jmath}\rangle+\fdv{\Ga}{\varphi}\delta^L_\xi\varphi\bigg)\,,
\end{equation}
where we used $\delta^L_\xi X^a_\mu=0$, and the energy-momentum tensor is now defined as $\langle\tensor{T}{^\mu_{\hat\imath}}\rangle\coloneqq\frac{-1}{\sqrt{|g|}}\fdv{\Ga}{\tensor{e}{^{\hat\imath}_\mu}}$~\cite{Bertlmann:1996xk}.
The Lorentz-anomaly functional thus reads
\begin{equation}
\mathcal{A}_{\hat\imath\hat\jmath}(x)=\tensor{e}{_{[\hat\imath|}_\mu}\fdv{\Ga}{\tensor{e}{^{\hat\jmath]}_\mu}(x)}+\dots=-\sqrt{|g|}\langle T_{[\hat\imath\hat\jmath]}(x)\rangle+\dots\,.
\end{equation}
Ultimately, we want to bootstrap the covariant form of the anomaly, which is expressed in terms of the curvatures only. This implies that $\mathcal{A}_{{\hat\imath}{\hat\jmath}}$ is a function of the metric.
We thus take two functional derivatives with respect to $X_\mu$ or $h_{\mu\nu}$ and then set them to zero\footnote{Equivalently, in the flat-space limit $g \to \eta$ we set the vierbein $e \to e_0$, such that $\eta_{\mu\nu}=\eta_{\hat\imath\hat\jmath}\tensor{e}{_0^{\hat\imath}_\mu}\tensor{e}{_0^{\hat\jmath}_\nu}$.}
\begin{subequations}
\begin{align}\!\!\!
(\mathcal{A}_{XX})^{ab}_{{\hat\imath}{\hat\jmath}}(1^{h_1}\!,2^{h_2}\!,3)\,\hat\delta({\textstyle\sum_i}p_i)&\coloneqq \varepsilon^{h_1}_{1,\mu}\ep^{h_2}_{2,\nu}\tensor{e}{_{[{\hat\imath}|}_\lambda}\frac{\de^3\Ga}{\de X^a_\mu(p_1)\de X^b_\nu(p_2)\de \tensor{e}{^{{\hat\jmath}]}_\lambda}(p_3)}\bigg|^{\text{cov}}_{X=0=\varphi,\,g=\eta}\!,\\\!
(\mathcal{A}_{Xg})^{a}_{{\hat\imath}{\hat\jmath}}(1^{h_1}\!,2^{h_2}\!,3)\,\hat\delta({\textstyle\sum_i}p_i)&\coloneqq \kappa\varepsilon^{h_1}_{1,\mu}\ep^{h_2}_{2,\rho\sigma}\tensor{e}{_{[{\hat\imath}|}_\lambda}\frac{\de^3\Ga}{\de X^a_\mu(p_1)\de g_{\rho\sigma}(p_2)\de \tensor{e}{^{{\hat\jmath}]}_\lambda}(p_3)}\bigg|^{\text{cov}}_{X=0=\varphi,\,g=\eta}\!,\label{eq:ALorentzXg3pt}\\\!
(\mathcal{A}_{gg})_{{\hat\imath}{\hat\jmath}}(1^{h_1}\!,2^{h_2}\!,3)\,\hat\delta({\textstyle\sum_i}p_i)&\coloneqq \kappa^2\varepsilon^{h_1}_{1,\mu\nu}\ep^{h_2}_{2,\rho\sigma}\tensor{e}{_{[{\hat\imath}|}_\lambda}\frac{\de^3\Ga}{\de g_{\mu\nu}(p_1)\de g_{\rho\sigma}(p_2)\de \tensor{e}{^{{\hat\jmath}]}_\lambda}(p_3)}\bigg|^{\text{cov}}_{X=\varphi=0,\,g=\eta}\!.\!
\end{align}
\end{subequations}
Since $[\xi_{\hat\imath\hat\jmath}]=0$, these form factors have mass dimension 2 in all three sectors, like the chiral and Weyl anomalies. The on-shell transversality of the metric does not imply that the vierbein are transverse. In fact, they are not transverse in either of their indices and all six components of $\xi_{\hat\imath\hat\jmath}$ are probed. As before, we keep $p_3^2\neq0$ while imposing the gauge constraints on legs 1 and 2, and we set $p_3^2=0$ only at the end. The building blocks are $\varepsilon_1$, $\varepsilon_2$, $p_1$ and $p_2$, now assembled into antisymmetric tensors that carry the free pair $[\hat\imath\hat\jmath]$. The color factors are $\tr(t^a_rt^b_r)=C_r\delta^{ab}$, $\tr\,t^a_r$ and none in the three sectors, respectively, with representation-independent coefficients. 

\paragraph{$\mathcal{A}_{XX}$ sector.}

Enforcing Bose symmetry $1\leftrightarrow2$ we obtain the following basis
\begin{align}\!
 & \mathcal{A}_{XX}^{ab,{\hat\imath}{\hat\jmath}}=C_{r_X}\delta^{ab}\Big\{a_1\Big[p_1^{[{\hat\imath}}\varepsilon_1^{{\hat\jmath}]}(p_1\!\cdot\varepsilon_2)+p_2^{[{\hat\imath}}\varepsilon_2^{{\hat\jmath}]}(p_2\!\cdot\varepsilon_1)\Big]
 + a_2\Big[p_1^{[{\hat\imath}}\varepsilon_2^{{\hat\jmath}]}(p_2\!\cdot\varepsilon_1)+p_2^{[{\hat\imath}}\varepsilon_1^{{\hat\jmath}]}(p_1\!\cdot\varepsilon_2)\Big] \\\!&\!
+a_1'\Big[(p_1\!\cdot\varepsilon_2)\LC^{{\hat\imath}{\hat\jmath}}(p_1,\varepsilon_1)+(p_2\!\cdot\varepsilon_1)\LC^{{\hat\imath}{\hat\jmath}}(p_2,\varepsilon_2)\Big]+a_2'\Big[(p_1\!\cdot\varepsilon_2)\LC^{{\hat\imath}{\hat\jmath}}(p_2,\varepsilon_1)+(p_2\!\cdot\varepsilon_1)\LC^{{\hat\imath}{\hat\jmath}}(p_1,\varepsilon_2)\Big]\Big\}\,,\nn
\end{align}
where $\LC^{\mu\nu}(a,b)\coloneqq \LC^{\mu\nu\rho\sigma}a_\rho b_\sigma$. 
Imposing invariance under $\varepsilon_i\to\varepsilon_i+\theta_ip_i$ at $p_3^2\neq0$ forces all four coefficients to vanish,
\begin{equation}
\mathcal{A}^{ab,{\hat\imath}{\hat\jmath}}_{XX}=0\,.
\end{equation}

\paragraph{$\mathcal{A}_{gg}$ sector.}

The bootstrapped amplitude is
\begin{align}\label{eq:ALorentzhhAnsatz}
\kappa^{-2}\mathcal{A}^{{\hat\imath}{\hat\jmath}}_{gg}&=\big(c_1\,(p_1\!\cdot\varepsilon_2)(p_2\!\cdot\varepsilon_1)+c_2\,(p_1\!\cdot p_2)(\varepsilon_1\cdot\varepsilon_2)\big)\big(p_1^{[{\hat\imath}}\varepsilon_1^{{\hat\jmath}]}(p_1\!\cdot\varepsilon_2)+p_2^{[{\hat\imath}}\varepsilon_2^{{\hat\jmath}]}(p_2\!\cdot\varepsilon_1)\big)\\
&+\big(c_3\,(p_1\!\cdot\varepsilon_2)(p_2\!\cdot\varepsilon_1)+c_4\,(p_1\!\cdot p_2)(\varepsilon_1\cdot\varepsilon_2)\big)\big(p_2^{[{\hat\imath}}\varepsilon_1^{{\hat\jmath}]}(p_1\!\cdot\varepsilon_2)+p_1^{[{\hat\imath}}\varepsilon_2^{{\hat\jmath}]}(p_2\!\cdot\varepsilon_1)\big)\nn\\
&+\big(c_1'(p_1\!\cdot\varepsilon_2)(p_2\!\cdot\varepsilon_1)+c_2'(p_1\!\cdot p_2)(\varepsilon_1\cdot\varepsilon_2)\big)\big((p_1\!\cdot\varepsilon_2)\LC^{{\hat\imath}{\hat\jmath}}(p_1,\varepsilon_1)+(p_2\!\cdot\varepsilon_1)\LC^{{\hat\imath}{\hat\jmath}}(p_2,\varepsilon_2)\big)\nn\\
&+\big(c_3'(p_1\!\cdot\varepsilon_2)(p_2\!\cdot\varepsilon_1)+c_4'(p_1\!\cdot p_2)(\varepsilon_1\cdot\varepsilon_2)\big)\big((p_1\!\cdot\varepsilon_2)\LC^{{\hat\imath}{\hat\jmath}}(p_2,\varepsilon_1)+(p_2\!\cdot\varepsilon_1)\LC^{{\hat\imath}{\hat\jmath}}(p_1,\varepsilon_2)\big) . \nn
\end{align}
The reduction to a basis of form factors is made difficult by the redundancy that the Schouten identity introduces among the $\mathcal{P}$-odd structures. This sector is the one that exhibits the most of them: we start from 17 form factors, which the Schouten identity reduces to the 4 independent ones above. Our systematic procedure is highlighted in \eqn{eqapp:17ops} for this specific example.

Again, this expression is invariant under a shift of the polarizations at $p_3^2\neq0$ if and only if all the coefficients vanish. The reasoning is the same as in the pure-gauge sector: the invariant antisymmetric tensors of this dimension are commutator-type contractions of the two linearized Riemann tensors, odd under $1\leftrightarrow2$ hence forbidden by the Bose symmetry of the amplitude. We thus have
\begin{equation}
\mathcal{A}^{{\hat\imath}{\hat\jmath}}_{gg}=0\,.
\end{equation}

\paragraph{$\mathcal{A}_{Xg}$ sector.}
The bootstrap reads
\begin{align}
\kappa^{-1}\mathcal{A}^{a,{\hat\imath}{\hat\jmath}}_{Xg}&=\tr(t_{r_X}^a)\Big\{(p_1\cdot\varepsilon_2)^2 \big[b_1 p_1^{[{\hat\imath}}\varepsilon_1^{{\hat\jmath}]}+b_2 p_2^{[{\hat\imath}}\varepsilon_1^{{\hat\jmath}]}\big]+b_3(p_1\cdot\varepsilon_2)(\varepsilon_1\cdot\varepsilon_2)p_1^{[{\hat\imath}}p_2^{{\hat\jmath}]}\nn\\
&+(p_1\cdot\varepsilon_2)(p_2\cdot\varepsilon_1)\big[b_4\,p_1^{[{\hat\imath}}\varepsilon_2^{{\hat\jmath}]}+b_5 p_2^{[{\hat\imath}}\varepsilon_2^{{\hat\jmath}]}\big]+b_6 (p_1\cdot p_2)(p_1\cdot\varepsilon_2)\varepsilon_1^{[{\hat\imath}}\varepsilon_2^{{\hat\jmath}]}\nn\\
&+(p_1\cdot p_2)(\varepsilon_1\cdot\varepsilon_2)\big[b_7 p_1^{[{\hat\imath}}\varepsilon_2^{{\hat\jmath}]}+b_8 p_2^{[{\hat\imath}}\varepsilon_2^{{\hat\jmath}]}\big]\\
&+(p_1\cdot\varepsilon_2)^2\big[b_1'\LC^{{\hat\imath}{\hat\jmath}}(p_1,\varepsilon_1)+b_2'\LC^{{\hat\imath}{\hat\jmath}}(p_2,\varepsilon_1)\big]+b_3'(p_1\cdot\varepsilon_2)(\varepsilon_1\cdot\varepsilon_2)\LC^{{\hat\imath}{\hat\jmath}}(p_1,p_2)\nn\\
&+(p_1\cdot\varepsilon_2)(p_2\cdot\varepsilon_1)\big[b_4'\LC^{{\hat\imath}{\hat\jmath}}(p_1,\varepsilon_2)+b_5'\LC^{{\hat\imath}{\hat\jmath}}(p_2,\varepsilon_2)\big]+b_6'(p_1\cdot p_2)(p_1\cdot\varepsilon_2)\LC^{{\hat\imath}{\hat\jmath}}(\varepsilon_1,\varepsilon_2)\nn\\
&+(p_1\cdot p_2)(\varepsilon_1\cdot \varepsilon_2)\big[b_7'\LC^{{\hat\imath}{\hat\jmath}}(p_1,\varepsilon_2)+b_8'\LC^{{\hat\imath}{\hat\jmath}}(p_2,\varepsilon_2)\big]\nn\\
& +\frac{1}{\Lambda^2} \Big(p_1^{[{\hat\imath}}\, p_2^{{\hat\jmath}]}\, (p_1\cdot\varepsilon_2)\big[ b_9(p_1\cdot\varepsilon_2)(p_2\cdot\varepsilon_1) + b_{10}(p_1\cdot p_2)(\varepsilon_1\cdot\varepsilon_2) \big] \nn \\
& \qquad +p_1^{[{\hat\imath}}\, \varepsilon_2^{{\hat\jmath}]}\, (p_1\cdot p_2)\big[ b_{11}(p_1\cdot\varepsilon_2)(p_2\cdot\varepsilon_1) + b_{12}(p_1\cdot p_2)(\varepsilon_1\cdot\varepsilon_2) \big] \nn\\
& \qquad+p_2^{[{\hat\imath}}\, \varepsilon_2^{{\hat\jmath}]}\, (p_1\cdot p_2)\big[ b_{13}(p_1\cdot\varepsilon_2)(p_2\cdot\varepsilon_1) + b_{14}(p_1\cdot p_2)(\varepsilon_1\cdot\varepsilon_2) \big]\nn \\
& \qquad+(p_1\cdot p_2)(p_1\cdot\varepsilon_2)^2 \big[ b_{15}p_1^{[{\hat\imath}}\, \varepsilon_1^{{\hat\jmath}]}+b_{16}\, p_2^{[{\hat\imath}}\, \varepsilon_1^{{\hat\jmath}]}\big]+ b_{17} \varepsilon_1^{[{\hat\imath}}\, \varepsilon_2^{{\hat\jmath}]}\, (p_1\cdot p_2)^2\, (p_1\cdot\varepsilon_2)\nn\\
& \qquad+\LC^{{\hat\imath}{\hat\jmath}}(p_1,p_2)\,(p_1\cdot\varepsilon_2)\big[ b_9'(p_1\cdot\varepsilon_2)(p_2\cdot\varepsilon_1) + b_{10}'(p_1\cdot p_2)(\varepsilon_1\cdot\varepsilon_2) \big]\nn \\
& \qquad+\LC^{{\hat\imath}{\hat\jmath}}(p_1,\varepsilon_2)\,(p_1\cdot p_2)\big[ b_{11}'(p_1\cdot\varepsilon_2)(p_2\cdot\varepsilon_1) + b_{12}'(p_1\cdot p_2)(\varepsilon_1\cdot\varepsilon_2) \big]\nn \\
& \qquad+\LC^{{\hat\imath}{\hat\jmath}}(p_2,\varepsilon_2)\,(p_1\cdot p_2)\big[ b_{13}'(p_1\cdot\varepsilon_2)(p_2\cdot\varepsilon_1) + b_{14}'(p_1\cdot p_2)(\varepsilon_1\cdot\varepsilon_2) \big]\nn \\
& \qquad+(p_1\cdot\varepsilon_2)^2\,\LC^{[{\hat\imath}}(p_1,p_2,\varepsilon_1)\big[b_{15}'p_1^{{\hat\jmath}]} + b_{16}'p_2^{{\hat\jmath}]}\big]
+b_{17}'\LC^{{\hat\imath}{\hat\jmath}}(\varepsilon_1,\varepsilon_2) (p_1\cdot p_2)^2 (p_1\cdot\varepsilon_2) \Big) \Big\}\,.\nn
\end{align}
This time, we have to keep the form factors with a dimensionful coefficient $\propto 1/\Lambda^2$, since the two with coefficients $b_9$ and $b_9'$ are not proportional to $p_1\cdot p_2$. This implies that after imposing the gauge constraints, a form factor may survive on shell. Even higher-order form factors $\propto 1/\Lambda^{k>2}$ are all proportional to $p_1\cdot p_2$, hence vanish on shell. In contrast, in the previous anomaly bootstraps, all the higher-order form factors $\propto 1/\Lambda^{k>0}$ were proportional to $p_1\cdot p_2$, hence vanished on shell. The same is true in the pure-gauge and pure-gravity sectors above, once Bose symmetry is imposed. There, the only structures of order $1/\Lambda^2$ without a factor of $p_1\cdot p_2$ involve $p_1^{[{\hat\imath}}p_2^{{\hat\jmath}]}$ and $\LC^{{\hat\imath}{\hat\jmath}}(p_1,p_2)$, which are odd under $1\leftrightarrow2$.

Invariance under the shifts of the polarizations at $p_3^2\neq0$ can only be achieved if
\begin{alignat}{2}
&b_8+b_5&\;=\;& 0\,,\qquad b_1=b_2=b_3=b_4=b_6=b_7=0\,,\nn\\*
&b_8'+b_5'&\;=\;& 0\,,\qquad b_1'=b_2'=b_3'=b_4'=b_6'=b_7'=0\,,
\end{alignat}
and
\begin{align}
   &b_{13}+b_{14}=0\,,\qquad b_9=-b_{10}=b_{12}=-b_{11}\,,\qquad b_{15}=b_{16}=b_{17}=0\,,\nn\\*
   &b'_{13}+b'_{14}=0\,,\qquad b'_9=-b'_{10}=b'_{12}=-b'_{11}\,,\qquad b'_{15}=b'_{16}=b'_{17}=0\,.
\end{align}
for the $1/\Lambda^2$ terms.

Taking the third leg on shell, $p_3^2=2\,p_1\cdot p_2=0$, we obtain
\begin{align}
\mathcal{A}^{a,{\hat\imath}{\hat\jmath}}_{Xg}=\kappa\tr (t_{r_X}^a)\bigg\{(p_1\cdot\varepsilon_2)(p_2\cdot\varepsilon_1)\Big(C_1\,p_2^{[{\hat\imath}}\varepsilon_2^{{\hat\jmath}]}+C_2\,\LC^{{\hat\imath}{\hat\jmath}}(p_2,\varepsilon_2)\Big)&\nn\\
+\frac{1}{\Lambda^2} (p_1\cdot\varepsilon_2)^2(p_2\cdot\varepsilon_1)\Big(C_3\,p_1^{[{\hat\imath}}\, p_2^{{\hat\jmath}]}+C_4\,\LC^{{\hat\imath}{\hat\jmath}}(p_1,p_2)\Big)&\bigg\}\,,
\label{eq:ALorentzXgAnsatz}
\end{align}
which is only nonvanishing for an abelian gauge group.
As explained above, the cross-sector of the Lorentz anomaly is the only one that has a form factor with a dimensionful coefficient that survives on shell.

Let us now apply the charge conjugation consistency constraints. The ansatz~\eqref{eq:ALorentzXgAnsatz} is $\mathcal{C}$-even, since momenta, polarizations and $\tr\,t^a_r$ are invariant. For a classically $\mathcal{C}$-even theory and using~\ref{CParity}, \eqn{eq:ALorentzXg3pt} is $\mathcal{C}$-odd for $X=V$ and $\mathcal{C}$-even for $X=A$, since the metric and vierbein are $\mathcal{C}$-even. This implies that $\mathcal{A}_{Vg}=0$ and $\mathcal{A}_{Ag}\neq0$ is allowed. By the argument of \sec{sec:chiral}, an axial field requires massless fermions with independently gauged chiralities, so the Lorentz anomaly is also an effect of chiral fermions only.

For a classically $\mathcal{P}$-even theory, such as a Dirac fermion coupled to an axial field, using \tab{tab:CPT1} acting on \eqn{eq:ALorentzXg3pt}, we have on one hand
\begin{equation}
\mathcal{P}\mathcal{A}^{a,\mu\nu}_{Ag}(1^{h_1}\!,2^{h_2}\!,3)=-\mathcal{A}^{a}_{Ag,\mu\nu}(1^{-h_1}\!,2^{-h_2}\!,3)\,,
\label{eq:LorentzPdef}
\end{equation}
where $\mathcal{A}_{Ag}^{a,\mu\nu} \coloneqq e^\mu{}_{\hat\imath} e^\nu{}_{\hat\jmath} \mathcal{A}_{Ag}^{a,{\hat\imath}{\hat\jmath}}$. On the other hand, using \tab{tab:CPT2}, it acts on \eqn{eq:ALorentzXgAnsatz} as
\begin{align}
\label{eq:LorentzPansatz}
    \mathcal{P}\mathcal{A}^{a,\mu\nu}_{Ag}(1^{h_1}\!,2^{h_2}\!,3)=\kappa\,g_A \tr (t_{r_A}^a)\bigg[(p_1\cdot\varepsilon_2)(p_2\cdot\varepsilon_1) & \Big(C_1\,p_2^{[\mu}\varepsilon_2^{\nu]}-C_2\,\LC^{\mu\nu}(p_2,\varepsilon_2)\Big) \\*
   +\frac{1}{\Lambda^2} (p_1\cdot\varepsilon_2)^2(p_2\cdot\varepsilon_1) & \Big(C_3\,p_1^{[\mu} p_2^{\nu]}-C_4\,\LC^{\mu\nu}(p_1,p_2)\Big)\bigg]_{h_i\to-h_i}\,. \nn
\end{align}
Comparing the two equations gives $C_1=C_3=0$. 

Concerning the case of Weyl fermions which classically violate $\mathcal{C}$ and $\mathcal{P}$, we resort to the same procedure as for the other anomalies, that is to say we leverage the universality of the coefficients to constrain them in the case where the Weyl fermions are identically gauged $r_L=r_R=r$ which restores classical $\mathcal{C}$- and $\mathcal{P}$-invariance. Likewise, we find the Lorentz anomaly cancellation condition
\begin{equation}
\sum_{\text{left }\chi}g_\chi-\sum_{\text{right }\eta}g_\eta=0\,,
\label{eq:Lorentzcancel}
\end{equation}
which is the same as for the axial-gravitational and diffeomorphism anomalies.

The phases of the surviving coefficients are fixed by the \ref{CPT} assumption, with an outcome that differs from the previous sections. Under $\mathcal{CPT}$, \eqn{eq:ALorentzXg3pt} flips sign and helicities. The ansatz transforms into itself with flipped helicities and the coefficients are complex-conjugated. These imply that the remaining coefficients are such that $C_2=i\,C_{\rm L}$ and $C_4=i\,C_{\rm L}'$ with $C_{\rm L},C_{\rm L}'\in\mathbb{R}$,
\begin{align}
    \mathcal{A}^{a,{\hat\imath}{\hat\jmath}}_{Ag}(1^{h_1}\!,2^{h_2}\!,3)&=i\,C_{\rm L}\,\kappa\,g_A\tr(t^a_{r_{A}})\,(p_1\cdot\varepsilon_2)(p_2\cdot\varepsilon_1)\,\LC^{{\hat\imath}{\hat\jmath}}(p_2,\varepsilon_2)\nn\\
    &+\frac{i}{\Lambda^2}\,C_{\rm L}'\,\kappa\,g_A\tr(t^a_{r_A})\, (p_1\cdot \varepsilon_2)^2(p_2\cdot\varepsilon_1)\,\LC^{{\hat\imath}{\hat\jmath}}(p_1,p_2)\,,\label{eq:Lorentzresult}
\end{align}
which is only nonvanishing for an abelian gauge group.
The factor of~$i$ does not conflict with the reality of the anomaly in position space. The operator $R^{{\hat\imath}{\hat\jmath}}{}_{\mu\nu}\widetilde F^{\mu\nu}$ contains three linearized field strengths, each of which brings a factor of~$i$ in momentum space. In the cross-sector of  the diffeomorphism anomaly, the divergence acting on $\xi_\mu$ supplied a fourth factor $i$ in momentum space such that the numerical coefficient turned out real under $\cal CPT$. As we will see below, the position-space off-shell uplift is indeed real.

Like in the previous sections, we use the on-shell expressions of the curvatures $R^{{\hat\imath}{\hat\jmath}}{}_{\mu\nu}\to-\frac{\kappa}{2}f_2^{{\hat\imath}{\hat\jmath}}f_{2,\mu\nu}$  and $F^{\mu\nu}\to f_1^{\mu\nu}$. In particular, one can verify that since $f_2^{{\hat\imath}{\hat\jmath}}(f_2\cdot\widetilde f_1)=\widetilde f_2^{{\hat\imath}{\hat\jmath}}(f_1\cdot f_2)$ with $\widetilde f_{1/2}^{{\hat\imath}{\hat\jmath}}=-i\,\LC^{{\hat\imath}{\hat\jmath}}(p_{1/2},\varepsilon_{1/2})$, there is only one $\mathcal{P}$-odd structure with a dimensionless coefficient, and therefore
\begin{equation}
\xi_{\hat\imath\hat\jmath}R^{{\hat\imath}{\hat\jmath}}{}_{\mu\nu}\widetilde F^{\mu\nu}\;\to\; i\kappa\,\xi_{\hat\imath\hat\jmath}\LC^{{\hat\imath}{\hat\jmath}}(p_2,\varepsilon_2)\big[(\varepsilon_1\cdot p_2)(\varepsilon_2\cdot p_1)-(p_1\cdot p_2)(\varepsilon_1\cdot\varepsilon_2)\big]\,,
\label{eq:dictionaryLorentz}
\end{equation}
valid for $p_3^2\neq0$, which is the invariant structure of the ansatz with a dimensionless coefficient and carries the expected factor of~$i$.
The structure of order $1/\Lambda^2$ contains two more derivatives, which act on the gauge leg.
We find
\begin{equation}
\begin{aligned}
\xi_{\hat\imath\hat\jmath}\,(D_\lambda D^{\hat\imath}\widetilde F_{\alpha\beta})\,R^{{\hat\jmath}\lambda\alpha\beta}\;\to\;\frac{i\kappa}{2}\,\xi_{\hat\imath\hat\jmath}&\Big[(p_1\cdot\varepsilon_2)\,\LC^{{\hat\imath}{\hat\jmath}}(p_1,p_2)-(p_1\cdot p_2)\,\LC^{{\hat\imath}{\hat\jmath}}(p_1,\varepsilon_2)\Big]\\
\times&\big[(\varepsilon_1\cdot p_2)(\varepsilon_2\cdot p_1)-(p_1\cdot p_2)(\varepsilon_1\cdot\varepsilon_2)\big]\,,
\end{aligned}
\label{eq:dictionaryLorentzLambda}
\end{equation}
again valid for $p_3^2\neq0$.
This is the invariant combination $b'_9=-b'_{10}=b'_{12}=-b'_{11}$ of the ansatz.
At $p_3^2=0$ it reduces to the second structure of \eqn{eq:Lorentzresult}, with the same factor of~$i$.
The Lorentz anomaly therefore uplifts to
\begin{align}\label{eq:Lorentzuplift}
    \delta^L_\xi\Gamma\Big|_{\rm cov}=g_A\tr(t^a_{r_A})\int\!\dd\sqrt{|g|}\;\xi_{\hat\imath\hat\jmath}\Big[C_{\rm L}\,R^{{\hat\imath}{\hat\jmath}}{}_{\mu\nu}\widetilde F_A^{a,\mu\nu}+\frac{2\,C_{\rm L}'}{\Lambda^2}\,(D_\lambda D^{\hat\imath}\widetilde F^a_{A,\alpha\beta})\,R^{{\hat\jmath}\lambda\alpha\beta}\Big]\,.
\end{align}
The first term is the covariant Lorentz anomaly of~\cite{Leutwyler:1984nd,Leutwyler:1985ar,Nieh:1984vx,Caneschi:1985an,Yajima:1986bi,Larue:2023qxw}.
For Weyl fermions with independently gauged chiralities, the chain rule following from \eqn{eq:LRfromVA} multiplies $C_{\rm L}$ and $C_{\rm L}'$ by $\mp\frac12$ for the left- and right-handed fields. The uplift then reads
\begin{align}\label{eq:LorentzupliftLR}
\delta^L_\xi\Gamma\Big|_{\rm cov}=-\frac12\int\!\dd\sqrt{|g|}\;\xi_{\hat\imath\hat\jmath}\bigg\{&C_{\rm L}\,R^{{\hat\imath}{\hat\jmath}}{}_{\mu\nu}\Big[\sum_{\text{left }\chi}g_\chi\text{tr}_{r_\chi}\widetilde F_L^{\mu\nu}-\sum_{\text{right }\eta}g_\eta\text{tr}_{r_\eta}\widetilde F_R^{\mu\nu}\Big]\\
&+\frac{2\,C_{\rm L}'}{\Lambda^2}\,R^{{\hat\jmath}\lambda\alpha\beta}\,D_\lambda D^{\hat\imath}\Big[\sum_{\text{left }\chi}g_\chi\text{tr}_{r_\chi}\widetilde F^L_{\alpha\beta}-\sum_{\text{right }\eta}g_\eta\text{tr}_{r_\eta}\widetilde F^R_{\alpha\beta}\Big]\bigg\}\,.\nn
\end{align}

The second term is of a different nature.
The contracted Bianchi identity expresses $D_\lambda R^{{\hat\jmath}\lambda\alpha\beta}$ through derivatives of the Ricci tensor, which vanish for gravitons on shell.
Up to such terms the second term of \eqn{eq:Lorentzuplift} is therefore of the form $\xi_{\hat\imath\hat\jmath}D_\lambda J^{\lambda {\hat\imath}{\hat\jmath}}$, with the covariant current
\begin{equation}
J^{\lambda {\hat\imath}{\hat\jmath}}=g_A\tr (t_{r_A}^a)\,(D^{[{\hat\imath}}\widetilde F^a_{A,\alpha\beta})\,R^{{\hat\jmath}]\lambda\alpha\beta}\,.
\label{eq:trivialcurrent}
\end{equation}
An anomaly of this form is cohomologically trivial, that is to say it can be removed by an adequate choice of renormalization.
Indeed, since the spin connection transforms as $\delta^L_\xi\omega_{\lambda,{\hat\imath}{\hat\jmath}}=D_\lambda\xi_{\hat\imath\hat\jmath}$, the Lorentz variation of the local polynomial counterterm
\begin{equation}
W_{\text{ct}}\propto\int\!\dd\sqrt{|g|}\;\omega_{\lambda,{\hat\imath}{\hat\jmath}}\,J^{\lambda {\hat\imath}{\hat\jmath}}
\label{eq:trivialcounterterm}
\end{equation}
is precisely proportional to $\int\!\dd\sqrt{|g|}\,\xi_{\hat\imath\hat\jmath}D_\lambda J^{\lambda {\hat\imath}{\hat\jmath}}$, up to terms with more fields that don't enter the on-shell three-point function. Including it as a renormalization counterterm, with the appropriate coefficient proportional to $1/\Lambda^2$, will thus exactly cancel the second term of \eqn{eq:Lorentzuplift} from the Lorentz anomaly.
This functional is also invariant under diffeomorphisms and gauge transformations, which ensures that other sectors are unaffected.
The same reasoning does not apply to the first term, which is therefore a nontrivial anomaly, like all the others that we bootstrapped previously.\footnote{Note that there exists a local counterterm that can shift the Lorentz anomaly to the diffeomorphism anomaly, and conversely~\cite{Alvarez-Gaume:1983ict,Bardeen:1984pm,Caneschi:1985an}. However, as pointed out by Leutwyler \textit{et al.} in \cite{Leutwyler:1984nd,Leutwyler:1985ar}, this counterterm is nonpolynomial and therefore disallowed by the rules of renormalization. Nonetheless, in linearized gravity and at fixed order in the number of gravitons, it is polynomial and therefore allowed. }
The constant $C_{\rm L}$ is thus the only physical data of the Lorentz anomaly at three points.

\section{Consistent-anomaly bootstrap}
\label{sec:consistent_anomaly}

As discussed in \sec{sec:variation}, the anomalies also exist in a consistent form that respects the WZcc. These are integrability conditions and simply translate the fact that the anomaly arises from the variation of a functional. In this section, we drop the~\ref{Covariant} assumption and its corollary~\ref{GaugeConstraints}, and show how the consistent anomalies can be bootstrapped.
For identical gauge groups the WZcc take the form~\eqref{eq:WZ}, and more generally they also impose constraints on how different symmetries mix, as we will see below. However, the WZcc on the three-point chiral anomaly form factor can be derived straightforwardly as
\begin{align}
\partial^{\nu}_{x_j}\partial^\rho_{x_k}\,
\frac{\delta^3\Gamma}{\delta X^{a_i}_\mu(x_i)\,\delta Y^{a_j}_\nu(x_j)\,\delta Z^{a_k}_\rho(x_k)} &
=\partial^{\rho}_{x_k}\partial^\nu_{x_j}\,
\frac{\delta^3\Gamma}{\delta X^{a_i}_\mu(x_i)\,\delta Y^{a_j}_\nu(x_j)\,\delta Z^{a_k}_\rho(x_k)}\nn\\
\Rightarrow \qquad \partial^\nu_{x_j}\,\mathcal{A}^{a_ia_ja_k}_{XYZ,\mu\nu}(x_i,x_j;x_k) &
=\partial^{\nu}_{x_k}\,\mathcal{A}^{a_ia_ka_j}_{XZY,\mu\nu}(x_i,x_k;x_j)\,,\label{eq:WZccpositionsp}
\end{align}
where the first line is trivial, and therefore the second line simply encodes the information that the three-point chiral anomaly functional
\begin{equation}\label{eq:AXYZ}
\mathcal{A}^{a_ia_ja_k}_{XYZ,\mu\nu}(x_i,x_j;x_k)
\coloneq\partial^{\rho}_{x_k}\,
\frac{\delta^3\Gamma}{\delta X^{a_i}_\mu(x_i)\,\delta Y^{a_j}_\nu(x_j)\,\delta Z^{a_k}_\rho(x_k)}
\end{equation}
is the variation of a functional. Note that for clarity, the semicolon in the argument separates the current leg from the non-current legs. 

Although \eqn{eq:WZccpositionsp} seems trivial, it imposes nontrivial constraints on the bootstrapped amplitudes and on anomalies in general. In momentum space, the WZcc are expressed as
\begin{equation}\label{eq:WZcc}
\mathcal{F}^{a_ia_ja_k}_{XYZ}(\varepsilon_i,p_i;p_j,p_j)
=\mathcal{F}^{a_ia_ka_j}_{XZY}(\varepsilon_i,p_i;p_k,p_k) \,,
\end{equation}
where
\begin{equation}\label{eq:Fdefinition}
\mathcal{F}^{a_ia_ja_k}_{XYZ}(\varepsilon_i,p_i;\varepsilon_j,p_j)
\coloneq\varepsilon_i^{\mu}\,\varepsilon_j^{\nu}\,
\mathcal{A}^{a_ia_ja_k}_{XYZ,\mu\nu}(p_i,p_j;-p_i-p_j)\,.
\end{equation}
where $\mathcal{A}^{a_ia_ja_k}_{XYZ,\mu\nu}$ is \eqn{eq:AXYZ} in momentum space with the momentum-conserving $\delta$ stripped off. For $Y=Z=X$, ${\cal F}_{XXX}$ is exactly the quantity we bootstrapped in \eqn{eq:AchiralAnsatzXXX}. In \eqn{eq:Fdefinition}, the momentum of the current leg is $-p_i-p_j$.

Two new difficulties occur when enforcing the WZcc on the bootstrapped amplitude. The first is that the bootstrapped amplitudes that we have used so far were for on-shell non-current legs, whereas only the current leg was off shell. Keeping one leg off shell was necessary to obtain nontrivial constraints from~\ref{GaugeConstraints}. However, the WZcc enforce Bose symmetry between all three legs, such that \eqn{eq:WZcc} relates amplitudes where the current leg is exchanged for a non-current leg. On the left-hand side of \eqn{eq:WZcc}, the current leg has momentum $-p_i-p_j$, whereas it has momentum $-p_i-p_k$ on the right-hand side. It is then impossible to simultaneously have only the current leg off shell on both sides. Hence we need a bootstrap that keeps the non-current legs off shell, so our ansatz must be extended.

The second difficulty concerns trivial anomalies, which we have encountered at the end of \sec{sec:var_lor}. Trivial anomalies are anomalies that are expressed as the variation of a \emph{local} functional, they are thus by definition integrable and trivial solutions to the WZcc. In contrast, nontrivial consistent anomalies are only integrable in a \emph{nonlocal} functional. Due to the covariance restriction, such trivial anomalies are very constrained in the covariant form of the anomalies, and as we saw, only one subsisted at the end of our bootstrap procedure in the cross-sector of the Lorentz anomaly. Besides, it came with a dimensionful coefficient as opposed to all the other nontrivial anomalies that we bootstrapped. When bootstrapping the consistent form of the anomalies, it is expected that trivial anomalies that survive on shell will proliferate, making the bootstrap less efficient.

In the following, we show how the WZcc can nonetheless be enforced on the chiral anomaly ansatz. We will also introduce a new assumption that will keep the bootstrap of consistent anomalies manageable by fixing a choice of trivial anomalies. Although we only expressed the WZcc on the three-point chiral (and diffeomorphism) anomaly functional~\eqref{eq:WZcc}, they can be equally expressed to include the Lorentz and Weyl anomalies and applied for their bootstrap. An explicit sector-by-sector bootstrap of all consistent anomalies is out of the scope of this paper.

\subsection{Consistent chiral anomaly: $\mathcal{A}_{XXX}$ sector}

We consider the chiral anomaly when all three legs are identical. As discussed above, the bootstrap~\eqref{eq:AchiralAnsatzXXX} has to be extended off shell. Using the Bose symmetry of the non-current legs it reads
\begin{align}
{\cal F}^{abc}_{XXX}(\varepsilon_i,p_i;\varepsilon_j,p_j)&=d_{r_X}^{abc}\Big\{a_1(\varepsilon_i\cdot p_j)(\varepsilon_j\cdot p_i)+a_2(p_i\cdot p_j)(\varepsilon_i\cdot\varepsilon_j)+a_3\,\LC(\varepsilon_i,\varepsilon_j,p_i,p_j)\nn\\
&+\Lambda^2 a_4 (\varepsilon_i\cdot \varepsilon_j)+\bar a_1(p_i^2+p_j^2)(\varepsilon_i\cdot \varepsilon_j)+\bar a_2(\varepsilon_i\cdot p_i)(\varepsilon_j\cdot p_j)\label{eq:AXXXconsistentBS}\\
&+\bar a_3\big((\varepsilon_i\cdot p_i)(\varepsilon_j\cdot p_i)+(\varepsilon_j\cdot p_j)(\varepsilon_i\cdot p_j)\big)\Big\}\nn\,.
\end{align}
Bose symmetry allows the factor $f^{abc}$ only in front of structures that are odd under the exchange of the two legs, namely $(p_i^2-p_j^2)(\varepsilon_i\cdot\varepsilon_j)$ and $(\varepsilon_i\cdot p_i)(\varepsilon_j\cdot p_i)-(\varepsilon_j\cdot p_j)(\varepsilon_i\cdot p_j)$. They vanish when the two legs are on shell and they decouple from the $d^{abc}_{r_X}$ structures in the WZcc, so we do not write them. We omit any higher-order form factor with coefficients of negative mass dimension, since they will vanish when all legs are put on shell at the end. Note that we kept the name for the coefficients as in \eqn{eq:AchiralAnsatzXXX}, although they are different coefficients since the two anomalies differ by the BZ polynomial.

Since we choose the specific kinematics such that $p_1$ and $p_2$ are on shell but $p_3$ is off shell (and $p_3\cdot\varepsilon_3\neq0$), the WZcc~\eqref{eq:WZcc} provide two independent constraints on the ansatz~\eqref{eq:AXXXconsistentBS}
\begin{subequations}\label{eq:WZccXXX}
\begin{align}
&\mathcal{F}^{a_1a_2a_3}_{XXX}(\varepsilon_1,p_1;p_2,p_2)
=\mathcal{F}^{a_1a_3a_2}_{XXX}(\varepsilon_1,p_1;p_3,p_3)\,,\label{eq:WZccXXXA}\\
&\mathcal{F}^{a_3a_1a_2}_{XXX}(\varepsilon_3,p_3;p_1,p_1)
=\mathcal{F}^{a_3a_2a_1}_{XXX}(\varepsilon_3,p_3;p_2,p_2)\label{eq:WZccXXXB}\,.
\end{align} 
\end{subequations}
These are verified if and only if
\begin{equation}
a_4=0\,, \qquad \bar a_1+\bar a_3=0\,, \qquad 2\,\bar a_1-a_1-a_2=0\,.
\end{equation}
These constraints are weaker than those obtained for the covariant anomaly for which $a_1+a_2=0$. This is the proliferation of trivial anomalies we discussed above. Indeed, these two coefficients can be related by the introduction of a local renormalization counterterm
\begin{subequations}
\begin{align}
\Gamma_{\rm ct}&=\lambda\,d^{abc}_{r_X}\int\!\dd\;X^a_\mu X^{b\mu}\,\partial_\nu X^{c\nu}\,,\\[4pt]
\delta_\theta\Gamma_{\rm ct}&=-\lambda\,d^{abc}_{r_X}\int\!\dd\;\Big[\,2\,\partial_\mu\theta^a\,X^{b\mu}\,\partial_\nu X^{c\nu}
+X^a_\mu X^{b\mu}\,\partial^2\theta^c\Big]\,.
\end{align}
\end{subequations}
which in momentum space shifts the anomaly three-point functional by
\begin{align}
\delta\mathcal{F}^{a_1a_2a_3}_{XXX}(\varepsilon_1,p_1;\varepsilon_2,p_2) & =-
\lambda\,d^{a_1a_2a_3}_{r_X}\Big\{{-}4(p_1\cdot p_2)(\varepsilon_1\cdot\varepsilon_2)-2\,(p_1^2+p_2^2)(\varepsilon_1\cdot\varepsilon_2) \\ & \quad
+4\,(\varepsilon_1\cdot p_1)(\varepsilon_2\cdot p_2)+2\big[(\varepsilon_1\cdot p_1)(\varepsilon_2\cdot p_1)+(\varepsilon_2\cdot p_2)(\varepsilon_1\cdot p_2)\big]\Big\}\,,\nn
\end{align}
which shifts the coefficients as
\begin{equation}
\delta a_2=4\lambda\,, \qquad \delta \bar a_1=2\lambda\,, \qquad \delta\bar a_2=-4\lambda\,, \qquad \delta\bar a_3=-2\lambda\,.
\end{equation}
Choosing $\lambda=-\bar a_1/2$ in particular sets $a_1+a_2=0$, which restores the constraints that we immediately got in the covariant-anomaly bootstrap.

Regardless, when all three legs are on shell we are left with
\begin{align}
{\cal F}^{abc}_{XXX}(\varepsilon_1,p_1;\varepsilon_2,p_2)&=d_{r_X}^{abc}\Big\{a_1(\varepsilon_1\cdot p_2)(\varepsilon_2\cdot p_1)+a_3\,\LC(\varepsilon_1,\varepsilon_2,p_1,p_2)\Big\}\nn\,.
\end{align}
This is exactly the same expression as the covariant anomaly~\eqref{eq:AchiralXXXBS1} (with different coefficients). The $\mathcal{C}$ and $\mathcal{P}$ constraints thus apply identically.
This implies that, on shell, the three-point consistent and covariant chiral anomalies are proportional up to trivial anomalies:
\begin{equation}\label{eq:AconAcov}
\mathcal{A}^{\text{cons}}_{XXX}\,\propto\,\mathcal{A}^{\text{cov}}_{XXX}\,[\text{trivial anomalies}]\;.
\end{equation}
Here, $X$ can be a vector, an axial-vector, or a gauge field $L$ (resp. $R$) coupling to a left-handed (resp. right-handed) Weyl fermion. As we will see below, the relative factors between the covariant and consistent anomalies, and between the different sectors of the consistent anomaly, can be fixed by adding a three-point trivial anomaly that restores the vector symmetry.

\subsection{Consistent chiral anomaly: mixed sectors}

Since the WZcc are constraints between different current legs, they mix different anomalies when the legs are of different nature.
When graviton and gauge legs mix in \eqn{eq:WZccpositionsp}, we obtain, in particular, the mixed three-point WZcc between the chiral and diffeomorphism anomalies
\begin{subequations}\label{eq:WZccchiraldiffeo1}
\begin{align}
\partial^\rho_{x_j}\mathcal{A}^{\text{chiral},a_k}_{ggX,(\mu\nu),(\rho\sigma)}(x_i,x_j;x_k)&=-\frac{1}{2}\partial^\rho_{x_k}\mathcal{A}^{\text{diffeo},a_k}_{gXg,(\mu\nu),\rho,\sigma}(x_i,x_k;x_j)\,,\\
\partial^\mu_{x_j}\mathcal{A}^{\text{chiral},a_ia_k}_{XgY,\lambda,(\mu\nu)}(x_i,x_j;x_k)&=-\frac{1}{2}\partial^\rho_{x_k}\mathcal{A}^{\text{diffeo},a_ia_k}_{XYg,\lambda,\rho,\nu}(x_i,x_k;x_j)\,,
\end{align}
\end{subequations}
where
\begin{subequations}
\begin{align}
\mathcal{A}^{\text{chiral},a_k}_{ggX,(\mu\nu),(\rho\sigma)}(x_i,x_j;x_k) & \coloneqq \partial^\lambda_{x_k}\frac{\delta^3\Gamma}{\delta g_{\mu\nu}(x_i)\delta g_{\rho\sigma}(x_j)\delta X^{a_k}_\lambda(x_k)}\,,\\
\mathcal{A}^{\text{chiral},a_ia_k}_{XgY,\rho,(\mu\nu)}(x_i,x_j;x_k)& \coloneqq \partial^\lambda_{x_k}\frac{\delta^3\Gamma}{\delta X^{a_i}_\rho(x_i)\delta g_{\mu\nu}(x_j)\delta Y_\lambda^{a_k}(x_k)}\,,\\
\mathcal{A}^{\text{diffeo},a_j}_{gXg,(\mu\nu),\rho,\sigma}(x_i,x_j;x_k)& \coloneqq -2\partial^\lambda_{x_k}\frac{\delta^3\Gamma}{\delta g_{\mu\nu}(x_i)\delta X_\rho^{a_j}(x_j)\delta g_{\lambda\sigma}(x_k)}\,,\\
\mathcal{A}^{\text{diffeo},a_ia_j}_{XYg,\mu,\nu,\rho}(x_i,x_j;x_k)& \coloneqq -2\partial^\lambda_{x_k}\frac{\delta^3\Gamma}{\delta X^{a_i}_\mu(x_i)\delta Y^{a_j}_\nu(x_j)\delta g_{\lambda\rho}(x_k)}\,.
\end{align}
\end{subequations}
These will therefore relate the coefficients of the diffeomorphism and chiral anomalies, hence yielding few constraints on each sector. One additional assumption that we may introduce is to consider that when bootstrapping an anomaly, the other symmetries are preserved. This will in fact fix a choice of trivial anomalies. This is a new assumption:
\begin{description}
\item[\namedlabel{NonAnomalous}{(NA)\;\!}] When bootstrapping the consistent anomaly of a given symmetry, we assume that the other symmetries of the theory are nonanomalous.
\end{description}
In the case at hand, \ref{NonAnomalous} stipulates that the diffeomorphism anomaly vanishes. In that case, \eqn{eq:WZccchiraldiffeo1} simply becomes
\begin{subequations}\label{eq:WZccchiraldiffeo2}
\begin{align}
\partial^\rho_{x_j}\mathcal{A}^{\text{chiral},a_k}_{ggX,(\mu\nu),(\rho\sigma)}(x_i,x_j;x_k)&=0\,,\\
\partial^\mu_{x_j}\mathcal{A}^{\text{chiral},a_ia_k}_{XgY,\lambda,(\mu\nu)}(x_i,x_j;x_k)&=0\,.
\end{align}
\end{subequations}
This implies that the ansatz $\mathcal{A}_{ggX}$ and $\mathcal{A}_{XgY}$ must be diffeomorphism-invariant.
Indeed, when written in momentum space and on shell, these conditions are
\begin{subequations}\label{eq:WZccchiraldiffeo3}
\begin{align}
\varepsilon^{\mu\nu}_i p_j^\rho \varepsilon^\sigma_j\mathcal{A}^{\text{chiral},a_k}_{ggX,(\mu\nu),(\rho\sigma)}(p_i,p_j;-p_i-p_j)&=0\,,\\
\varepsilon^\lambda_i p^\mu_j \varepsilon^\nu_j\mathcal{A}^{\text{chiral},a_ia_k}_{XgY,\lambda,(\mu\nu)}(p_i,p_j;-p_i-p_j)&=0\,.
\end{align}
\end{subequations}
These are simply the three-point anomaly amplitude bootstraps \eqns{eq:AchiralhhX}{eq:AchiralXhX} respectively, where some polarizations were replaced by their associated momentum. This is equivalent to imposing that the form factors are invariant under the shift $\varepsilon_i\to\varepsilon_i+\theta_i p_i$ of the graviton polarization, that is to say imposing~\ref{GaugeConstraints} on the graviton leg. Due to the Bose symmetry of both graviton legs in $\mathcal{A}_{ggX}$, this enforces that it must be covariant. Using~\eqref{eq:AchiralAnsatzXgX}, one can verify that imposing~\ref{GaugeConstraints} only on the graviton leg in $\mathcal{A}_{XgY}$ is sufficient to recover the same constraints as for the covariant anomaly.

As a result, upon assuming that the diffeomorphism symmetry is nonanomalous, the WZcc impose the same constraints as~\ref{GaugeConstraints}. The $\mathcal{C}$ and $\mathcal{P}$ analysis then leads to the same results as \eqns{eq:AchiralXgXBS1}{eq:AhhAresult} for the consistent anomalies.

The \ref{NonAnomalous} assumption also allows us to fix the relative factor between the sectors of the consistent chiral anomaly. As emphasized by \eqn{eq:AconAcov}, the bootstrap shows that the consistent and covariant anomalies are proportional at three points, up to trivial anomalies. The consistent anomalies are thus given by \eqn{eq:AchiralVAbasis}, in which the vector and axial currents are both anomalous, since
\begin{equation}
\label{eq:AchiralVAconsistentsection}
    \mathcal{A}_{VAV}=\mathcal{A}_{AAA}=\mathcal{A}_{VVA}=-2C_{\text{cons}} d^{abc}_r\LC(p_1,p_2,\varepsilon_1,\varepsilon_2)
\end{equation}
for a Dirac fermion in the representation $r$ of the $V$ and $A$ fields, and the other sectors are vanishing. We remind the reader that in our notation $\mathcal{A}_{XYZ}$ the current leg is $Z$. If we are interested in bootstrapping the anomaly of the axial symmetry, for example, then assumption~\ref{NonAnomalous} requires that the vector symmetry be preserved. This implies that a trivial anomaly must be introduced by a local counterterm, which is allowed by the WZcc, so that the vector symmetry is restored. At three points, the relevant counterterm is
\begin{equation}
    \Gamma_{\text{ct}}=\frac{\lambda}{2}d^{abc}_r\int\dd\,\LC^{\mu\nu\rho\sigma}A^a_\mu V^b_\nu\partial_\rho V^c_\sigma\,.
\end{equation}
Its $V$ and $A$ gauge variations shift the following chiral anomaly sectors by
\begin{equation}
    \delta\mathcal{A}_{VVA}=-2\delta\mathcal{A}_{VAV}=\lambda d^{abc}_{r}\LC(p_1,p_2,\varepsilon_1,\varepsilon_2) \,,
\end{equation}
while the other sectors are invariant. Using \eqn{eq:AchiralVAconsistentsection}, taking $\lambda=-4C_{\text{cons}}$ ensures that $\mathcal{A}_{VAV}=0$, and since $\mathcal{A}_{AAV}=\mathcal{A}_{VVV}=0$, the vector symmetry is preserved. The axial anomaly changes such that
\begin{equation}
    \mathcal{A}_{VVA}=(-2C_{\text{cons}}+\lambda)d^{abc}_r\LC(p_1,p_2,\varepsilon_1,\varepsilon_2)=-6C_{\text{cons}}d^{abc}_r\LC(p_1,p_2,\varepsilon_1,\varepsilon_2)\,.
\end{equation}
Using \eqn{eq:AchiralVAconsistentsection} again, we recover the usual 1/3 relative factor between the two sectors of the axial consistent anomaly three-point functions when the vector symmetry is preserved~\cite{Bardeen:1984pm}
\begin{equation}
    \frac{\mathcal{A}^{\text{cons}}_{AAA}}{\mathcal{A}^{\text{cons}}_{VVA}}=\frac{1}{3}\,.
\end{equation}
In summary, the WZcc are much less constraining than the covariance constraint~\ref{GaugeConstraints}, because they simply enforce constraints between different anomalous sectors, and allow all trivial anomalies to survive. On the other hand, \ref{GaugeConstraints} is a sector-by-sector constraint for each covariant anomaly. The criterion~\ref{NonAnomalous} allows us to fix a choice of trivial anomalies such that the consistent anomalies are almost as constrained as their covariant counterparts.

\section{Summary and discussion}
\label{sec:Outro}

In this paper, we bootstrapped the quantum anomalies of four-dimensional field theories from their three-point on-shell form factors. It simply relies on two kinematic variables: the momenta $p_i$ and polarization vectors of the external legs $\varepsilon_i$.
The anomalies were defined as the variation of the effective action $\Gamma$ under a symmetry of the classical action. At no point the details of $\Gamma$ or its regularization enter the procedure.
The input was limited to the assumptions~\ref{ClassicalSymmetry}, \ref{EffectiveAction}, \ref{CPT}, \ref{CParity}, \ref{OneLoop} and~\ref{Covariant} of \sec{sec:variation}.
For the consistent form, the \ref{Covariant} assumption is traded for the Wess-Zumino consistency conditions and assumption~\ref{NonAnomalous} of \sec{sec:consistent_anomaly}.
The least trivial of these assumptions are the following. \ref{OneLoop} states that we only bootstrapped the anomalies at one loop and allows us to use one-loop additivity. The chiral, Lorentz and diffeomorphism anomalies are one-loop exact~\cite{Adler:1969er}, and therefore the bootstrap is complete, although the proof from the amplitude point of view is out of the scope of this paper and left for future work. The \ref{CParity} assumption states that $\mathcal{C}$- and $\mathcal{P}$-symmetry are not broken by quantum effects: we did not assume them to be classically realized, but only that if they are, then the quantum theory preserves them.

The procedure is algorithmic and applies in the same way to all anomaly amplitudes in each sector.
We begin with the most general polynomial ansatz in $p_i$ and $\varepsilon_i$ and reduce it by the residual gauge symmetry of the amplitude, \ie under $\varepsilon_i\to\varepsilon_i+\theta_i p_i$. 
The use of the Bose symmetry of the amplitude, along with $\mathcal{C}$ and $\mathcal{P}$ consistency between the three-point function definition and our ansatz, is crucial for constraining which sectors and which particle content may be anomalous, and also allows us to determine $\mathcal{P}$ behavior of the anomaly.
This is where amplitude bootstrap shines compared to a simple field-theory bootstrap.
Finally, $\mathcal{CPT}$-invariance is used to fix the phase of the remaining numerical constants.
What is left undetermined is a small set of real dimensionless numerical prefactors, which are assumed to be nonzero.

Three main elements are new with respect to the spinor-helicity bootstrap of our paper~\cite{Kakkad:2026ynv}.
The first one is the way in which covariance enters.
In spinor variables, the assumption~\ref{Covariant} requires the form factor to be a polynomial in the helicity spinors.
Here it requires invariance under the shifts $\varepsilon_i\to\varepsilon_i+\theta_i\,p_i$ of the polarizations.
On the strict on-shell three-point kinematics, this requirement is very weak, since most structures are trivially invariant.
However, contrary to the spinor-helicity formulation of \cite{Kakkad:2026ynv}, the formulation in terms of polarizations and momenta lets us keep the current leg off shell, $p_3^2\neq0$, to obtain nontrivial constraints.
It is put on shell only afterwards.
These constraints are equivalent to the polynomiality constraint in the spinor-helicity formalism, and the two bootstraps agree sector by sector.
This procedure also removes every structure whose coefficient has positive mass dimension, which we formulated as the rule~\ref{LowerDim}.
\App{app:1pt2pt=0} shows that tadpoles and bubbles only contribute through structures of this kind, hence anomalies become visible on shell starting at three points in four dimensions.

The second novelty compared to \cite{Kakkad:2026ynv} is that the bootstrapped amplitude has a direct meaning in field theory.
The structures that survive the gauge constraints are products of the linearized field strengths $f_i^{\mu\nu}$ and of their duals, as in \eqn{eq:dictionary}.
The parity-even and parity-odd structures are different tensors from the start, whereas in the spinor-helicity variables they are proportional to each other for a given helicity configuration.
The uplift of each form factor to an off-shell covariant local functional is thus immediate.
It is given in eqs.~\eqref{eq:uplift},~\eqref{eq:upliftgrav},~\eqref{eq:Weyluplift},~\eqref{eq:diffeouplift} and~\eqref{eq:Lorentzuplift} for the chiral, axial-gravitational, Weyl, diffeomorphism and Lorentz anomaly, respectively.

The third novelty is that, unlike the spinor-helicity formalism, the bootstrap with polarizations and momenta is not automatically gauge-covariant. This therefore allows us to bootstrap the consistent form of the anomalies in \sec{sec:consistent_anomaly}.

Let us summarize the main results of the paper for each anomaly.
For the chiral anomaly, Bose symmetry and the kinematic structure constrain the anomaly to be proportional to the symmetric color factor $d^{abc}_r$, such that real and pseudoreal representations give no contribution, hence excluding a gauge field running in the loop.
Charge conjugation consistency then sets the form factor involving only vector fields on external legs to zero. This implies that whatever runs in the loop must couple to external axial-vector gauge fields, which excludes scalars.
What remains are massless Weyl fermions whose two chiralities are gauged independently, or Dirac fermions coupling to an axial field.
For Weyl fermions, $\mathcal{C}$ and $\mathcal{P}$ are broken classically and give no direct constraint. We circumvented this using one-loop additivity, and the universality of the coefficients, which can therefore be constrained in the specific case where both fermion chiralities are identically gauged, hence restoring classical $\mathcal{C}$- and $\mathcal{P}$-invariance.
The result is the Levi-Civita structure of \eqn{eq:chiralresult} with opposite signs for the two chiralities.
The gauge-anomaly cancellation condition~\eqref{eq:cancellation} follows from it.
The anomaly of Adler, Bell and Jackiw~\eqref{eq:ABJresult} and the axial gravitational anomaly~\eqref{eq:AhhAresult} follow from the same steps.
The sector with one gauge boson and one graviton is shown to vanish identically.

For the Weyl anomaly, no constraints are found on which type of particle running in the loop may contribute. Therefore all types of fields contribute, gauge bosons and ghosts included.
The kinematic analysis is the same as that of the chiral anomaly. However the color prefactor is different, and the discrete symmetry consistency constraints now remove the Levi-Civita structures.
The form factors~\eqref{eq:Weylresult} uplift to $F_{\mu\nu}F^{\mu\nu}$ and to the square of the Riemann tensor whereas the cross-sector is identically zero.
Remarkably, the Pontryagin densities $F_{\mu\nu}\widetilde F^{\mu\nu}$ and $R_{\mu\nu\rho\sigma}\widetilde R^{\mu\nu\rho\sigma}$ are shown to be absent for any field content, Weyl fermions included. The presence of a Pontryagin density has been subject to debate over the past decade, especially when Weyl fermions are involved~\cite{Bonora:2014qla,Bonora:2015nqa,Bastianelli:2016nuf,Bonora:2017gzz,Bonora:2018obr,Bastianelli:2019zrq,Frob:2019dgf,Abdallah:2021eii,Bonora:2022izj,Abdallah:2023cdw,Larue:2023qxw,Larue:2023tmu,Alvarez:2025mql,Anero:2026pub}. Although a model-independent proof based on dimensional regularization can be found in \cite{Larue:2023qxw}, our result is both model- and regularization-independent. A computation that finds a Pontryagin density in the trace anomaly must therefore violate one of our assumptions.

As for the diffeomorphism and Lorentz anomalies, the bootstrap shows the absence of pure-gauge and pure-gravity anomalies, in agreement with the absence of gravitational anomalies in four dimensions~\cite{Alvarez-Gaume:1983ihn}. For the case of the diffeomorphism anomaly, this conclusion is reached thanks to the transversality of the diffeomorphism parameter $\xi^\mu$ inherited from the onshellness of the metric~\eqref{eq:residual}.
The only anomalous sector is the cross-sector that survives for an abelian gauge group and agrees with the existing literature~\cite{Leutwyler:1984nd,Leutwyler:1985ar,Nieh:1984vx,Caneschi:1985an,Yajima:1986bi,Larue:2023qxw}.
Again, we showed that it is only nonvanishing for chiral fermions and involves the Levi-Civita tensor.
Its cancellation condition~\eqref{eq:diffeocancel} coincides with that of the axial gravitational anomaly.
In the Lorentz-anomaly sector, the bootstrap also allows for a higher-dimensional operator with a dimensionful coefficient of negative mass dimension. We showed that it is the variation of a local polynomial counterterm and is thus a so-called trivial anomaly.

Finally, we showed in \sec{sec:consistent_anomaly} how the consistent form of an anomaly can be bootstrapped.
The gauge constraints~\ref{GaugeConstraints} are replaced by the WZcc.
At three points, they express the commutativity of the functional derivatives of the effective action and exchange the current leg with a non-current one, which requires to extend our ansatz to include off-shell non-current legs.
The conditions are weaker than the gauge constraints, since every trivial anomaly solves the WZcc by definition.
We removed this freedom with a new assumption~\ref{NonAnomalous}, which demands that the symmetries other than the one under study remain nonanomalous.
We explicitly bootstrap the consistent chiral anomaly. We thus reproduce the relative factor of $1/3$ between the $AAA$ and $VVA$ sectors of the axial anomaly, as well as the mixed-axial gravitational anomaly and the vanishing of the cross-sector.

Our on-shell bootstrap thus successfully predicts which symmetries may or may not be anomalous, and under which particle content. It also predicts the structure of the anomaly and, importantly, its parity behavior. Several limitations should however be kept in mind.
Firstly, the bootstrap is unable to fix numerical prefactors. In principle, these should be nonzero so that the bootstrapped anomalies are nonvanishing, but this cannot be proved within our approach. It can only fix relative coefficients between different sectors.
Second, the three-point form factor is blind to operators that vanish on shell.
As detailed in \sec{sec:setup}, when the fields are dynamical, anomalies that vanish on shell are trivial and hence unphysical.
For the Weyl anomaly, if gravity is treated as a nondynamical background, the Euler/Gauss-Bonnet density cannot be differentiated from the Weyl tensor squared, and we only bootstrap their combined coefficient.
Similarly, the nonabelian completion of the uplifted functionals is dictated by covariance and not by the bootstrap itself.

These limitations suggest several extensions.
The variables used here do not require the background legs to be on shell.
Relaxing this condition, or adding more legs, would probe the operators that are invisible in our three-point form factors. Higher-point form factors would also enable the bootstrap of the operators which vanish on shell at three points. It would be interesting to apply the consistent bootstrap procedure of \sec{sec:consistent_anomaly} to the Weyl, diffeomorphism and Lorentz anomalies. Another open question is how the Wess-Zumino consistency conditions~\eqref{eq:WZcc} act beyond three points, where the nonabelian terms of the consistent anomaly first appear.
Besides bootstrapping consistent anomalies, another upshot of this method compared to the helicity-spinor formulation of~\cite{Kakkad:2026ynv} is that it naturally extends to arbitrary dimensions.
In $d=2n$ dimensions the chiral anomaly first appears in a form factor with $n+1$ legs.
Six dimensions is the natural next case, since purely gravitational anomalies occur~\cite{Alvarez-Gaume:1983ihn}. Note that they also occur in $d=2$ but that case is too trivial.
A further application concerns the self-dual sector of Yang-Mills theory, whose one-loop amplitudes have been attributed to an anomaly~\cite{Bardeen:1995gk}.
The covariant three-point form factors obtained here are the natural objects to compare with in that context.
We leave these questions for future work.

\section*{Acknowledgements}
We thank Sixun Du, Alexey Koshelev and Panagiotis Marinellis for helpful conversations.
HK is supported by the National Natural Science Foundation of China via NSFC grant No. 12447147.
HK, RL, and AO are supported by the Science and Technology Commission of the Shanghai
Municipality via STCSM grant No. 24ZR1450600.


\appendix
\section{Gauge-group conventions and color factors}
\label{app:color}
\addtocontents{toc}{\protect\setcounter{tocdepth}{1}}

This appendix collects our conventions for the gauge group, its representations, and the group-theoretic factors that enter the three-point bootstrap. The conventions are chosen so that the abelian and the nonabelian cases are covered by the same formulae.

\subsection{Generators and normalization}

Let $G$ be a compact Lie group with Lie algebra of dimension $\dim G$.
In a unitary representation $r$ of dimension $\dim r$ the generators $t^a_r$, with $a = 1,\dots,\dim G$, are hermitian $\dim r \times \dim r$ matrices satisfying
\begin{equation}\label{eq:algebra}
[t^a_r, t^b_r] = i f^{abc}\, t^c_r .
\end{equation}
We normalize them by the trace condition
\begin{equation}\label{eq:Cr}
\tr\big(t^a_r\, t^b_r\big) = C_r\, \delta^{ab} .
\end{equation}
The number $C_r$ is the index of the representation.
It is positive for every nontrivial representation and it depends on $r$.
Fixing $C_r$ for one reference representation fixes the scale of the generators in every other representation, because the structure constants $f^{abc}$ do not depend on $r$.
For ${\rm SU}(N)$, we take the fundamental representation $F$ as the reference and set $C_F = 1/2$.
The adjoint representation $A$ then has $(t^a_A)_{bc} = -i f^{abc}$ and $C_A = N$.
The same statement reads
\begin{equation}\label{eq:ff}
f^{acd} f^{bcd} = C_A\, \delta^{ab} .
\end{equation}
The quadratic Casimir $C_2(r)$ is defined by $t^a_r t^a_r = C_2(r)\, \mathds{1}_r$.
The trace of this relation gives
\begin{equation}\label{eq:casimir}
C_2(r)\, \dim r = C_r\, \dim G ,
\end{equation}
so that for ${\rm SU}(N)$ one has $C_2(F) = (N^2-1)/(2N)$ and $C_2(A) = N$.

Given the normalization, the structure constants may be extracted from any representation,
\begin{equation}\label{eq:f}
f^{abc} = -\frac{i}{C_r}\, \tr\big([t^a_r, t^b_r]\, t^c_r\big) .
\end{equation}
Hermiticity of the generators makes the trace on the right purely imaginary, so $f^{abc}$ is real.
Cyclicity of the trace makes it totally antisymmetric.
The Jacobi identity reads $f^{abe} f^{ecd} + f^{bce} f^{ead} + f^{cae} f^{ebd} = 0$.

\subsection{Symmetric invariants}

The product of two generators splits into a commutator and an anticommutator,
\begin{equation}\label{eq:split}
t^a_r\, t^b_r = \tfrac12\{t^a_r, t^b_r\} + \tfrac{i}{2} f^{abc}\, t^c_r .
\end{equation}
The commutator is fixed by the algebra.
The anticommutator is not.
It depends on the representation, and it is the carrier of the anomaly.
We project it onto the identity and onto the generators,
\begin{equation}\label{eq:anticomm}
\{t^a_r, t^b_r\} = \frac{d^{abc}_r}{C_r}\, t^c_r + \tilde C_r\, \delta^{ab}\, \mathds{1}_r + \dots .
\end{equation}
The dots stand for hermitian matrices that are trace orthogonal to $\mathds{1}_r$ and to all $t^c_r$.
For the fundamental of ${\rm SU}(N)$ the identity and the generators span all hermitian matrices, so the dots are absent and \eqn{eq:anticomm} is exact.
For a generic representation the dots are present.
They drop out of every trace with at most one further generator, so they never enter a three-point color factor.
We ignore them throughout.

Multiplying \eqn{eq:anticomm} by $t^c_r$ and taking the trace gives, for traceless generators,
\begin{equation}\label{eq:d}
d^{abc}_r := \tr\big(\{t^a_r, t^b_r\}\, t^c_r\big) \in \mathbb{R} .
\end{equation}
This tensor is real by the same argument as for $f^{abc}$, and it is totally symmetric by cyclicity of the trace.
Taking instead the plain trace of \eqn{eq:anticomm} gives
\begin{equation}\label{eq:Ctilde}
\tilde C_r = \frac{2\, C_r}{\dim r} \qquad \text{whenever} \quad \tr\, t^a_r = 0 .
\end{equation}
For the fundamental of ${\rm SU}(N)$ this is the familiar $\tilde C_F = 1/N$.
Note that our $d^{abc}_F$ is half of the textbook tensor $2\,\tr(\{t^a_F,t^b_F\}\,t^c_F)$.
This is why the anticommutator in \eqn{eq:anticomm} carries the factor $1/C_r = 2$ in the fundamental.

The three-point color factor of a matter loop in representation $r$ follows from \eqns{eq:split}{eq:d},
\begin{equation}\label{eq:trace3}
\tr\big(t^a_r\, t^b_r\, t^c_r\big) = \tfrac12\big( d^{abc}_r + i\, C_r\, f^{abc}\big) .
\end{equation}
The opposite orientation of the loop gives the complex conjugate.
The two orientations add up to $d^{abc}_r$ and differ by $i C_r f^{abc}$.
Hence $d^{abc}_r$ is the only color structure that can multiply a kinematic structure symmetric under the exchange of legs 1 and 2, such as $f_1 \cdot f_2$ or $f_1 \cdot \tilde f_2$.
The antisymmetric tensor $f^{abc}$ can only multiply a kinematic structure that is odd under the same exchange.
This is the statement used in \sec{sec:chiral} to show that the on-shell gauge anomaly is proportional to $d^{abc}_r$ alone.

\subsection{Real, pseudoreal and complex representations}

The conjugate representation $\bar r$ has generators $t^a_{\bar r} = -(t^a_r)^{\top}$.
Therefore
\begin{equation}\label{eq:conj}
C_{\bar r} = C_r , \qquad d^{abc}_{\bar r} = - d^{abc}_r , \qquad \tilde C_{\bar r} = \tilde C_r ,
\end{equation}
while $f^{abc}$ is unchanged, as it must be.
A representation is real or pseudoreal if it is unitarily equivalent to its conjugate, that is $S\, t^a_r\, S^{-1} = -(t^a_r)^\top$ for some unitary matrix $S$.
Then \eqn{eq:conj} forces $d^{abc}_r = 0$.
The adjoint is real for any $G$.
One can also see this directly, since the adjoint generators are antisymmetric matrices, and the trace of a product of three antisymmetric matrices changes sign under reversal of the order.
So gauge bosons never contribute to the three-point anomaly, and neither does matter in a real or pseudoreal representation, such as gauginos or ${\rm SU}(2)$ doublets.
Only complex representations contribute.

There is a further group theoretic restriction.
A nonzero $d^{abc}_r$ requires the algebra to admit a totally symmetric invariant tensor of rank three.
Among the simple Lie algebras only ${\rm SU}(N)$ with $N \geq 3$ admits one \cite{Georgi:1972bb,Banks:1976yg}.
The algebras ${\rm SU}(2)$, ${\rm SO}(N)$ with $N \neq 6$, ${\rm Sp}(2N)$ and all exceptional algebras have $d^{abc}_r = 0$ in every representation, even when the representation is complex, as happens for the spinors of ${\rm SO}(4k+2)$ and for $E_6$.
Such groups are automatically free of the pure gauge anomaly.
The abelian case is discussed separately below.

\subsection{Anomaly coefficient}

For ${\rm SU}(N)$ with $N \geq 3$ the totally symmetric invariant tensor is unique up to normalization.
So the symmetric invariant of any representation is a multiple of the fundamental one,
\begin{equation}\label{eq:Ar}
d^{abc}_r = A(r)\, d^{abc}_F .
\end{equation}
The number $A(r)$ is the anomaly coefficient.
It obeys the rules
\begin{align}
A(F) &= 1 , \qquad A(\bar r) = -A(r) , \qquad A(A) = 0 , \nonumber\\
A(r_1 \oplus r_2) &= A(r_1) + A(r_2) , \label{eq:Arules}\\
A(r_1 \otimes r_2) &= \dim r_2\, A(r_1) + \dim r_1\, A(r_2) . \nonumber
\end{align}
For the representations that appear most often one finds
\begin{equation}\label{eq:Atable}
\begin{array}{lccc}
r & \dim r & C_r & A(r) \\[2pt]
\hline\\[-8pt]
\text{fundamental} & N & \tfrac12 & 1 \\[3pt]
\text{symmetric} & \tfrac{N(N+1)}{2} & \tfrac{N+2}{2} & N+4 \\[3pt]
\text{antisymmetric} & \tfrac{N(N-1)}{2} & \tfrac{N-2}{2} & N-4 \\[3pt]
\text{adjoint} & N^2-1 & N & 0
\end{array}
\end{equation}
With \eqn{eq:Ar} the common factor $d^{abc}_F$ drops out of the gauge anomaly cancellation condition, which becomes a sum of anomaly coefficients weighted by the cubes of the couplings,
\begin{equation}\label{eq:cancelA}
\sum_{\chi\,\in\,\text{left}} g_\chi^3\, A(r_\chi) \;-\; \sum_{\eta\,\in\,\text{right}} g_{\eta}^3\, A(r_{\eta}) = 0 .
\end{equation}
A right-handed Weyl fermion in $r$ is equivalent to a left-handed one in $\bar r$, and $A(\bar r) = -A(r)$.
So \eqn{eq:cancelA} may be written as a single sum over left-handed fields, as is common in the model-building literature.

\subsection{Abelian factors}

For a $U(1)$ factor the algebra has a single generator, there is no structure constant, and a representation is a charge $Q$.
We put $t^1 = 1$ and absorb the charge into the coupling of each field, $g_\varphi = g\, Q_\varphi$.
Then
\begin{equation}\label{eq:U1}
C = 1 , \qquad d^{111} = \tr\big(\{1,1\}\,1\big) = 2 , \qquad \tilde C = 0 .
\end{equation}
The last value follows from \eqn{eq:anticomm}, since $\{1,1\} = 2 = d^{111}\, t^1/C + \tilde C$.
The trace formula \eqref{eq:Ctilde} does not apply here because $t^1$ has a trace.
This is the only place where the abelian case differs from the nonabelian one.
With this convention all formulae of the main text hold uniformly.
For instance, the coefficient $g^3 d^{abc}_r$ of the gauge anomaly becomes $2 g^3 Q^3$ for a field of charge $Q$, and the cancellation condition \eqref{eq:cancelA} becomes $\sum_{\text{left}} Q^3 - \sum_{\text{right}} Q^3 = 0$.

Products of the form $G \times U(1)$ with $G$ semisimple lead to mixed color factors.
A field in the representation $(r, Q)$ has generators $t^a_r$ and $Q\, \mathds{1}_r$.
The three-point traces with one, two and three abelian legs are
\begin{equation}\label{eq:mixed}
\tr\big(t^a_r\, t^b_r\, Q\big) = Q\, C_r\, \delta^{ab} , \qquad
\tr\big(t^a_r\, Q^2\big) = 0 , \qquad
\tr\big(Q^3\big) = Q^3 \dim r .
\end{equation}
The middle one vanishes because the generators of $G$ are traceless.
The gravitational sector involves a single gauge leg and gives $\tr\, Q = Q \dim r$ for the same reason.
When several nonabelian factors are present, each trace also carries the dimensions of the representations under the remaining factors, since one sums over all components of the multiplet that runs in the loop.
So the full list of cancellation conditions for a chiral gauge theory with gauge group $G \times U(1)$ reads, in terms of left-handed Weyl fermions only,
\begin{equation}\label{eq:allcancel}
\sum A(r) = 0 , \qquad \sum C_r\, Q = 0 , \qquad \sum \dim r\; Q^3 = 0 , \qquad \sum \dim r\; Q = 0 ,
\end{equation}
where each sum runs over the left-handed fields and each condition may be multiplied by the appropriate couplings.
For the Standard Model with one generation the fields are $(\bm 3, \bm 2)_{1/6}$, $(\bar{\bm 3}, \bm 1)_{-2/3}$, $(\bar{\bm 3}, \bm 1)_{1/3}$, $(\bm 1, \bm 2)_{-1/2}$ and $(\bm 1, \bm 1)_{1}$ under $SU(3)\times {\rm SU}(2)\times U(1)$.
All four conditions are satisfied, and so is the ${\rm SU}(2)$ analogue of the second one.
The cubic condition and the ${\rm SU}(2)$ mixed condition hold only once quarks and leptons are combined, which is the familiar link between the two sectors.

\addtocontents{toc}{\protect\setcounter{tocdepth}{2}}

\section{Tadpoles and bubbles}
\label{app:1pt2pt=0}
\addtocontents{toc}{\protect\setcounter{tocdepth}{1}}

In \sec{sec:variation} we used that the anomaly receives no on-shell contribution from lower-point functions of fewer than three legs, and that the terms hidden in the ellipses of \eqn{eq:delta2Ward} vanish once legs~1 and~2 are on shell.
In this appendix, we derive both.
Together, these show that three is the lowest multiplicity at which an anomaly can be probed on shell in four dimensions.
They also show that the form factors bootstrapped in the main text are the complete answer at that order.

We use the notation of \sec{sec:variation} throughout.
The current leg is counted among the legs, so the term of order $n$ in the background fields has $n+1$ legs.
All vertex functions are evaluated at $\phi=0$, which means vanishing gauge fields and a flat metric.
In momentum space all momenta are incoming and the delta function of momentum conservation is stripped, as in step~(i) of \sec{sec:variation}.

\subsection{Anomaly expansion in background fields}

The anomaly functional of \eqn{eq:anomaly-def} is
\begin{equation}
\label{eqapp:Adef}
\mathcal{A}_K(x_3)=\frac{\delta}{\delta\xi^K(x_3)}\int\!\dd\;\frac{\delta\Gamma}{\delta\phi_L(x)}\,\delta^G_\xi\phi_L(x) .
\end{equation}
It depends on the background fields through the one-point function $\delta\Gamma/\delta\phi_L$ and through the transformation $\delta^G_\xi\phi_L$.
We expand it around $\phi=0$ with the Leibniz rule.
The term without any background field is
\begin{equation}
\label{eqapp:order0}
\mathcal{A}_K(x_3)\Big|_{\phi=0}\!
=\frac{\delta}{\delta\xi^K(x_3)}\int\!\dd\;\frac{\delta\Gamma}{\delta\phi_L(x)}\,\delta^G_\xi\phi_L(x)\,\bigg|_{\phi=0} .
\end{equation}
The first-order term is
\begin{equation}
\label{eqapp:order1}
\frac{\delta\mathcal{A}_K(x_3)}{\delta\phi_I(x_1)}\bigg|_{\phi=0}\!
=\frac{\delta}{\delta\xi^K(x_3)}\int\!\dd \bigg(\frac{\delta^2\Gamma}{\delta\phi_I(x_1)\,\delta\phi_L(x)}\,\delta^G_\xi\phi_L(x)
+\frac{\delta\Gamma}{\delta\phi_L(x)}\,\frac{\delta\,\delta^G_\xi\phi_L(x)}{\delta\phi_I(x_1)}\bigg)\bigg|_{\phi=0} ,
\end{equation}
and the second-order term is
\begin{align}
\label{eqapp:order2}
\frac{\delta^2\mathcal{A}_K(x_3)}{\delta\phi_I(x_1)\,\delta\phi_J(x_2)}\bigg|_{\phi=0}\!
&=\frac{\delta}{\delta\xi^K(x_3)}\int\!\dd\,\bigg(
\frac{\delta^3\Gamma}{\delta\phi_I(x_1)\,\delta\phi_J(x_2)\,\delta\phi_L(x)}\,\delta^G_\xi\phi_L(x)\nn\\
&\qquad+\frac{\delta^2\Gamma}{\delta\phi_I(x_1)\,\delta\phi_L(x)}\,\frac{\delta\,\delta^G_\xi\phi_L(x)}{\delta\phi_J(x_2)}
+\frac{\delta^2\Gamma}{\delta\phi_J(x_2)\,\delta\phi_L(x)}\,\frac{\delta\,\delta^G_\xi\phi_L(x)}{\delta\phi_I(x_1)}\nn\\
&\qquad+\frac{\delta\Gamma}{\delta\phi_L(x)}\,\frac{\delta^2\,\delta^G_\xi\phi_L(x)}{\delta\phi_I(x_1)\,\delta\phi_J(x_2)}\bigg)\bigg|_{\phi=0} .
\end{align}
These three expressions are exact.
The last one is \eqn{eq:delta2Ward} with its ellipses written out.

Every term is a vertex function of $\Gamma$ multiplied by a piece of the transformation.
As in the main text we call the one point function $\delta\Gamma/\delta\phi$ a tadpole and the two-point function $\delta^2\Gamma/\delta\phi^2$ a bubble.
Since everything is evaluated at $\phi=0$, each vertex function is multiplied by a factor that does not depend on the fields. For the three-point function it is the transformation itself at $\phi=0$, that is its field-independent part. For the bubbles and the tadpole it is the first and the second field derivative of the transformation at $\phi=0$, that is the coefficient of its part that is linear or quadratic in the fields.
For the four symmetries of the main text the field-independent part is
\begin{equation}
\label{eqapp:inhom}
\begin{aligned}
\delta^g_\xi X^a_\mu\Big|_{\phi=0}&=-\partial_\mu\xi^a ,
&\qquad
\delta^W_\xi g_{\mu\nu}\Big|_{\phi=0}&=2\,\xi\,\eta_{\mu\nu} ,\\
\delta^d_\xi g_{\mu\nu}\Big|_{\phi=0}&=\partial_\mu\xi_\nu+\partial_\nu\xi_\mu ,
&\qquad
\delta^L_\xi\tensor{e}{^{\hat\imath}_\mu}\Big|_{\phi=0}&=-\tensor{\xi}{^{\hat\imath}_{\hat\jmath}}\,e_0^{\hat\jmath}\,_\mu ,
\end{aligned}
\end{equation}
where $e_0$ is the flat vierbein.
After the derivative with respect to $\xi$ it becomes the linear operator that acts on the current leg.
This operator is a divergence for the gauge and diffeomorphism anomalies, a trace for the Weyl anomaly and an antisymmetric projection for the Lorentz anomaly.
The first term of \eqn{eqapp:order2} is therefore the three-point vertex function with this operator on the current leg.
It is the object that we bootstrap in the main text.

\subsection{Vanishing of tadpoles and bubbles on shell}
\label{secapp:A0A1}

Two properties of $\Gamma$ at $\phi=0$ are needed.
The first one concerns the tadpoles.
By translation invariance $\delta\Gamma/\delta\phi_L(x)$ at $\phi=0$ does not depend on $x$.
By the global Lorentz invariance of $\Gamma$, which is part of assumption~\ref{CPT}, it must be an invariant tensor.
There is no invariant vector, so the tadpole of a gauge field vanishes, see \eg \cite{Weinberg:1996kr}.
The tadpole of the metric is proportional to $\eta^{\mu\nu}$, and the tadpole of the vierbein is proportional to the flat vierbein.
Their coefficient is the vacuum energy density, that is the cosmological constant induced by the loops.
It is a constant of mass dimension four, which is absent when the theory has no mass scale.
In general, flat space solves the equations of motion that follow from $\Gamma$ only if this constant vanishes.
This is the condition under which gravitons can be defined as massless particles around flat space, and we impose it~\cite{Weinberg:1988cp,Capper:1973pv}.
We thus have
\begin{equation}
\label{eqapp:tadpole}
\frac{\delta\Gamma}{\delta\phi_L(x)}\bigg|_{\phi=0}=0\,.
\end{equation}

The second property concerns the bubbles.
Translation and global Lorentz invariance fix their tensor structure.
For two gauge legs we have 
\begin{equation}
\label{eqapp:XX}
\frac{\delta^2\Gamma}{\delta X^a_\mu(p)\,\delta X^b_\nu(-p)}\bigg|_{\phi=0}
=\delta^{ab}\Big[\Pi_1(p^2)\,\eta^{\mu\nu}+\Pi_2(p^2)\,p^\mu p^\nu\Big]\,.
\end{equation}
There is no parity-odd structure because $\LC^{\mu\nu\rho\sigma}p_\rho p_\sigma=0$.
The color factor $\delta^{ab}$ is the only invariant tensor with two adjoint indices. The index $C_r$ of each species in the loop is absorbed in $\Pi_1$ and $\Pi_2$. 
The functions $\Pi_1$ and $\Pi_2$ further contain the tree level kinetic term and the loop corrections.
They have no pole at $p^2=0$ since vertex functions are one particle irreducible. 
Massless fields in the loop can produce logarithms of $p^2$, see \eg \cite{Peskin:1995ev}.
These are harmless here, because they come multiplied by $p^2$ or by $\varepsilon_1\cdot p$. 
We now put leg~1 on shell and contract it with its polarization.
With $p_1^2=0$ and $\varepsilon_1\cdot p_1=0$ we find 
\begin{equation}
\label{eqapp:XXonshell}
\varepsilon_{1,\mu}\,\frac{\delta^2\Gamma}{\delta X^a_\mu(p_1)\,\delta X^b_\nu(-p_1)}\bigg|_{\phi=0}
=\delta^{ab}\,\Pi_1(0)\,\varepsilon_1^\nu\,.
\end{equation}
The constant $\Pi_1(0)$ is a mass term for the gauge boson.
It has mass dimension two and corresponds to an operator $\Lambda^2 X^a_\mu X^{a\mu}$ in $\Gamma$.
It vanishes for a massless gauge boson~\cite{Peskin:1995ev}.

For two graviton legs there are five Lorentz structures.
Only $\eta^{\mu\rho}\eta^{\nu\sigma}+\eta^{\mu\sigma}\eta^{\nu\rho}$ survives the contraction with a polarization $\varepsilon_{1,\mu\nu}=\varepsilon_{1,\mu}\varepsilon_{1,\nu}$, which is transverse and traceless.
We call $\Pi_g(p^2)$ its coefficient and find
\begin{equation}
\label{eqapp:ggonshell}
\varepsilon_{1,\mu\nu}\,\frac{\delta^2\Gamma}{\delta g_{\mu\nu}(p_1)\,\delta g_{\rho\sigma}(-p_1)}\bigg|_{\phi=0}
=2\,\Pi_g(0)\,\varepsilon_1^\rho\,\varepsilon_1^\sigma\,.
\end{equation}
The constant $\Pi_g(0)$ is a mass term for the graviton.
It has mass dimension four like the vacuum energy, and it vanishes for a massless graviton on flat space, where the two-point function obeys the gravitational Ward identity~\cite{Capper:1973pv}.

Finally a gauge leg can mix with a graviton leg.
Lorentz invariance allows three structures,
\begin{equation}
\label{eqapp:Xg}
\frac{\delta^2\Gamma}{\delta X^a_\mu(p)\,\delta g_{\rho\sigma}(-p)}\bigg|_{\phi=0}
=\tr(t^a_r)\Big[\Pi_3(p^2)\,p^\mu\eta^{\rho\sigma}+\Pi_4(p^2)\,\big(\eta^{\mu\rho}p^\sigma+\eta^{\mu\sigma}p^\rho\big)+\Pi_5(p^2)\,p^\mu p^\rho p^\sigma\Big]\,.
\end{equation}
The color factor is the trace of a single generator, so this bubble vanishes for a nonabelian group.
For an abelian group the outcome depends on which leg is on shell.
If the graviton leg is contracted with its polarization, every term contains $\varepsilon\cdot p$ or $\varepsilon\cdot\varepsilon$ and the result is zero.
If the gauge leg is contracted with its polarization, we are left with $\tr(t^a_r)\,\Pi_4(0)\,(\varepsilon_1^\rho p_1^\sigma+\varepsilon_1^\sigma p_1^\rho)$.
The constant $\Pi_4(0)$ has mass dimension two.
It is a kinetic mixing between the abelian gauge boson and the graviton.
It vanishes when the two are independent massless particles.
The bubbles with a vierbein leg, which enter the Lorentz anomaly, behave in the same way.

The constants $\Pi_1(0)$, $\Pi_g(0)$ and $\Pi_4(0)$ are the only quantities that can survive on shell.
All of them have positive mass dimension.
They are lower dimensional operators in the sense of rule~\ref{LowerDim}, and they are absent when the theory has no mass scale.
In general they are set to zero by the conditions that define the external legs.
The gauge bosons and the gravitons are massless.
They do not mix and they propagate on flat space.
We summarize these conditions as
\begin{align}
\label{eqapp:bubble}
&\varepsilon_{1,I}\,\frac{\delta^2\Gamma}{\delta\phi_I(p_1)\,\delta\phi_L(-p_1)}\bigg|_{\phi=0}=0
\qquad\text{for}\qquad p_1^2=0\,,
\end{align}
where $\varepsilon_{1,I}$ stands for the polarization vector or tensor of the on-shell leg, and $\phi_L$ is any of the background fields.
In other words the bubble is the inverse of the full propagator, and it annihilates the wave function of a particle on its mass shell.
This is the precise meaning of the statement that bubbles vanish on shell.

From \eqns{eqapp:tadpole}{eqapp:bubble}, it is straightforward that \eqns{eqapp:order0}{eqapp:order1} vanish on shell, and that only the three-point function from \eqn{eqapp:order2} will contribute on shell. Indeed, each occurrence of the two-point function $\frac{\delta^2\Gamma}{\delta \phi_I\delta \phi_J}$ always has one leg with a free index at $x_1$ or $x_2$, which will therefore be contracted with its polarization and have on-shell momentum, since we always enforce $p_1^2=p_2^2=0$, whereas only $p_3^2\neq0$ at first.

\subsection{Gauge constraints from covariance}
\label{sec:gauge-constraints}

Let us derive the gauge constraints~\ref{GaugeConstraints} from assumption~\ref{Covariant}. 

Let us expand the anomaly by order in fields
\begin{equation}
    \mathcal{A}=\mathcal{A}^{(0)}+\mathcal{A}^{(1)}+\mathcal{A}^{(2)}+\dots\,,
\end{equation}
where formally
\begin{equation}
\mathcal{A}^{(n)}=\frac{1}{n!}\frac{\delta^n\mathcal{A}}{\delta \phi^n}\bigg|_{\phi=0}\cdot \phi^n\,,
\end{equation}
with implicit indices on $\phi$ that include the nature of the field.

We now consider a gauge transformation or a diffeomorphism $\delta_\theta$ of the non-current legs.
It has the same form as the transformations $\delta^G_\xi$ of the main text, but it plays a different role.
The parameter $\xi$ belongs to the symmetry whose anomaly we study and it sits on the current leg, whereas $\theta$ acts on the non-current legs~1 and~2, and tests the covariance of the anomaly itself.
Only gauge transformations and diffeomorphisms are needed, because they are the redundancies of the external gauge bosons and gravitons.
Local Lorentz transformations do not act on the metric.

The transformation can be expanded in powers of the fields as $\delta_\theta=\delta^{(0)}_\theta+\delta^{(1)}_\theta+\dots$ where $\delta^{(k)}_\theta$ is of order $k$ in the fields. In particular,
\begin{equation}\label{eqapp:delta0}
\delta^{(0)}_\theta X^a_\mu=-\partial_\mu\theta^a\,,\qquad
\kappa\,\delta^{(0)}_\theta h_{\mu\nu}=\partial_\mu\theta_\nu+\partial_\nu\theta_\mu
\end{equation}
do not depend on the fields.
The higher orders $\delta^{(k)}_\theta$ with $k>0$ come from the nonabelian part of the gauge transformation and from the Christoffel symbols, respectively.

As shown by \eqn{eqapp:tadpole}, ${\cal A}^{(0)}=0$ off shell. This ensures that $\delta_\theta{\cal A}^{(0)}=0$ on shell.
If we assume that all possible contributions to $\mathcal A^{(1)}$ are cohomologically trivial and can be removed by appropriate local counterterms, then we can choose a representative of the anomaly for which ${\cal A}^{(1)}=0$ off shell. This ensures that $\delta_\theta{\cal A}^{(1)}=0$ on shell too. At order 2 in the fields, we are thus left with the leading order covariance constraint
\begin{equation}\label{eqapp:GC}
    \forall p_c:p_c^2,\;\delta^{(0)}_\theta{\cal A}^{(2)}(p_c)=0\;.
\end{equation}
This is the form factor of the main text, with plane waves $e^{-ip_i\cdot x}$ on legs~1 and~2.
It is bilinear in the fields of these two legs. Adding to leg $i$ a transformation~\eqref{eqapp:delta0} whose parameter carries the same momentum, $\theta(x)\propto e^{-ip_i\cdot x}$, is therefore the same as changing the polarization of that leg.
For a gauge leg the transformation~\eqn{eqapp:delta0} with $\theta(x)=-i\theta_i\,e^{-ip_i\cdot x}$ shifts the polarization by a multiple of its momentum, $\varepsilon_i^\mu\to\varepsilon_i^\mu+\theta_i\,p_i^\mu$.
For a graviton leg it shifts the polarization tensor $\varepsilon_i^\mu\varepsilon_i^\nu$ by $p_i^\mu\zeta^\nu+p_i^\nu\zeta^\mu$, where $\zeta$ is an arbitrary vector.
The choice $\zeta^\mu=\theta_i\,\varepsilon_i^\mu+\tfrac12\theta_i^2\,p_i^\mu$ gives
\begin{equation}
\varepsilon_i^\mu\,\varepsilon_i^\nu\;\to\;(\varepsilon_i^\mu+\theta_i\,p_i^\mu)(\varepsilon_i^\nu+\theta_i\,p_i^\nu)\,.
\end{equation}
In both cases, \eqn{eqapp:GC} states that the form factor is invariant under $\varepsilon_i\to\varepsilon_i+\theta_i\,p_i$ for all~$\theta_i$.
This is our constraint~\ref{GaugeConstraints}, which we just showed is a corollary of the gauge covariance of the anomaly~\ref{Covariant}.
The shifted polarization is still transverse, and it is still null for a graviton leg.
The shift therefore acts within the kinematics of step~(iii) of \sec{sec:variation}.

The derivation shows that the constraints hold while the current leg is off shell, which is how we impose them in the main text. Keeping the non-current legs on shell ensures that any contribution to ${\cal A}^{(1)}$ does not affect the gauge constraints~\ref{GaugeConstraints} on ${\cal A}^{(2)}$. Indeed, terms of the form $\Box R, \;\Lambda^2 R$ in the Weyl anomaly, or $\Box F^{\hat\imath\hat\jmath}$ in the Lorentz anomaly, contribute to ${\cal A}^{(1)}$ fully off shell, and their contribution to ${\cal A}^{(2)}$ off shell need not be invariant under shifts of the polarizations of the non-current legs. However, they both vanish when the non-current legs are on shell, which is always enforced in our bootstrap. Note that these examples are cohomologically trivial anomalies, and possible local counterterms that cancel them are $\int\!\dd\sqrt{|g|}\,R^2$, $\int\dd\sqrt{|g|} \Lambda^2 R$ and $\int\!\dd\sqrt{|g|}\,\omega_{\lambda,\hat\imath\hat\jmath}D^\lambda F^{\hat\imath\hat\jmath}$, respectively. Although the $\Box R$ term of the Weyl anomaly is cohomologically trivial, it has recently been argued from independent arguments \cite{Larue:2023qxw,Mottola:2026fpi,Mottola:2026emf} that its coefficient in the Weyl anomaly is actually unambiguous and fixed.

\addtocontents{toc}{\protect\setcounter{tocdepth}{2}}

\section{Mass-dimension counting}
\label{sec:dimcount}

In this appendix, we derive the mass dimension~\eqref{eq:dimension} of the form factors and count the powers of momentum in each sector.
In position space the bosonic fields have mass dimension one,
\begin{equation}
[X^a_\mu]=[h_{\mu\nu}]=1\,,\qquad
[g_{\mu\nu}]=[\tensor{e}{^{\hat\imath}_\mu}]=0\,,\qquad
[\kappa]=-1\,,
\end{equation}
with $g_{\mu\nu}=\eta_{\mu\nu}+\kappa\,h_{\mu\nu}$.
The effective action is dimensionless and $[d^4x]=-4$, so that a functional derivative has dimension $[\delta/\delta\phi(x)]=4-[\phi]$.
The derivatives with respect to the metric and to the graviton field are related by
\begin{equation}
\frac{\delta\Gamma}{\delta h_{\mu\nu}(x)}=\kappa\,\frac{\delta\Gamma}{\delta g_{\mu\nu}(x)}\,.
\end{equation}
This is the origin of the factor of $\kappa$ that accompanies each graviton leg in the definitions of the main text, for instance in \eqn{eq:Achiral}.
With this factor, a graviton leg counts like a gauge leg, $[\kappa\,\delta/\delta g_{\mu\nu}(x)]=[\delta/\delta X^a_\mu(x)]=3$.

\begin{table}[h!]
\centering
\renewcommand{\arraystretch}{0.9}
\begin{tabular}{llccc}
\toprule
Anomaly & Sector & $[\xi]$ & $n_g$ & $N_p$ \\
\midrule
Chiral & $XXX$ & $0$ & $0$ & $2$\\
       & $XgX$ & $0$ & $1$ & $3$\\
       & $ggX$ & $0$ & $2$ & $4$\\
\midrule
Weyl   & $XX$ & $0$ & $0$ & $2$\\
       & $Xg$ & $0$ & $1$ & $3$\\
       & $gg$ & $0$ & $2$ & $4$\\
\midrule
Diffeomorphism & $XX$ & $-1$ & $0$ & $3$\\
       & $Xg$ & $-1$ & $1$ & $4$\\
       & $gg$ & $-1$ & $2$ & $5$\\
\midrule
Lorentz & $XX$ & $0$ & $0$ & $2$\\
        & $Xg$ & $0$ & $1$ & $3$\\
        & $gg$ & $0$ & $2$ & $4$\\
\bottomrule
\end{tabular}
\caption{Number of momenta $N_p$ in the structures with dimensionless coefficients, after the factors of $\kappa$ have been extracted, for each anomaly and each sector. Once the factors $\kappa$ are restored, each sector within the same anomaly has the same mass dimension.}
\label{tab:Np}
\end{table}

The parameters of the gauge, Weyl and local Lorentz transformations are dimensionless, while $[\xi^\mu]=-1$ for diffeomorphisms.
Since $\delta^G_\xi\Gamma=\int\!\dd\,\xi^I\mathcal{A}_I$ is dimensionless, the anomaly functional has dimension $[\mathcal{A}(x)]=4-[\xi]$.
Two derivatives with respect to the fields of legs~1 and~2 give
\begin{equation}
\left[\frac{\delta^2\mathcal{A}_K(x_3)}{\delta\phi_I(x_1)\,\delta\phi_J(x_2)}\right]=10-[\xi]\,.
\end{equation}
The Fourier transform over $x_1$, $x_2$ and $x_3$ lowers the dimension by~12.
Stripping the delta function $(2\pi)^4\delta^4(p_1+p_2+p_3)$ raises it by~4.
The polarizations are dimensionless.
We thus obtain $[\mathcal{A}]=2-[\xi]$ in every sector, which is \eqn{eq:dimension}.

The ansatz for a form factor is a polynomial in the momenta and the polarizations.
After the factors of $\kappa$ have been extracted, we write each coefficient as a pure number times a power $\Lambda^k$ of an arbitrary scale.
A structure in a sector with $n_g$ graviton legs among legs~1 and~2 then contains
\begin{equation}
\label{eq:Np_rule}
N_p=2-[\xi]+n_g-k
\end{equation}
powers of momentum.
The structures with $k=0$ are the most relevant ones, and their momentum counting is given in \tab{tab:Np}.
For the chiral and diffeomorphism anomalies one of these momenta is the explicit factor of $ip_3$ on the current leg.
The structures with $k>0$ are the lower-dimensional operators of rule~\ref{LowerDim}.
The structures with $k<0$ contain more momenta than the polarizations can absorb.
They are proportional to $p_1\cdot p_2$ and vanish at $p_3^2=0$.
The only exceptions are the structures built on $p_1^{[{\hat\imath}}p_2^{{\hat\jmath}]}$ and on $\LC^{{\hat\imath}{\hat\jmath}}(p_1,p_2)$ in the Lorentz anomaly, which are discussed in \sec{sec:var_lor}.

\section{Basis of $\mathcal{P}$-odd form factors}
\label{app:Schouten}

In this appendix, we detail our procedure to ensure that our choice of kinematic form factors constitutes a basis. Since the procedure is the same for all sectors of all anomalies, we show how to apply it to the pure-gravity sector of the Lorentz anomaly~\eqref{eq:ALorentzhhAnsatz} which has the largest set of initial form factors and is therefore the most difficult one.

The pure-gravity sector of the Lorentz anomaly involves two spin-two polarizations $\varepsilon_{1/2,\mu\nu}=\varepsilon_{1/2,\mu}\varepsilon_{1/2,\nu}$, and 4 powers of momenta. The first step is thus to generate all possible antisymmetric 2-tensors arising from the contraction of the polarizations with 4 momenta (involving $p_1^4$, $p_1^3p_2$, $p_1^2p_2^2$, $p_1 p_2^3$ and $p_2^4$), with and without a Levi-Civita tensor. This can be straightforwardly achieved using the FieldsX~\cite{Frob:2020gdh} extension package of xAct~\cite{xAct,Martin-Garcia:2008xPerm} in Mathematica, which includes the ``AllContractions" function. Then these form factors are combined into Bose-symmetric form factors when Bose symmetry applies.

The $\mathcal{P}$-even form factors are those that appear in \eqn{eq:ALorentzhhAnsatz}. The $\mathcal{P}$-odd stuctures require more care as the list thus obtained is largely redundant due to the Schouten identity. We initially obtain 17 Bose-symmetric form factors
\begin{align}
(1) &=
(p_1\cdot\varepsilon_2)(p_2\cdot\varepsilon_1)
\big[
(p_1\cdot\varepsilon_2)\,
\LC^{{\hat\imath}{\hat\jmath}}(p_1,\varepsilon_1)
+
(p_2\cdot\varepsilon_1)\,
\LC^{{\hat\imath}{\hat\jmath}}(p_2,\varepsilon_2)
\big],\nn\\
(2)   &=
(p_1\cdot\varepsilon_2)^2\,
\LC^{[{\hat\imath}}(p_1,p_2,\varepsilon_1)\,
\varepsilon_1^{{\hat\jmath}]}
-
(p_2\cdot\varepsilon_1)^2\,
\LC^{[{\hat\imath}}(p_1,p_2,\varepsilon_2)\,
\varepsilon_2^{{\hat\jmath}]},
\nn\\
(3)   &=
(p_1\cdot p_2)(\varepsilon_1\cdot\varepsilon_2)
\big[
(p_1\cdot\varepsilon_2)\,
\LC^{{\hat\imath}{\hat\jmath}}(p_1,\varepsilon_1)
+
(p_2\cdot\varepsilon_1)\,
\LC^{{\hat\imath}{\hat\jmath}}(p_2,\varepsilon_2)
\big],
\nn\\
(4)   &=
(\varepsilon_1\cdot\varepsilon_2)
\big[
(p_1\cdot\varepsilon_2)\,
\LC^{[{\hat\imath}}(p_1,p_2,\varepsilon_1)\,
p_1^{{\hat\jmath}]}
-
(p_2\cdot\varepsilon_1)\,
\LC^{[{\hat\imath}}(p_1,p_2,\varepsilon_2)\,
p_2^{{\hat\jmath}]}
\big],
\nn\\
(5)   &=
(p_1\cdot\varepsilon_2)(p_2\cdot\varepsilon_1)
\big[
\LC^{[{\hat\imath}}(p_1,\varepsilon_1,\varepsilon_2)\,
p_1^{{\hat\jmath}]}
-
\LC^{[{\hat\imath}}(p_2,\varepsilon_1,\varepsilon_2)\,
p_2^{{\hat\jmath}]}
\big],
\nn\\ 
(6)   &=
(p_1\cdot p_2)
\big[
(p_1\cdot\varepsilon_2)\,
\LC^{[{\hat\imath}}(p_1,\varepsilon_1,\varepsilon_2)\,
\varepsilon_1^{{\hat\jmath}]}
-
(p_2\cdot\varepsilon_1)\,
\LC^{[{\hat\imath}}(p_2,\varepsilon_1,\varepsilon_2)\,
\varepsilon_2^{{\hat\jmath}]}
\big],
\nn\\ 
(7)   &=
(p_1\cdot p_2)(\varepsilon_1\cdot\varepsilon_2)
\big[
\LC^{[{\hat\imath}}(p_1,\varepsilon_1,\varepsilon_2)\,
p_1^{{\hat\jmath}]}
-
\LC^{[{\hat\imath}}(p_2,\varepsilon_1,\varepsilon_2)\,
p_2^{{\hat\jmath}]}
\big],
\nn\\ 
(8)   &=
\Big((p_1\cdot\varepsilon_2)\,
p_1^{[{\hat\imath}}\varepsilon_1^{{\hat\jmath}]}\,
+
(p_2\cdot\varepsilon_1)\,
p_2^{[{\hat\imath}}\varepsilon_2^{{\hat\jmath}]}\Big)\,
\LC(p_1,p_2,\varepsilon_1,\varepsilon_2),
\nn\\ 
(9)   &=
(p_1\cdot\varepsilon_2)(p_2\cdot\varepsilon_1)
\big[
(p_1\cdot\varepsilon_2)\,
\LC^{{\hat\imath}{\hat\jmath}}(p_2,\varepsilon_1)
+
(p_2\cdot\varepsilon_1)\,
\LC^{{\hat\imath}{\hat\jmath}}(p_1,\varepsilon_2)
\big],\label{eqapp:17ops}
\\ 
(10)   &=
(p_1\cdot p_2)(\varepsilon_1\cdot\varepsilon_2)
\big[
(p_1\cdot\varepsilon_2)\,
\LC^{{\hat\imath}{\hat\jmath}}(p_2,\varepsilon_1)
+
(p_2\cdot\varepsilon_1)\,
\LC^{{\hat\imath}{\hat\jmath}}(p_1,\varepsilon_2)
\big],
\nn\\ 
(11)   &=
(\varepsilon_1\cdot\varepsilon_2)
\big[
(p_1\cdot\varepsilon_2)\,
p_2^{[{\hat\imath}}\LC^{{\hat\jmath}]}(p_1,p_2,\varepsilon_1)
-
(p_2\cdot\varepsilon_1)\,
p_1^{[{\hat\imath}}\LC^{{\hat\jmath}]}(p_1,p_2,\varepsilon_2)
\big],
\nn\\ 
(12)   &=
(p_1\cdot\varepsilon_2)(p_2\cdot\varepsilon_1)
\big[
\varepsilon_2^{[{\hat\imath}}\LC^{{\hat\jmath}]}(p_1,p_2,\varepsilon_1)
-
\varepsilon_1^{[{\hat\imath}}\LC^{{\hat\jmath}]}(p_1,p_2,\varepsilon_2)
\big],
\nn\\ 
(13)   &=
(p_1\cdot\varepsilon_2)(p_2\cdot\varepsilon_1)
\big[
p_2^{[{\hat\imath}}\LC^{{\hat\jmath}]}(p_1,\varepsilon_1,\varepsilon_2)
-
p_1^{[{\hat\imath}}\LC^{{\hat\jmath}]}(p_2,\varepsilon_1,\varepsilon_2)
\big],
\nn\\ 
(14)   &=
(p_1\cdot p_2)
\big[
(p_1\cdot\varepsilon_2)\,
\varepsilon_1^{[{\hat\imath}}\LC^{{\hat\jmath}]}(p_2,\varepsilon_1,\varepsilon_2)
-
(p_2\cdot\varepsilon_1)\,
\varepsilon_2^{[{\hat\imath}}\LC^{{\hat\jmath}]}(p_1,\varepsilon_1,\varepsilon_2)
\big],
\nn\\ 
(15)   &=
(p_1\cdot p_2)(\varepsilon_1\cdot\varepsilon_2)
\big[
\varepsilon_2^{[{\hat\imath}}\LC^{{\hat\jmath}]}(p_1,p_2,\varepsilon_1)
-
\varepsilon_1^{[{\hat\imath}}\LC^{{\hat\jmath}]}(p_1,p_2,\varepsilon_2)
\big],
\nn\\ 
(16)   &=
(p_1\cdot p_2)(\varepsilon_1\cdot\varepsilon_2)
\big[
p_2^{[{\hat\imath}}\LC^{{\hat\jmath}]}(p_1,\varepsilon_1,\varepsilon_2)
-
p_1^{[{\hat\imath}}\LC^{{\hat\jmath}]}(p_2,\varepsilon_1,\varepsilon_2)
\big],
\nn\\ 
(17)   &=
\LC(p_1,p_2,\varepsilon_1,\varepsilon_2)
\big[
(p_1\cdot\varepsilon_2)\,
p_2^{[{\hat\imath}}\varepsilon_1^{{\hat\jmath}]}
+
(p_2\cdot\varepsilon_1)\,
p_1^{[{\hat\imath}}\varepsilon_2^{{\hat\jmath}]}
\big].\nn
\end{align}
The next step is to use the Schouten identity to reduce this list to a basis of independent form factors. For example, we find the following relations:
\begin{align}
&(p_1\!\cdot\varepsilon_2)\LC^\mu(p_1,p_2,\varepsilon_1)+(p_1\!\cdot p_2)\LC^\mu(p_1,\varepsilon_1,\varepsilon_2)+p_1^\mu \LC(p_1,p_2,\varepsilon_1,\varepsilon_2)=0\,,\nn\\*
&p_1^{[{\hat\imath}}\LC^{{\hat\jmath}]}(p_2,\varepsilon_1,\varepsilon_2)+(1\leftrightarrow2)=\varepsilon_2^{[{\hat\imath}}\LC^{{\hat\jmath}]}(p_1,p_2,\varepsilon_1)+(1\leftrightarrow2)=-\frac{1}{2}\big[(p_1\!\cdot\varepsilon_2)\LC^{{\hat\imath}{\hat\jmath}}(p_2,\varepsilon_1)+(1\leftrightarrow2)\big]\,,\nn\\*
&(p_1\!\cdot\varepsilon_2)\LC^{{\hat\imath}{\hat\jmath}}(p_1,\varepsilon_1)+(1\leftrightarrow2)=-2\big[p_1^{[{\hat\imath}}\LC^{{\hat\jmath}]}(p_1,\varepsilon_1,\varepsilon_2)+(1\leftrightarrow2)\big]\,.    
\end{align}
For a large set of form factors, many relations may exist between them, and finding an independent basis becomes very difficult. Fortunately, it is rather straightforward to numerically identify all the relations between the form factors.

Firstly, since it is easier to work with scalar quantities, let us contract all the form factors in \eqn{eqapp:17ops} with an antisymmetric 2-tensor $\xi_{\hat\imath\hat\jmath}$.
The number of independent tensor structures can then be determined by evaluating the form factors on a set of randomly generated numerical kinematic configurations (such that \(p_1^2=p_2^2=0\), \(p_1\cdot\varepsilon_1=p_2\cdot\varepsilon_2=0\) and \(\varepsilon_1^2=\varepsilon_2^2=0\)). Likewise, a random numerical configuration is associated to $\xi_{[{\hat\imath}{\hat\jmath}]}$.

For a list of form factors $L$, \eg \eqn{eqapp:17ops}, we then construct the sampling matrix
\begin{equation}
M_{ab}=L_a(R_b)\,,
\end{equation}
where \(R_b\) denotes the \(b\)-th random kinematic configuration. The number of independent operators is given by the rank of this matrix
\begin{equation}
N_{\text{ind}}=\operatorname{rank}M\,,
\end{equation}
and linear relations among the form factors correspond to the vectors of the null space of \(M\). The coefficients of the resulting null vectors are rationalized where appropriate in order to identify exact algebraic relations.

To verify that the numerical sampling is sufficient, the number of random numerical configurations is increased until the rank stabilizes. In addition, the singular-value spectrum of the sampling matrix helps assess the robustness of the rank found. The number of nonzero singular values should agree with the stabilized rank and exhibit a clear separation from the vanishing singular values. This confirms that the extracted rank is insensitive to the number of sampled configurations and to numerical precision.

For our example, we find 13 relations between the 17 form factors of \eqn{eqapp:17ops}
\begin{alignat}{2}
&(1)-2 (5)=0\,,\qquad && (3)-2(7)=0\,,\nn\\
&(2)+(6)+(8)=0\,,\qquad&&(4)+(7)=0\,,\nn\\
&2(2)+(3)+2(8)=0\,,\qquad && 9(1)+10(2)-4(3)-8(8)=0\,,\nn\\
&(12)=-(13)=-\tfrac{1}{2}(9)\,,\qquad &&(15)=-(16)=-\tfrac{1}{2}(10)\,,\\
&(11)+(16)=0\,,\qquad &&  (12)-(14)-(17)=0\,,\nn\\
&(9)-(10)+2(17)=0\,.\nn
\end{alignat}
such that a basis is given for example by $\{(1),(3),(9),(10)\}$, which are the $\mathcal{P}$-odd form factors that appear in \eqn{eq:ALorentzhhAnsatz}. The best method to ensure that these relations are not numerical artifacts is then to verify them by hand.
Likewise, one can readily verify with this algorithm that no nontrivial relations exist between the $\mathcal{P}$-even operators of \eqn{eq:ALorentzhhAnsatz}.

\bibliographystyle{JHEP}
\bibliography{references}
\end{document}